\documentclass[prx,
               twocolumn,
               english,
               superscriptaddress,
               floatfix,
               longbibliography,
               amsmath,
               amssymb,
               nofootinbib]{revtex4-2}

\usepackage{graphicx}%
\usepackage[caption=false]{subfig}
\usepackage{dcolumn}%
\usepackage{bm}%
\usepackage{braket}
\usepackage{dsfont}
\usepackage{appendix}
\usepackage{soul}
\usepackage[colorlinks = true, linkcolor = blue, citecolor = blue, urlcolor = blue]{hyperref}%
\usepackage{academicons}

\newcommand{\orcid}[1]{\href{https://orcid.org/#1}{\textcolor[HTML]{A6CE39}{\aiOrcid}}}

\begin{document}

\title{Wideband Kinetic Inductance Squeezer}

\author{L.~Howe}
\email{lhowe@caltech.edu}
\affiliation{California Institute of Technology, Pasadena, California 91125, USA}
\affiliation{National Institute of Standards and Technology, Boulder, 80305, Colorado, USA}
\affiliation{Department of Physics, University of Colorado, Boulder, 80309, Colorado, USA}

\author{C. Shiu}
\affiliation{National Institute of Standards and Technology, Boulder, 80305, Colorado, USA}

\author{A.~Giachero}
\email{andrea.giachero@colorado.edu}
\affiliation{National Institute of Standards and Technology, Boulder, 80305, Colorado, USA}
\affiliation{Department of Physics, University of Colorado, Boulder, 80309, Colorado, USA}
\affiliation{Department of Physics, University of Milano Bicocca, Milan, I-20126, Italy}

\author{P.~Campana}
\affiliation{Department of Physics, University of Milano Bicocca, Milan, I-20126, Italy}

\author{M.~Vissers} 
\affiliation{National Institute of Standards and Technology, Boulder, 80305, Colorado, USA}

\author{J.~Austermann} 
\affiliation{National Institute of Standards and Technology, Boulder, 80305, Colorado, USA}

\author{J.~Hubmayr}
\affiliation{National Institute of Standards and Technology, Boulder, 80305, Colorado, USA}

\author{J.~Ullom}
\affiliation{National Institute of Standards and Technology, Boulder, 80305, Colorado, USA}
\affiliation{Department of Physics, University of Colorado, Boulder, 80309, Colorado, USA}

\date{\today}%

\begin{abstract}
Traveling-wave parametric amplifiers provide broadband amplification with added noise near the quantum limit and kinetic-inductance TWPAs (KTWPAs) extend the available dynamic range and magnetic-field tolerance beyond typical Josephson devices. Here we perform a systematic study of phase-sensitive operation in NbTiN-based, three-wave-mixing KTWPAs. By sweeping a weak coherent probe over a wide detuning from the half-pump frequency we realize a novel phase-sensitive amplification optimization procedure yielding independent control over the pump and local oscillator demodulation relative phase, and the mode separation. With this procedure we observe deamplification exceeding 25~dB locally and greater than 10~dB over continuous signal-idler mode-separation bands up to the 1~GHz limit of our acquisition system.

Leveraging the coherent tone procedures we tune a KTWPA into an operating point which, when the coherent field is replaced with vacuum, generates a two-mode squeezed vacuum with a mean strength of -4.8~dB over a bandwidth again limited by the digitizer Nyquist frequency. Both the phase-sensitive coherent tone and squeezing spectra depend strongly on pump--LO phase, pump frequency, gain ripple, and pump power. We demonstrate each modality undergoes a sharp breakdown above a critical pump setting which occurs jointly due to asymmetric loss and intermodulation. Nonetheless, these results place KTWPAs as promising broadband squeezers capable of enabling beyond-quantum-limit detection and quantum illumination with higher dynamic range and magnetic field tolerance than junction-based technologies.
\end{abstract}

\maketitle

\section{Introduction}
An increasing demand for high performance (efficient) quantum technology and readout of extremely faint signals in the microwave frequency range has driven significant progress in development of wideband, near-quantum-limited (nQL) superconducting parametric amplifiers \cite{castellanos2008amplification, mutus2014strong, arute2019quantum, walter2017rapid, joshi2025lumped}. Operation of these devices in a phase-sensitive regime opens access to beyond-QL detection and readout via the phenomenon of \textit{squeezing} and the fact that an ideal phase-sensitive parametric amplifier can offer noiseless amplification \cite{caves1982quantum, malnou2024low}. However, to date, the vast majority of squeezing using superconducting devices has been performed using narrowband ($\lesssim 50$~MHz bandwidth) resonant parametric structures including Josephson parametric amplifiers (JPAs) \cite{castellanos2008amplification, mallet2011quantum, clark2016observation, clark2017sideband, eddins2018stroboscopic, eddins2019high}, electromechanical oscillators \cite{lecocq2015quantum, clark2016observation, clark2017sideband}, and kinetic inductance parametric amplifiers (KIPAs) \cite{parker2022degenerate, vaartjes2024strong, mohamed2024path}.

Regardless, squeezing and other beyond-QL detection techniques are critical aspects of many contemporary experiments focusing on physics beyond the standard model -- including axion dark matter and hidden photon searches \cite{kuenster2025quantum, bai2025dark, backes2021quantum, malnou2019squeezed}. From a technology perspective, advanced quantum readout \cite{eddins2018stroboscopic, gard2024fast} and control \cite{govia2022stabilizing, dassoneville2021dissipative, villiers2024dynamically} techniques using squeezed illumination and amplification offer meaningful fidelity improvements. Finally, in the optical domain squeezing has been, and will continue to be, instrumental in the success of gravitational wave observatories \cite{aasi2013enhanced, mcculler2020frequency}. To accommodate increasing system complexity and multi-device operation, squeezers with  bandwidths and dynamic ranges larger that those offered by resonant and Josephson-junction-based squeezers are paramount.

In an effort to extend parametric amplifier bandwidth, traveling wave parametric amplifiers (TWPAs) have enjoyed significant recent maturation. Most often, superconducting TWPAs are constructed using the Josephson junction (JJ) nonlinear inductance and representative devices provide gain bandwidths in excess of 3~GHz. Simultaneously they enable readout system noise -- when operated in the phase-insensitive mode -- below $\sim 5$~quanta at the base temperature stage of dilution refrigerators (10~mK to 20~mK) \cite{macklin2015near, planat2020photonic, ranadive2022kerr}. Further, demonstrations of JTWPA performance as phase-sensitive amplifiers (\textit{squeezers}) show their ability to squeeze quantum vacuum noise \cite{esposito2022observation} -- with a maximum level of more than 10~dB \cite{qiu2023broadband}. In the ideal case and when compared to resonant parametric amplifiers, TWPAs possess the unique trait that they may establish quantum correlations over very large bandwidths that effectively correspond to their multi-gigahertz phase-matching bandwidths. These correlations can, in principle, be leveraged to realize wideband squeezing and the potential for flexible beyond-QL detection. However, detailed assessment of the wideband nature -- over gigahertz bandwidths -- of superconducting squeezers is yet to be performed.

\begin{figure*}[t]
	\centering
	\includegraphics[width=0.98\textwidth]{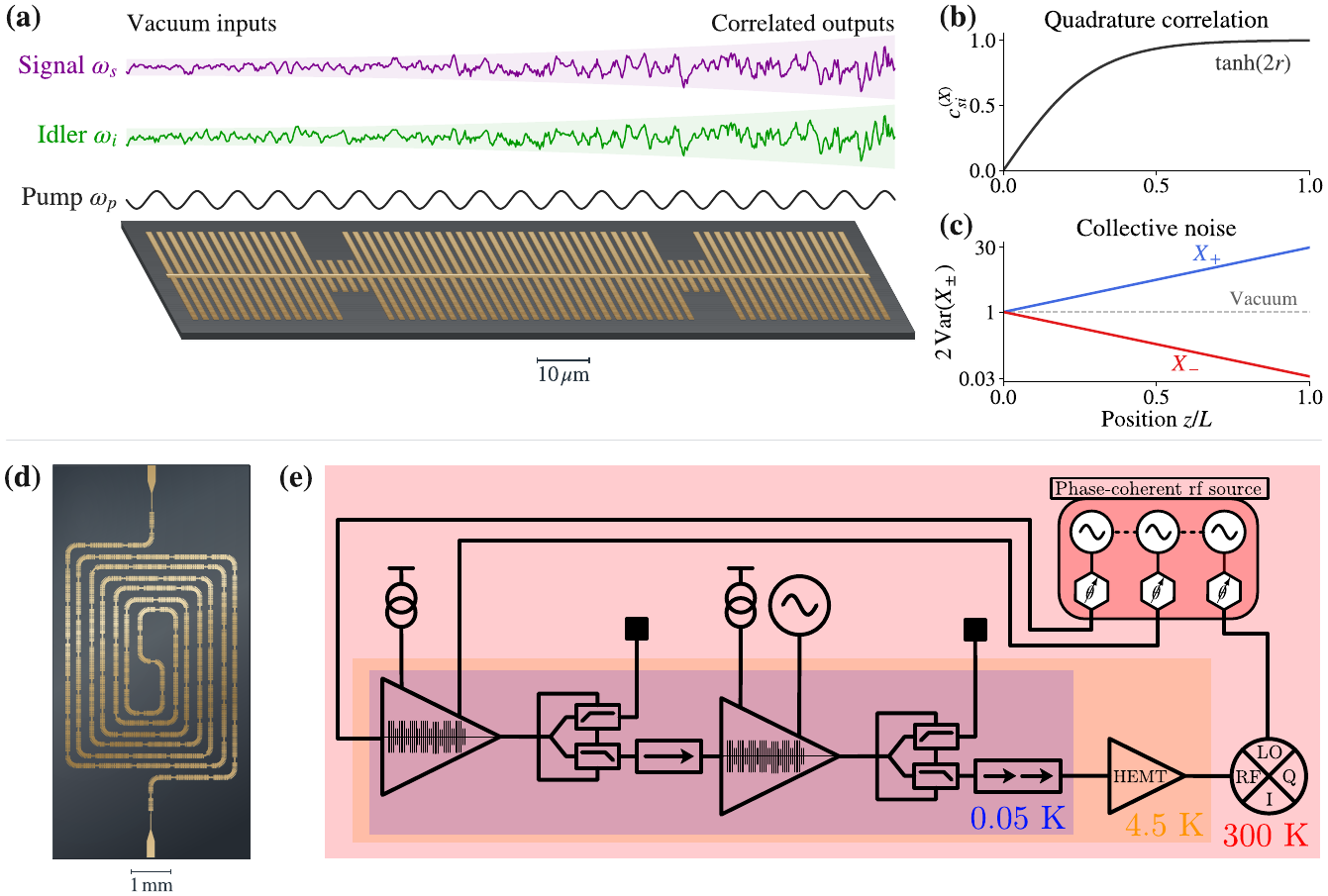}
	\caption{Heuristic view of traveling wave squeezing and simplified experimental schematic. \textbf{(a)} Cartoon depiction of the evolution of the three modes of interest in a KTWPA squeezer with a zoomed view of the stub-loaded artifical transmission line. At the input of the squeezer uncorrelated signal and idler fields enter and are both amplified and simulatenously correlated at the parametric rate $r$. \textbf{(b)} Correlation coefficient between the signal and idler as a function of position along the TWPA squeezer. \textbf{(c)} Variance of the amplified and squeezed collective quadratures (discussed in main text) as a function of position. One quadrature has its variance amplified while the other is deamplified -- i.e. \textit{squeezed}. \textbf{(d)} Rendering of the KTWPAs used in this work. Features have been exaggerated to make them more distinguishable relative to the true devices. \textbf{(e)} Simplified experimental setup schematic. Diplexers are used at the output of each KTWPA to avoid compression of the next stage amplifier. Isolators are used between stages to ensure unidirectional signal propagation and prevent back-action of noise to the lower amplifier stages. The mixer $I$ an $Q$ outputs are captured using a dual-channel 1~GSa/s digitizer. A complete experimental diagram is provided in Fig.~\ref{fig:full_schematics}}.
	\label{fig:simple_setup_sqz_heuristic}
\end{figure*}

Squeezing demonstrations using superconducting TWPAs have so far been performed only in JTWPAs. Contemporary JTWPAs typically feature very low dynamic ranges of $\lesssim -95$~dBm and are extremely sensitive to magnetic fields \cite{janssen2024magnetic}. These limitations make it difficult to fully utilize their bandwidth and hampers their scalability in readout of large quantum information systems, cryogenic detector arrays, and high-field setups. Kinetic inductance TWPAs (KTWPAs) exploiting the nonlinear superconducting kinetic inductance of disordered superconductors \cite{ho2012wideband, vissers2016low, shu2021nonlinearity, malnou2021three, howe2025kinetic} are a burgeoning technology; offering dynamic ranges up to four orders of magnitude higher than JTWPAs \cite{howe2025kinetic}, and significantly enhanced magnetic field resilience \cite{boutan2026operation, janssen2024magnetic, frasca2024three, vaartjes2024strong, xu2023magnetic, khalifa2023nonlinearity}. Further, since our detection scheme places the LO at the signal-idler midpoint, the wide tunability in pump frequencies in three-wave mixing KTWPAs -- often on the order of 1.5~GHz \cite{howe2025kinetic} -- permits significant tunability in the achievable squeezing bandwidth using these devices.

In this paper we explore wideband, non-degenerate phase-sensitive operation in KTWPAs up to signal--idler mode separations, $2\Delta$, of 1~GHz. This limit is set by the digitizer Nyquist frequency rather than the KTWPA phase-matching bandwidth, which can exceed 4~GHz. A widely tunable coherent probe maps the phase-sensitive response versus mode separation, pump--LO phase, and pump setting. We observe coherent deamplification exceeding 10~dB out to the maximum measured separation, together with periodic modulation from gain ripple and breakdown above a critical pump power \cite{qiu2023broadband, esposito2022observation}. Finally, using a new low-loss KTWPA and no coherent probe, we directly measure broadband
pump-induced suppression of the vacuum-noise power spectral density (PSD) and test its consistency against independent vector network analyzer (VNA) gain, insertion-loss, and receiver-noise
measurements.

\section{Experimental Setup}
In a squeezer realized with a TWPA, uncorrelated fields at the signal and idler frequency enter and, with a parametric strength, $r$, both the field amplitude and correlations increase at an exponential rate. Simultaneously, in TWPAs with finite, distributed insertion loss, there is a continuous beamsplitter interaction reinjecting further uncorrelated vacuum noise at each position along the waveguide with loss rate $\kappa$. As long as the parametric rate exceeds the loss rate -- i.e. large phase-insensitive gain is possible --  Fig.~\ref{fig:simple_setup_sqz_heuristic}\mbox{(a)--(c)} depicts this process qualitatively with a cartoon zoom in of the dispersion engineering artificial transmission line. A rendering of the devices used in this work with enlarged features is depicted in Fig.~\ref{fig:simple_setup_sqz_heuristic}(d).

Efficient measurement of highly squeezed states requires the amplification chain to be nQL at the squeezer's output reference plane \cite{mallet2011quantum, malnou2018optimal, vaartjes2024strong}. To this end we explore a dual-stage KTWPA setup with the first-stage KTWPA operated in the phase-sensitive regime, while the second-stage KTWPA is used to set the noise at the squeezer's output to less than 2~quanta \cite{howe2025compact, howe2025kinetic}. A simplified schematic is shown in Fig.~\ref{fig:simple_setup_sqz_heuristic}(e) with each device independently pumped and biased to facilitate complete optimization of each KTWPA.

\begin{figure*}[tb]
	\centering
	\includegraphics[width=0.95\textwidth]{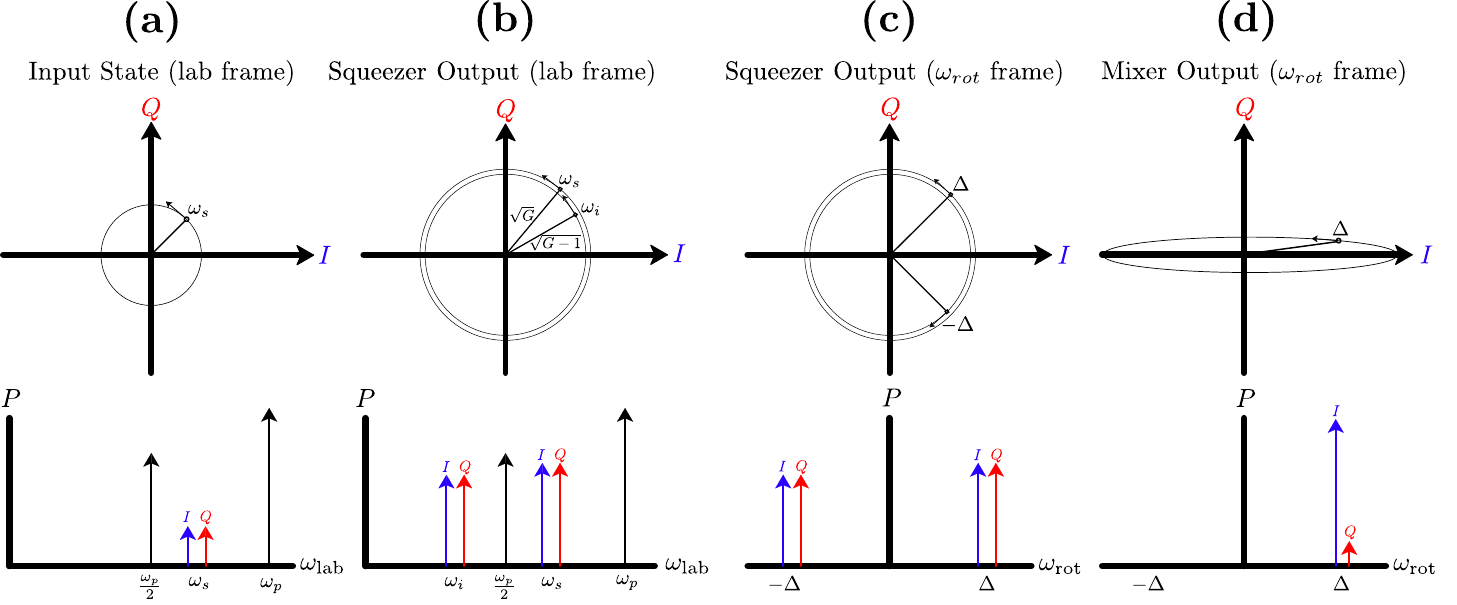}
	\caption{Schematic description of the coherent response of an ideal squeezer and its detection using a balanced heterodyne scheme. The top row shows the $I-Q$ plane at each stage. The bottom row shows the corresponding schematic power spectrum with paired $I$ and $Q$ components. Blue and red arrows are paired and offset for clarity but pairs are to be interpreted as occupying the same frequency in each case. \textbf{(a)} A coherent state with normalized amplitude and frequency $\omega_s$ is injected into the squeezer input. \textbf{(b)} The coherent signal amplitude is amplified by $\sqrt{G}$. The squeezer simultaneously generates the corresponding idler at frequency $\omega_i = \omega_p-\omega_s$ with amplitude $\sqrt{G-1}$. \textbf{(c)} Demodulation is tantamount to entering the $\omega_p/2$ rotating frame (the \textit{midpoint} frame), where the signal and idler rotate at $+\Delta$ and $-\Delta$, respectively. \textbf{(d)} Their contributions combine at the mixer ports to reveal the amplified and deamplified SCQs. The ellipse can describe the coherent trajectory or SCQ noise axes.}	
	\label{fig:ball_and_stick}
\end{figure*}

The output of the dual-KTWPA system is further amplified by a HEMT amplifier at 4.5~K and room temperature low-noise amplifiers before being demodulated and captured using an IQ mixer and dual-channel 1~GSa/s digitizer. A multi-channel phase-coherent and phase tunable rf generator is used to provide the squeezer pump, mixer LO, and weak probe signal (-120~dBm at the squeezer input). The relative pump--LO phase is denoted $\theta$ and is swept by changing the LO phase while holding the pump phase fixed. We operate the squeezer in the three-wave mixing mode, thus the LO tone is always applied at $\omega_{LO} = \omega_p / 2$, where $\omega_p$ is the pump angular frequency. The probe tone frequency is detuned from $\omega_{LO}$ and is swept up to a detuning equal to the digitizer's Nyquist frequency, i.e., up to a signal-idler mode separation of 1~GHz. For any resolved nonzero mode separation the signal and idler are distinct modes, even when their frequencies are close. Exact degeneracy is the single-mode limit and is not required for the measurement scheme. Fig.~\ref{fig:ball_and_stick} shows mode diagrams for this scheme.

\section{Balanced Heterodyne Detection of Squeezed States \label{sec:sqz_theory}}
In this section we present theory which motivates use of tunable frequency coherent probe tones to assess phase-sensitive amplification in TWPAs. The end goal of this technique is realization of a rapid method for determining the required TWPA bias parameters which yield optimally strong and broadband vacuum squeezing. Expanded discussion may be found in Appendix~\ref{app:balanced_detection}.

Consider an ideal, lossless, phase-matched TWPA in the stiff-pump limit with signal and idler modes spaced by a detuning from the half-pump frequency $\omega_{S,I}=\omega_p/2\pm\Delta$. Absorbing the interaction phase into the mode references, the input-output relations are \cite{caves1982quantum,houde2019loss}
\begin{equation}
\begin{split}
    \hat a_S^{\mathrm{out}} & = \cosh r\,\hat a_S^{\mathrm{in}}+\sinh r\,\hat a_I^{\mathrm{in}\dagger},\\
    \hat a_I^{\mathrm{out}} & = \cosh r\,\hat a_I^{\mathrm{in}}+\sinh r\,\hat a_S^{\mathrm{in}\dagger},
\end{split}
\label{eq:ideal_twomode_map}
\end{equation}
where $r=g_3L$ is the interaction strength accumulated over the device length $L$, $g_3$ is the three-wave-mixing coupling per unit length, and $G=\cosh^2r$ is the phase-insensitive signal power gain. Eq.~\eqref{eq:ideal_twomode_map} demonstrates parametric generation of signal-idler correlations which, when appropriately detected, permit phase-sensitive joint detection of the two outputs.

\subsection{Accessing the Symmetric Collective Quadratures}
\label{sec:collective_quadratures}
Starting with photon-normalized mode quadratures $\hat X_j=(\hat a_j+\hat a_j^\dagger)/\sqrt2$ and $\hat P_j=(\hat a_j-\hat a_j^\dagger)/(i\sqrt2)$, each with vacuum variance $1/2$, the symmetric collective quadratures (SCQs) are defined as \cite{houde2019loss}
\begin{equation}
    \hat X_\pm=\frac{\hat X_S\pm\hat X_I}{\sqrt2},
    \qquad
    \hat P_\pm=\frac{\hat P_S\pm\hat P_I}{\sqrt2}.
\label{eq:symmetric_collective_quadratures}
\end{equation}
An IQ mixer with $\omega_{LO}=\omega_p/2$ translates the output modes to opposite IF frequencies, giving $\hat A_{IF}=\hat a_S^{\mathrm{out}}e^{i\Delta t}+\hat a_I^{\mathrm{out}}e^{-i\Delta t}$. Taking its Hermitian real and imaginary components yields, apart from a common conversion factor,
\begin{equation}
\begin{split}
    \hat A_{IF}^I & = \hat X_+^{\mathrm{out}}\cos(\Delta t)-\hat P_-^{\mathrm{out}}\sin(\Delta t),\\
    \hat A_{IF}^Q & = \hat P_+^{\mathrm{out}}\cos(\Delta t)+\hat X_-^{\mathrm{out}}\sin(\Delta t).
\end{split}
\label{eq:collective_mixer_projection}
\end{equation}
Thus the aligned $I$ port accesses the amplified pair $(\hat X_+,\hat P_-)$, while $Q$ accesses the deamplified pair $(\hat X_-,\hat P_+)$. The two members of each pair have equal noise spectra for the ideal coherent and vacuum inputs considered here. Sweeping the pump-LO relative phase, $\theta$, rotates these responses between ports. In this case $\delta\theta=\theta-\theta_0$ denotes the rotation away from alignment, with $\theta_0$ absorbing fixed interaction and propagation phases. The TWPA generates the signal-idler correlations, while mixer demodulation at $\omega_{LO} = \omega_p/2$ (\textit{midpoint phase-referenced detection}) coherently combines the paired sidebands to access the SCQs -- one of which is deamplified and serves as the origin of \textit{squeezing}. Both are essential to the squeezing measurement implemented here. For the squeezed SCQ when the modes considered describe a non-degenerate subspace these are often referred to as a two-mode squeezed vacuum. Appendix~\ref{app:covariance_detection} shows how this projection retains the noise-reducing covariance.

\subsection{Phase-Sensitive Gain of a Coherent Probe}
For a unit-amplitude coherent signal and an unseeded idler (only a signal probe is injected), the expectation values of Eq.~(\ref{eq:ideal_twomode_map}) give $A_{IF}^I=e^r\cos(\Delta t)$ and $A_{IF}^Q=e^{-r}\sin(\Delta t)$ at phase alignment, as illustrated in Fig.~\ref{fig:ball_and_stick}. Squaring these amplitudes relative to the pump-off probe gives the linear phase-sensitive gains 
\begin{equation}
\begin{split}
    \mathbb{G}_\pm & = \left(\sqrt G\pm\sqrt{G-1}\right)^2=e^{\pm2r},\\
    \mathcal G_\pm & = 10\log_{10}\mathbb{G}_\pm.
\end{split}
\label{eq:ideal_quadrature_gains}
\end{equation}
Consequently, for an ideal phase-sensitive amplifier $\mathbb{G}_-=1/\mathbb{G}_+$. Experimentally, we assess deamplification -- which is our proxy for squeezing in the initial tuneup -- by sweeping $\theta$ and $\Delta$ and extract the on/off gain from the ratio of integrated probe-tone PSDs,
\begin{equation}
    \mathcal G(\theta,\Delta)=10\log_{10}\left[
    \frac{\displaystyle\int_{\omega_{det}-\delta\omega}^{\omega_{det}+\delta\omega}P^{\mathrm{on}}(\theta,\Omega)\,d\Omega}
    {\displaystyle\int_{\omega_{det}-\delta\omega}^{\omega_{det}+\delta\omega}P^{\mathrm{off}}(\theta,\Omega)\,d\Omega}\right].
    \label{eq:psd_tone_integration}
\end{equation}
Here $\omega_{det}=|\Delta|$ and the integration band is $\pm20$~kHz about the IF tone. Coherent probes at power levels many orders of magnitude above the vacuum are readily accessible and it is this feature that enables this as a rapid pump/phase tuneup procedure.

\subsection{Extension to an Arbitrary Input State}
Consider an arbitrary input quantum state, $\ket{\psi}$, which can be expanded in a coherent state basis. For the signal-idler product states $\ket{\boldsymbol\beta}=\ket{\beta_S}\otimes\ket{\beta_I}$ and integration measure $d\mu(\boldsymbol\beta)=d^2\beta_S\,d^2\beta_I/\pi^2$, completeness and the annihilation operator eigenvalue relation give
\begin{equation}
\begin{split}
    \ket{\psi} & = \int d\mu(\boldsymbol\beta)\,\ket{\boldsymbol\beta}\braket{\boldsymbol\beta|\psi},\\
    \hat a_j & = \int d\mu(\boldsymbol\beta)\,\beta_j\ket{\boldsymbol\beta}\bra{\boldsymbol\beta},\quad j=S,I.
\end{split}
\label{eq:coherent_basis_summary}
\end{equation}
Substituting Eq.~(\ref{eq:coherent_basis_summary}) into Eq.~(\ref{eq:ideal_twomode_map}) and forming the SCQs combines the signal-idler weights as $\cosh r\pm\sinh r=e^{\pm r}$, giving
\begin{equation}
\begin{split}
    \hat X_\pm^{\mathrm{out}} & = e^{\pm r}\!\int d\mu(\boldsymbol\beta)\,
    \operatorname{Re}(\beta_S\pm\beta_I)\ket{\boldsymbol\beta}\bra{\boldsymbol\beta},\\
    \hat P_\pm^{\mathrm{out}} & = e^{\mp r}\!\int d\mu(\boldsymbol\beta)\,
    \operatorname{Im}(\beta_S\pm\beta_I)\ket{\boldsymbol\beta}\bra{\boldsymbol\beta}.
\end{split}
\label{eq:coherent_collective_output}
\end{equation}
For each coherent product input, $\operatorname{Re}(\beta_S\pm\beta_I)$ and $\operatorname{Im}(\beta_S\pm\beta_I)$ are its mean input SCQs. The real sum and imaginary difference are amplified by $e^r$, while the real difference and imaginary sum are deamplified by $e^{-r}$. The integrals in Eq.~(\ref{eq:coherent_collective_output}) are precisely $\hat X_\pm^{\mathrm{in}}$ and $\hat P_\pm^{\mathrm{in}}$, so $\operatorname{Var}(\hat X_-^{\mathrm{out}})=e^{-2r}\operatorname{Var}(\hat X_-^{\mathrm{in}})$, with the same reduction for $\hat P_+$. Thus any $r>0$ reduces these fluctuations for an input with finite quadrature variance, for an initially uncorrelated signal-idler pair. Appendix~\ref{app:coherent_basis} develops the full operator expansion and the corresponding transformation of each coherent basis state.

\subsection{From Deamplification to Vacuum Squeezing}
For independent vacuum inputs, $\ket{0}_S\otimes\ket{0}_I$, each SCQ initially has variance $1/2$. Considering an analogous coherent state expansion of the incident vacuum, the same deamplification physics is active on all coherent basis states and the TWPA (squeezer) therefore produces noise below vacuum at its output. We refer to the fields at the squeezer output as the squeezed \textit{source} fields. In photon-normalized units, $S_\pm^{\mathrm{src}}$, the source ratios with respect to the vacuum are defined as
\begin{equation}
    R_\pm^{\mathrm{src}}=2S_\pm^{\mathrm{src}},
    \qquad
    \mathcal R_\pm^{\mathrm{src}}=10\log_{10}R_\pm^{\mathrm{src}}.
\label{eq:source_noise_normalization}
\end{equation}
The ideal transformation gives \cite{houde2019loss}
\begin{equation}
    S_\pm^{\mathrm{src}}=\frac12e^{\pm2r},
    \qquad
    R_\pm^{\mathrm{src}}=e^{\pm2r}=\mathbb{G}_\pm.
\label{eq:ideal_source_spectra}
\end{equation}
The loss model below calculates the photon-normalized PSD $S_\pm^{\mathrm{src}}$, with vacuum of $1/2$ -- i.e. $S_\pm^{\mathrm{src}}$ describes and absolute level. The ratio $R_\pm^{\mathrm{src}}$ instead expresses the same PSD relative to vacuum. The receiver model in Eq.~\eqref{eq:detected_ratio} relates this source ratio to the measured pump-on/off PSD ratio. For vacuum input, Eq.~\eqref{eq:ideal_source_spectra} gives $S_-^{\mathrm{src}}<1/2$ for any $r>0$. See Appendix~\ref{app:vacuum_squeezing_theory} for the derivation.

\section{Lossy Broadband Squeezers}\label{sec:analytic_model}
In traveling wave squeezers gain and loss are distributed pseudo-continuum processes which may be analytically modeled using a Heisenberg-Langevin formalism \cite{houde2019loss} wherein throughout the device loss attenuates the signal and idler fields and injects vacuum fluctuations. Consider the equal signal-idler loss rate case $\kappa_S=\kappa_I=\kappa$. The SCQs defined in Eq.~(\ref{eq:symmetric_collective_quadratures}) evolve with position $x$ along the phase-matched TWPA according to
\begin{equation}
 \frac{\partial \hat X_\pm}{\partial x}
 =\frac{\pm\chi-\kappa/2}{v}\hat X_\pm +
  \frac{\sqrt{\kappa}}{v}\hat V_{\pm}(x).
\label{eq:distributed_langevin}
\end{equation}
Here $\hat V_\pm$ are independent vacuum loss-port inputs, $v$ is the propagation velocity, and $\chi/v=g_3$ in the ideal 3WM model above. Writing $r=\chi L/v$, $k=\kappa L/v$, and $\lambda_\pm=\pm2r-k$, the photon-normalized output spectra for vacuum inputs are
\begin{equation}
 S_\pm^{\mathrm{src}}
 =\frac{1}{2}\left[
 e^{\lambda_\pm}
 +k\frac{e^{\lambda_\pm}-1}{\lambda_\pm}
 \right].
\label{eq:distributed_variances}
\end{equation}
For vacuum inputs and the real phase-matched coupling used here, the $\hat P_\mp$ spectra equal the corresponding $\hat X_\pm$ spectra, including when the signal and idler losses differ. The same identification of the phase-aligned port spectra with $S_\pm^{\mathrm{src}}$ therefore applies.

For an ideal lossless squeezer, $R_-^{\mathrm{src}}=2S_-^{\mathrm{src}}=\mathbb{G}_-=1/\mathbb{G}_+$, as established in Sec.~\ref{sec:sqz_theory}. Measurements of the coherent gains therefore determine $r$ and predict the vacuum squeezing in that limit. For real squeezers the experimenter also requires measurement of the insertion loss, yielding $k$, because the injected fluctuations in Eq.~(\ref{eq:distributed_variances}) contribute to the output noise. Frequently, it is convenient to measure the \textit{on/off gain}, the ratio of the pumped TWPA transmission to its unpumped transmission. Under the uniform symmetric-loss assumptions above, the coherent gains are
\begin{equation}\label{eq:true_pi_ps_gains}
	\begin{aligned}
		G^{\mathrm{on/off}}&=\cosh^2r,
		&\mathbb{G}_\pm^{\mathrm{on/off}}&=e^{\pm2r},\\
		G^{\mathrm{true}}&=e^{-k}\cosh^2r,
		&\mathbb{G}_\pm^{\mathrm{true}}&=e^{\pm2r-k}.
	\end{aligned}
\end{equation}
Thus on/off gain exceeds true gain by the unpumped insertion loss, but still provides a measure of $r$. The measured gain and loss together determine the source PSD; neither the true nor the on/off coherent gain alone includes the loss-port noise. The corresponding decibel gains are $\mathcal G_\pm^{\mathrm{on/off,true}}=10\log_{10}\mathbb{G}_\pm^{\mathrm{on/off,true}}$. We implement the coherent-tone measurement protocol in Sec.~\ref{sec:ppump_phase_sweep}.

\begin{figure}[tb]
	\centering
	\includegraphics[width=0.48\textwidth]{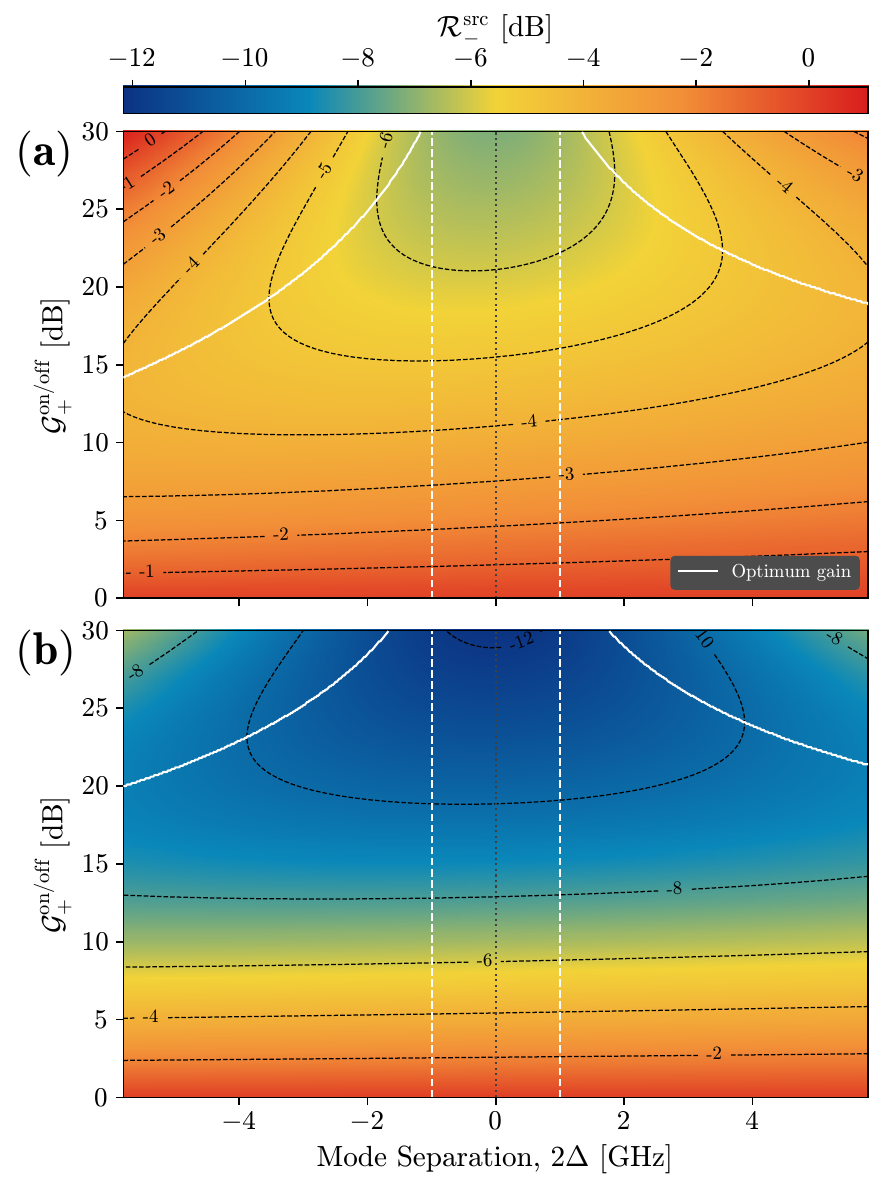}
	\caption{Distributed-loss prediction for squeezer-output vacuum squeezing, $\mathcal{R}_-^{\mathrm{src}}$. The ordinate is the coherent-tone amplified-quadrature on/off gain, $\mathcal{G}_+^{\mathrm{on/off}}$, in decibels. \textbf{(a)} Original device with insertion-loss slope 1.1~dB/GHz. \textbf{(b)} Lower-loss vacuum-squeezing device with slope 0.3~dB/GHz. Both use a 12.8-GHz pump, vacuum input and loss baths, and zero phase mismatch. Solid white traces mark interior optimum gains; the dotted line marks degeneracy. Dashed white vertical lines at $2\Delta=\pm1$~GHz mark the boundaries of the acquisition band from 5.9~GHz to 6.9~GHz. The model excludes intermodulation products, pump depletion, nonlinear loss and other potential breakdown mechanisms.}
	\label{fig:analytic_sqz_loss_comparison}
\end{figure}

Now consider the weak asymmetric loss case and define $\kappa_{S,I}=\bar\kappa\pm\epsilon$, $\bar k=\bar\kappa L/v$, $\delta=\epsilon L/v$, and $\widetilde r=\sqrt{r^2+(\delta/2)^2}$. The PSD of the same equal-weight SCQ $\hat X_-$ becomes
\begin{equation}
	\begin{split}
		S_-^{\mathrm{src}}
		&\simeq
		\frac{\bar k+2r\exp[-(2\widetilde r+\bar k)]}
		{2(\bar k+2r)}\\
		&\quad+
		\frac{\delta^2\exp(2\widetilde r-\bar k)}
		{16r(2r-\bar k)}.
	\end{split}
	\label{eq:v6_houde_asym}
\end{equation}
The second term is amplified noise which is \textit{leaked} into $S_-$ -- eventually overwhelming the squeezing process. This corresponds to squeezing breakdown due solely to asymmetric loss and, in general, limits the dynamic bandwidth over which a TWPA can create squeezed vacuua.

For a fixed device, increasing the pump strength increases $r$ while holding $\bar k$ and $\delta$ static. The critical rate -- beyond which additional infinitesimal gain degrades rather than increases squeezing -- is the minimum of $S_-^{\mathrm{src}}$, defined by $\partial S_-^{\mathrm{src}}/\partial r=0$. In the small-asymmetry limit, taking $\widetilde r\simeq r$ and neglecting the exponentially decaying input-vacuum contribution in Eq.~\eqref{eq:v6_houde_asym}, this critical gain rate, $r_c$, is
\begin{equation}
	\frac{\delta^2 e^{2r_c-\bar k}}{16r_c(2r_c-\bar k)}
	\left(2-\frac{1}{r_c}-\frac{2}{2r_c-\bar k}\right)
	\simeq \frac{\bar k}{(\bar k+2r_c)^2}.
	\label{eq:asymmetry_gain_turnover}
\end{equation}
This balances the increasing amplified leakage against the decreasing distributed-loss noise floor. The condition applies above, and away from, $2r_c=\bar k$, where the small-asymmetry approximation fails.

For $r_c \gg \bar k$, the critical rate expression simplifies to $\delta^2 e^{2r_c-\bar k}\simeq4\bar k$, and we can arrive at an approximate expression relating to the critical amplified-quadrature gain
\begin{equation}
	\mathbb{G}_{+,c}^{\mathrm{true}}\simeq\frac{4\bar k}{\delta^2},
	\qquad
	\mathbb{G}_{+,c}^{\mathrm{on/off}}\simeq\frac{4\bar k e^{\bar k}}{\delta^2}.
	\label{eq:asymmetry_gain_budget}
\end{equation}
At fixed mean loss, doubling the loss asymmetry therefore lowers the estimated critical gain by 6~dB.

Fig.~\ref{fig:analytic_sqz_loss_comparison}(a) and (b) show the analytic squeezing prediction for two squeezers studied in the following sections with insertion-loss slopes of 1.1~dB/GHz and 0.3~dB/GHz, respectively. For each signal-idler pair, the slope determines both the mean loss and the loss difference between the two frequencies.

\section{Noisy Detection of Squeezed Vacuua}
\label{sec:noisy_detection}
Finite-added-noise amplification chains place limits on the minimum detected squeezing level at the measurement chain's output at room temperature. Let $N_{\mathrm{sys}}$ denote the chain-added noise referred to the squeezer output, excluding the input vacuum half quantum. The total input-referred pump-off noise is therefore $N_{\mathrm{tot}}=1/2+N_{\mathrm{sys}}$. We characterize the HEMT-dominated receiver chain by its measurement efficiency, normalized to the high-gain phase-preserving standard quantum limit~\cite{bultink2018general,wang2025high},
\begin{equation}
 \eta_{\mathrm{meas}}
 =\frac{1}{N_{\mathrm{sys}}+1/2}
 =\frac{1}{N_{\mathrm{tot}}}.
 \label{eq:measurement_efficiency}
\end{equation}
An ideal amplification chain would demonstrate $N_{\mathrm{sys}}=1/2$ (the quantum limit of \textit{added} noise), $N_{\mathrm{tot}}=1$ (the standard quantum limit of noise), and $\eta_{\mathrm{meas}}=1$, but Eq.~\eqref{eq:measurement_efficiency} applies to the HEMT frontend used here for vacuum squeezing. For a stationary receiver whose gain and added noise do not change between squeezer pump-on and pump-off acquisitions, the detected PSD ratio is
\begin{equation}
 \begin{split}
 R_\pm^{\mathrm{det}}
 &=\frac{S_\pm^{\mathrm{src}}+N_{\mathrm{sys}}}
 {1/2+N_{\mathrm{sys}}}\\
 &=1+\frac{\eta_{\mathrm{meas}}}{2}\bigl(R_\pm^{\mathrm{src}}-1\bigr).
 \end{split}
 \label{eq:detected_ratio}
\end{equation}
Following the source-noise convention of Eq.~(\ref{eq:source_noise_normalization}), we write the detected decibel levels as $\mathcal R_\pm^{\mathrm{det}}=10\log_{10}R_\pm^{\mathrm{det}}$.

Receiver noise moves both detected PSD ratios towards unity, reducing the observable contrast in the amplified and squeezed SCQs. For a coherent tone whose integrated power remains well above the receiver noise, this effect on the gain measurement is negligible. With vacuum input, however, the source quantities to reconstruct are $S_\pm^{\mathrm{src}}$ or $R_\pm^{\mathrm{src}}$, not the coherent gains $\mathbb{G}_\pm$.

\begin{figure}[tb]
	\centering
	\includegraphics[width=0.49\textwidth]{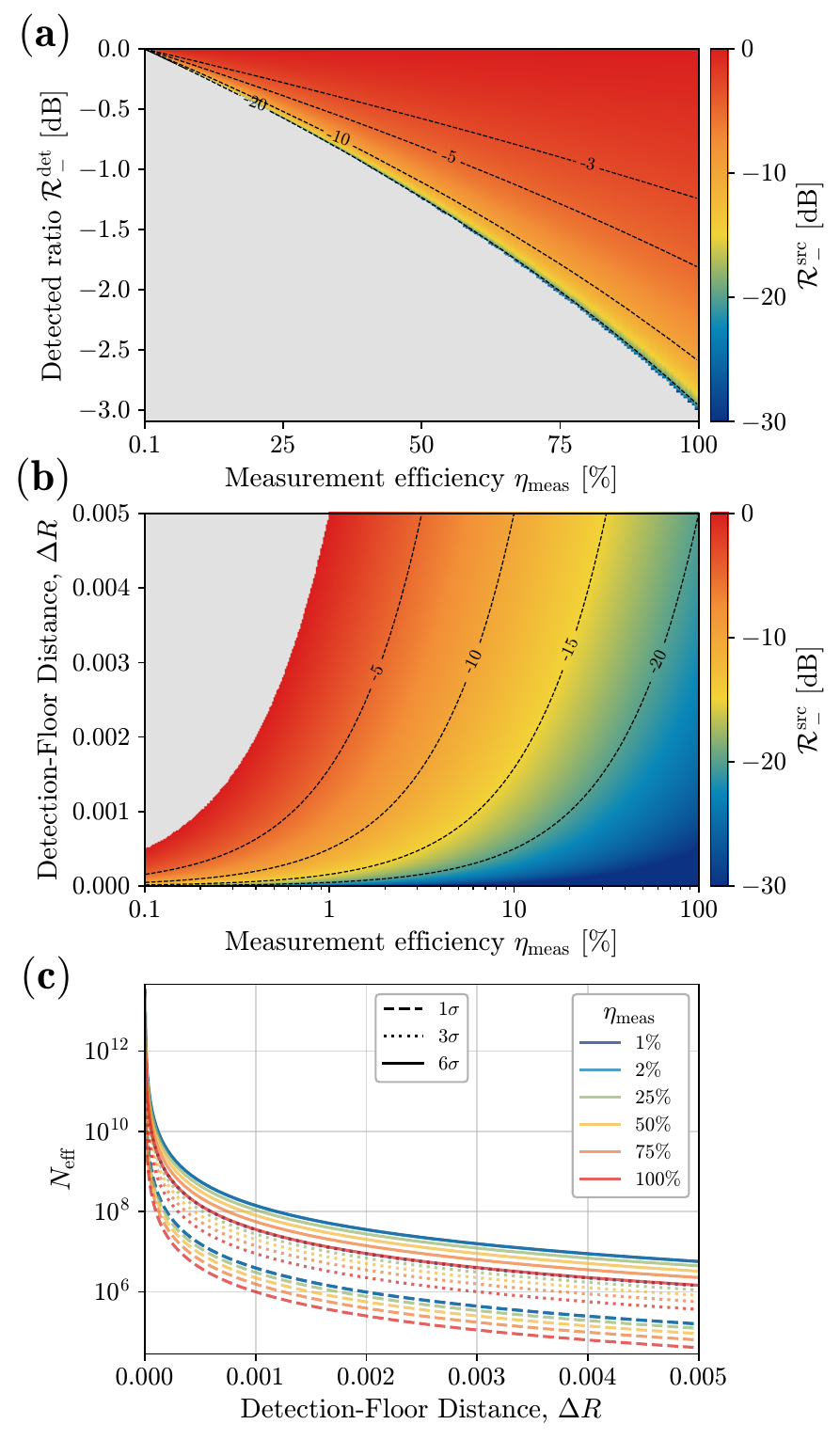}
	\caption{Squeezing reconstruction and statistical precision versus measurement efficiency. \textbf{(a)} Reconstructed source level $\mathcal{R}_-^{\mathrm{src}}$ versus $\eta_{\mathrm{meas}}$ and  detected level $\mathcal{R}_-^{\mathrm{det}}$. The gray region denotes unphysical $R_-^\mathrm{det} < R_{\mathrm{floor}}=1-\eta_{\mathrm{meas}}/2$. \textbf{(b)} Source squeezing reconstruction as a function of the detection-floor distance, $\Delta R$. \textbf{(c)} Effective total number of measurements, $N_{\mathrm{eff}}$, required to statistically resolve $\Delta R\geq z\sigma_R$, where $z$ is an integer and $\sigma_R$ denotes the PSD power ratio uncertainty.}
	\label{fig:reconstruction_measurement_budget}
\end{figure}

A consequence of finite receiver noise is the subsequent minimum physically-detectable ratio
\begin{equation}
 R_{\mathrm{floor}}
 =\frac{N_{\mathrm{sys}}}{1/2+N_{\mathrm{sys}}}
 =1-\frac{\eta_{\mathrm{meas}}}{2}.
 \label{eq:detection_floor}
\end{equation}
Characterization of the amplifier chain added noise yields $\eta_\text{meas}$ and permits reconstruction of the photon-normalized SCQ PSDs and their vacuum-normalized ratios at the squeezer output by inverting Eq.~(\ref{eq:detected_ratio}):
\begin{equation}
 \begin{split}
 S_\pm^{\mathrm{src}}
 &=\frac12+\left(\frac12+N_{\mathrm{sys}}\right)
 \bigl(R_\pm^{\mathrm{det}}-1\bigr),\\
 R_\pm^{\mathrm{src}}
 &=1+\bigl(1+2N_{\mathrm{sys}}\bigr)
 \bigl(R_\pm^{\mathrm{det}}-1\bigr)\\
 &=\frac{2\bigl(R_\pm^{\mathrm{det}}-R_{\mathrm{floor}}\bigr)}
 {\eta_{\mathrm{meas}}}.
 \end{split}
 \label{eq:receiver_inversion}
\end{equation}
The reconstructed squeezing, $\mathcal{R}_-^{\mathrm{src}}$, diverges to $-\infty$ as $R_-^\text{det} \rightarrow R_\text{floor}$ and detected ratios below the floor are disallowed. Further, distinguishing squeezing of increasing strength at fixed, finite, $\eta_\text{meas}$ requires ever increasing averaging.

Fig.~\ref{fig:reconstruction_measurement_budget}(a) and (b) summarize experimental aspects of the source squeezing reconstruction. The total independent power estimates needed to resolve $\Delta R=R_-^{\mathrm{det}}-R_{\mathrm{floor}}$ at $z$ standard errors is 
\begin{equation}
 N_{\mathrm{eff}}\gtrsim4z^2\left(\frac{R_-^{\mathrm{det}}}{\Delta R}\right)^2
 \label{eq:receiver_precision_budget}
\end{equation}
where, in our case, each frequency PSD bin for both pump-on and pump-off cases is considered an independent measurement -- as well as each average. Fig.~\ref{fig:reconstruction_measurement_budget} shows these statistical estimates and demonstrates that at low measurement efficiency ($\eta_\text{meas} \lesssim 0.1$) approximately $10^6$ or more measurements are required to resolve squeezing. Additionally, as squeezing strength increases $\delta R$ tends to zero, and  the implication is not that squeezing detection becomes difficult to detect -- rather it is accurately assessing the strength of the reconstructed squeezing which is challenging.

\section{Experimental Results}
We begin our laboratory study using the dual-KTWPA setup depicted in Fig.~\ref{fig:simple_setup_sqz_heuristic}(e). Basic characterization of the dual-KTWPA system -- including critical current, phase-insensitive gain as a function of pump power and frequency, and 1~dB compression point -- is performed with each KTPWA operated independently and in tandem \cite{howe2026multi}. See Appendix~\ref{app:full_schematic} for the complete experimental schematic. \footnote{Commercial instruments and software are identified in this paper in order to adequately specify the experimental procedure. Such identification does not imply recommendation or endorsement by NIST, nor does it imply that the product identified is necessarily the best available for the purpose.}.

\subsection{Phase-Sensitive System Tuneup Using a Coherent Tone}
After basic system tuneup we begin to assess its phase-sensitive dynamics and demonstrate coherent tone phase-sensitive amplification measurements as a viable, rapid tool for tuning a TWPA into an optimal broadband squeezing state.

\begin{figure}
	\centering
	\includegraphics[width=0.48\textwidth]{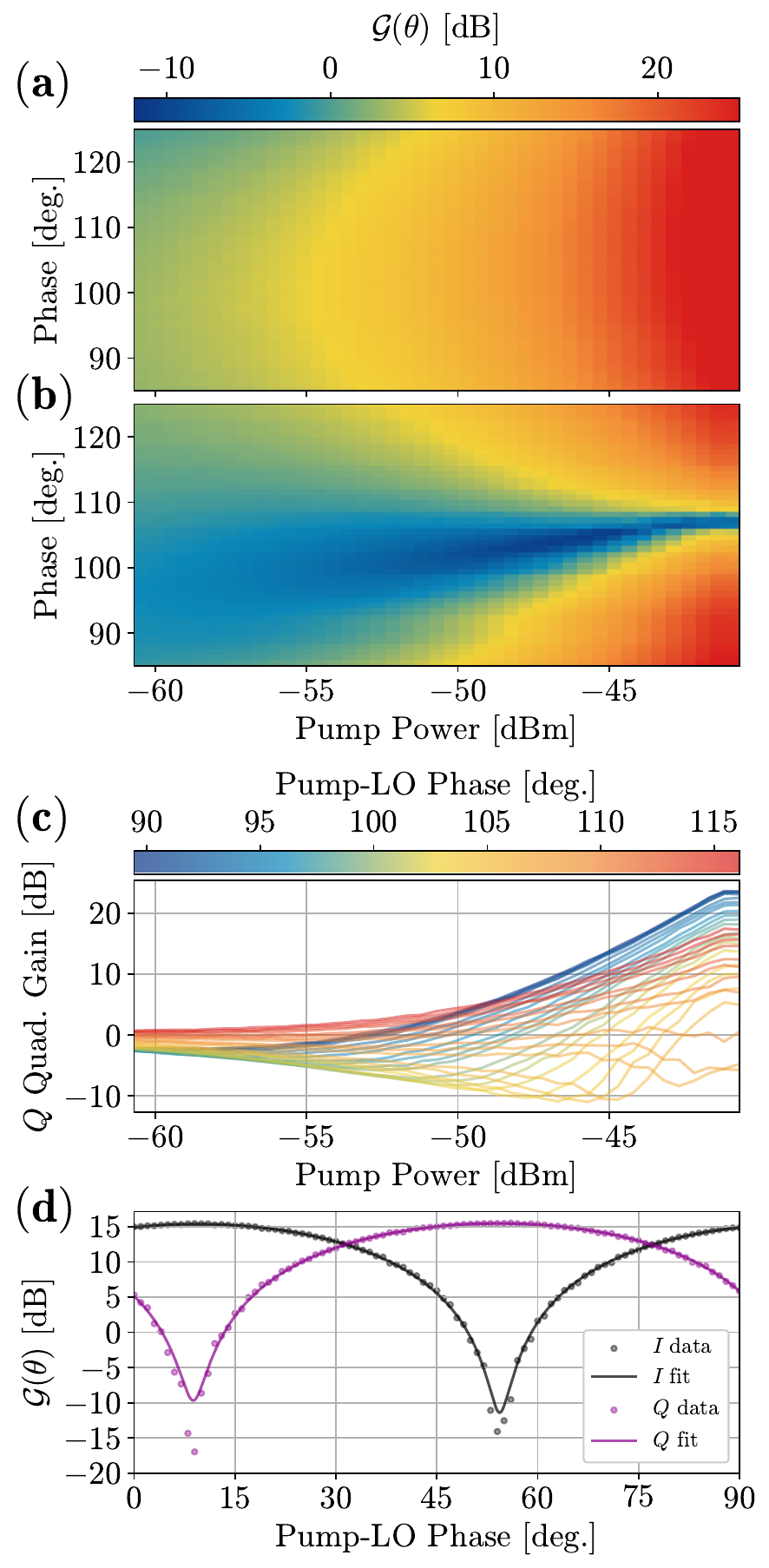}
	\caption{Coherent-tone tuneup. Panels (a)--(c) show a pump power and phase sweep at a fixed signal--idler mode separation of $2\Delta=60$~MHz. \textbf{(a)} Phase-sensitive gain where $\theta$ is set to approximately align the amplified collective response with the mixer $I$ port. \textbf{(b)} Same as (a) but with the deamplified response aligned with the $Q$ port. \textbf{(c)} Slices at constant phase near the optimal phase clearly showing the onset of phase-sensitive deamplification -- up to a maximum of -11~dB -- followed by an immediate breakdown and eventual complete failure to deamplify. The $x$ axes denote the pump power at the squeezer's input. \textbf{(d)} Separate high-resolution phase sweep at optimal power showing interchangeable alignment of the amplified and deamplified response at each mixer port as the generator phase $\theta$ is varied.}
	\label{fig:ppump_phase_sweep}
\end{figure}

\subsection{Pump Power and Phase Sweep -- Coherent Probe Tone \label{sec:ppump_phase_sweep}}
At small mode separations, the signal and idler sample nearby frequencies and can experience nearly equal gain ($G_i/G_s\approx1$) \cite{howe2025kinetic}. In the distributed-loss model of Sec.~\ref{sec:analytic_model}, a small difference in the signal and idler losses suppresses the idler leak term in Eq.~\eqref{eq:v6_houde_asym} \cite{houde2019loss}. When this leakage is weak, nonlinear loss and higher-order parametric mixing can limit deamplification at high pump powers \cite{yurke2006performance}.

Thus, the first step we perform in squeezer tuneup is a pump power and pump-LO phase sweep with the coherent probe at a fixed mode separation. This reveals the approximate deamplification breakdown pump power and optimal pump-LO phase which aligns the amplified and deamplified SCQs with the $I$ and $Q$ mixer outputs. Fig.~\ref{fig:ppump_phase_sweep}(a--c) shows the results at $2\Delta=60$~MHz. The separate phase sweep in Fig.~\ref{fig:ppump_phase_sweep}(d) shows over 10~dB of deamplification at optimal pump power. 

\begin{figure*}[tb]
    \centering
    \includegraphics[width=0.99\textwidth]{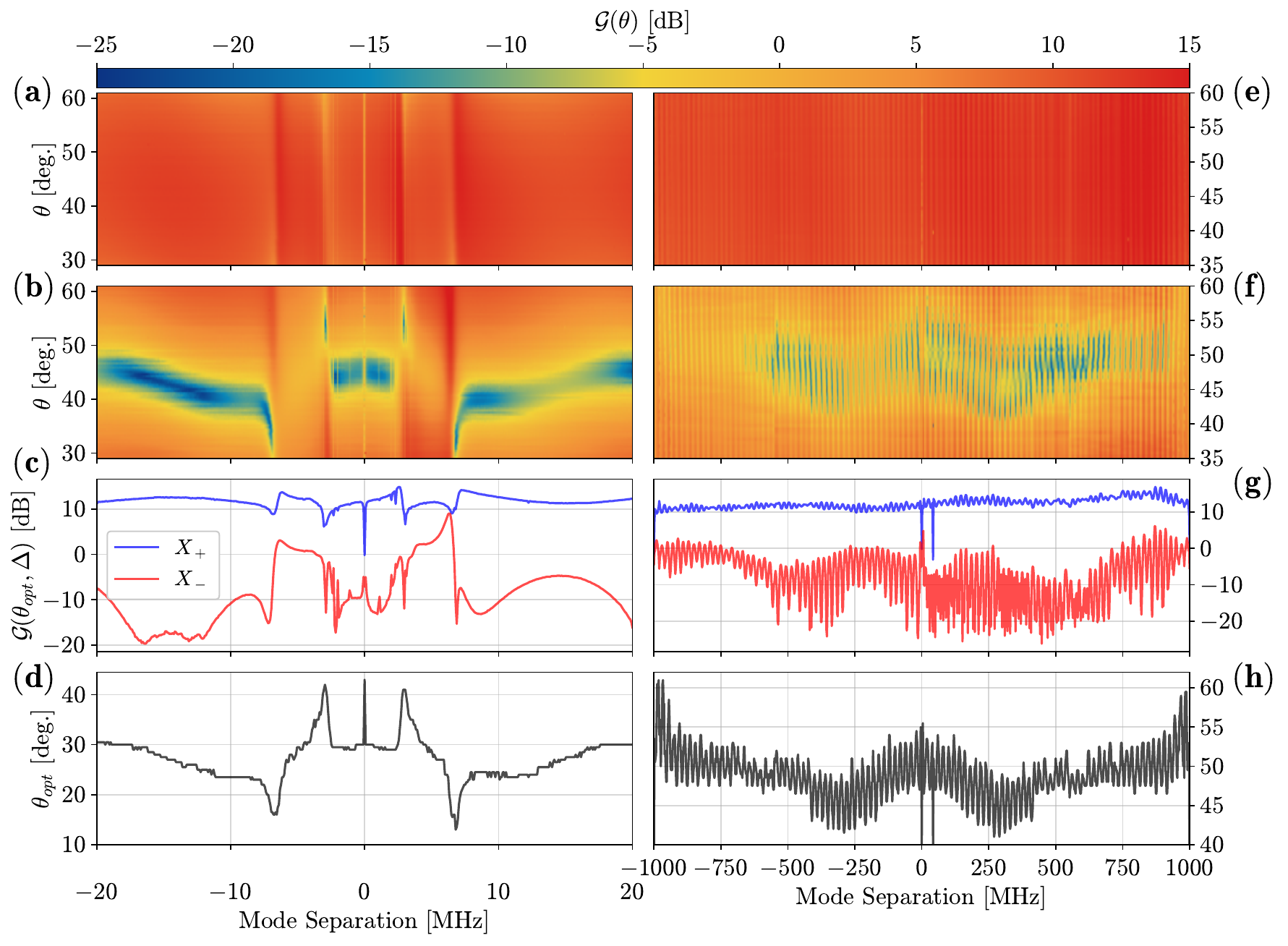}
    \caption{Coherent tone phase-sensitive gain measurement versus pump-LO phase and mode separation. \textbf{(a,~b)} Amplified (a) and deamplified (b) quadrature gains at small mode separations ($|2\Delta|\leq20$~MHz). \textbf{(c)} Amplified and deamplified quadrature gains at the \textit{optimal phase}. This is the phase, which generally depends on the mode separation, yielding the highest squeezing. \textbf{(d)} Optimal phase over the same range. \textbf{(e--h)} Corresponding results over the full mode separation range. Oscillations in the optimal deamplified quadrature gain and optimal phase result from the squeezer gain ripple and corresponding signal-idler gain asymmetry.}
    \label{fig:squeezing_master}
\end{figure*}

This measurement also reveals that the amplified quadrature on/off gain at which squeezing breakdown is expected to occur in this device is 15~dB (for this mode separation). Performing this power and phase sweep measurement at a variety of mode separations universally reveals that deamplification breakdown in our KTWPA devices occurs at appreciably lower gain than when the phase-insensitive added noise reaches its minimum over the widest band \cite{howe2025kinetic}. In general the breakdown pump power (or gain) is also a function of the mode separation but with a corresponding trend that larger mode separations ($\gtrsim 100$~MHz) break down at lower pump powers ($\sim 3$~dBm lower than in Fig.~\ref{fig:ppump_phase_sweep}). The distributed-loss model explains this trend through the growth of the idler leak in Eq.~\eqref{eq:v6_houde_asym} as the signal and idler losses diverge \cite{houde2019loss}. Thus, operating the squeezer with the widest squeezing bandwidth involves balancing the pump power with the squeezing breakdown point over the largest mode separations.

However, this is not the complete picture. Tracking the evolution of the amplifier chain output coherent tone as the squeezer pump power is ramped also reveals significant harmonic distortion whose onset is approximately commensurate with spurious re-amplification along the deamplified quadrature axis (see Appendix~\ref{app:coherent_tone_dynamics}).

We repeat this pump power and phase sweep measurement at various mode separations and pump frequencies -- attempting to create the flattest true gain to eliminate the idler-leak over the largest range of mode separations -- to extract the optimal squeezer pump settings. In our case, \textit{optimal} refers to the operating point consistently yielding the strongest and most wideband deamplification.

\subsection{Coherent Tone Mode Separation Sweeps \label{sec:coherent_sqz_detuning_sweeps}}
Next, with optimal pumping configured, we characterize the squeezer's operating point over our acquisition system's full bandwidth. At fixed pump frequency and power, we first sweep the coherent probe frequency and pump--LO phase over small mode separations ($|2\Delta|\leq20$~MHz). Fig.~\ref{fig:squeezing_master}(a,b) show the amplified and squeezed quadrature gains. This measurement is used to refine pump settings, specifically frequency, to provide the flattest true gain near $\omega_p / 2$. We find that the pump frequency which consistently yields the most uniform deamplification over this range corresponds to phase-insensitive on/off gain profiles which are modestly asymmetric and provide an increasing on/off gain with frequency to compensate for the squeezer's insertion loss. 

Fig.~\ref{fig:squeezing_master}(c) shows the quadrature gains at the \textit{optimal generator phase}, $\theta_{opt}$, corresponding to the phase setting at which deamplification is maximized for a given mode-separation, and Fig.~\ref{fig:squeezing_master}(d) shows the extracted optimal phase. Here we demonstrate strong deamplification over tens of megahertz, but also observe significant structure with respect to mode-separation. While there are theoretical foundations that can generate this complex phase-sensitive behavior in TWPAs, the exact microphysics at work is unconfirmed and the topic of future investigations. These theories include asymmetric \cite{houde2019loss} and nonlinear \cite{yurke2006performance} loss, and reflection-induced spurious gain and intermodulation interactions \cite{kern2023reflection}.

Next, we extend the sweep to the full acquisition bandwidth, as shown in Fig.~\ref{fig:squeezing_master}(e--h). Again this is an iterative process requiring the variation of four parameters (pump frequency, pump power, and mode-separation; plus pump-LO phase sweeps) to extract optimal wideband performance over the acquisition system's bandwidth. The small mode separation scan also identifies the best broadband pump setting among those tested. We reveal that the mode separation deamplification spectrum is both rich and broadband. Indeed, coherent deamplification exceeding 20~dB is achieved at certain mode separations (given this tuning), but significant oscillations spoil its continuous nature over the entire measurement band. However, we demonstrate a large range of mode-separations for which $\mathcal{G}(\theta_{opt}, \Delta) < 0$. This behavior extends out to the Nyquist limit of the digitizer ($2 \Delta = 1$~GHz) and is expected to continue beyond as the squeezer maintains similar gain over approximately twice this bandwidth.

For the device shown in Fig.~\ref{fig:squeezing_master} phase-sensitive oscillations correspond to the gain ripple in a nontrivial way. For $\Delta < 0$ peaks in the amplified quadrature correspond to minima in the deamplified quadrature, whereas for $\Delta > 0$ the opposite is generally true. There are regions of multiple periodicity in the deamplified quadrature ripple for which this generalization is somewhat confounded. Finally, we note that the performance of the squeezer (the 1st-stage KTWPA) is independent of the operating state of the 2nd-stage KTWPA and the on/off extraction technique removes details regarding details of the 2nd-stage gain.

\subsection{Bandwidth Impact of Pump Tuning}
As previously discussed, the wideband phase-sensitive amplification of these KTWPAs, which are of course non-ideal, is a sensitive function of the tuning point due to its impact on the signal-idler gain asymmetry. This manifests both via gain ripple and the degrees to which the gain asymmetry (in the smoothed sense) can be compensated for via pump frequency tuning. It also likely depends on whether the gain ripple may be located symmetrically about $\omega_p / 2$, but we have not explicitly verified this. The first-stage KTWPA device in our setup displays atypically large gain ripple for our amplifiers, while the second-stage device is more representative. By circumventing the first-stage KTWPA and operating the second-stage KTWPA as the squeezer (i.e. we inject the probe tone directly into the second-stage KTWPA's input) we obtain similar deamplification levels compared to Fig.~\ref{fig:squeezing_master} with a flatter dependence on mode-separation and decreased gain ripple influence.

\begin{figure}[t]
    \centering
    \includegraphics[width=0.48\textwidth]{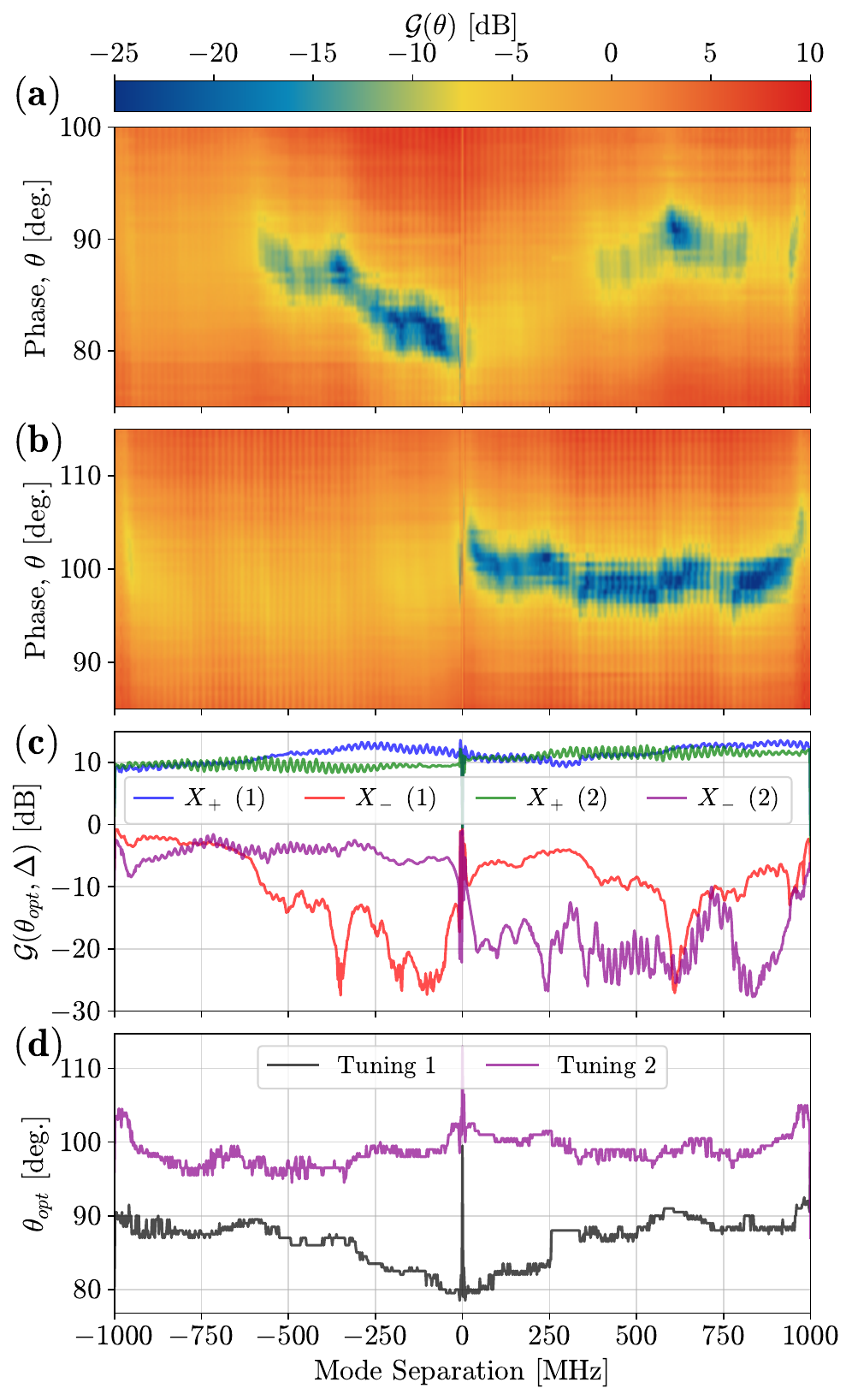}
    \caption{Bandwidth-optimized second-stage KTWPA phase-sensitive performance. \textbf{(a)} Deamplified quadrature gain as a function of pump-LO phase and mode separation tuned to yield the widest \textit{negative} mode separation bandwidth ($f_p = 13.59$~GHz). \textbf{(b)} Same as (a) but showing maximum \textit{positive} mode separation bandwidth ($f_p = 13.94$~GHz). For both scans we show only the deamplified response for brevity. \textbf{(c)} Optimal phase gains for both quadratures, as a function of mode separation, corresponding to the sweeps of (a) and (b). Examining the amplified quadrature trends and signal-idler asymmetry demonstrates that when the linear gain ratio $\mathbb{G}_{i,+}/\mathbb{G}_{s,+}$ is greater than unity deamplification is impeded or destroyed, while for the sub-unity case strong deamplification is created. \textbf{(d)} Optimal phase vs mode separation.}
    \label{fig:squeezing_kit2_alt_tunings}
\end{figure}

Results of operating the second-stage KTWPA as the squeezer are shown in Fig.~\ref{fig:squeezing_kit2_alt_tunings} for two different pump frequencies after independently optimizing the pump power. In this case the HEMT becomes the second-stage amplifier and we simply leave the first KTWPA unbiased and unpumped. Neither tuning point while using the second KTWPA as the squeezer shows continuous, strong squeezing over the entire measurement bandwidth, but these two sweeps demonstrate large dynamic bandwidths over which better than 10~dB of deamplification may be achieved over all frequencies in the band. The subtle change in the signal-idler gain asymmetry and its impact on deamplification is apparent from these data and underscores the importance of flat true gain tuning for wideband operation. Further, this strong deamplification is attainable at both positive and negative mode-separations -- i.e. depending on the experimenter's goals a straightforward retuning is possible.

As a final note, we draw attention to the fact that deamplification in excess of the expected value is observed with both KTWPA squeezers -- which has also been observed in Josephson junction TWPA squeezers \cite{qiu2023broadband}. For the ideal lossless model, Eq.~(\ref{eq:ideal_quadrature_gains}) requires $\mathbb{G}_-=1/\mathbb{G}_+$, or $\mathcal G_-=-\mathcal G_+$ in decibels. For both our devices under their respective optimal biases this ideal benchmark is approximately -15~dB. The systematic observation of deamplification beyond -15~dB, sometimes in excess of -25~dB, indicates that the ideal coherent-transfer model alone is insufficient; it does not establish an equal amount of vacuum-noise squeezing. Excess nonlinearity from two-level system defects in dielectrics for wideband parametric amplifiers are know to cause excess nonlinearities which can drive both amplification \cite{kaufman2023josephson} and frequency conversion \cite{peng2022x, peng2022floquet,wang2025high} simultaneously. Further, with the pump applied above the photonic bandgap to phase-match the 3WM gain process, it is possible for residual 4WM frequency conversion to be phase-matched and the bandwidths of these two processes will have some finite overlap. These processes may contribute to the excess coherent deamplification; their quantitative role is outside the scope of this work.

\subsection{Squeezing the Vacuum}
\label{sec:v6_vacuum}

\begin{figure*}[t]
	\centering
	\includegraphics[width=0.99\textwidth]{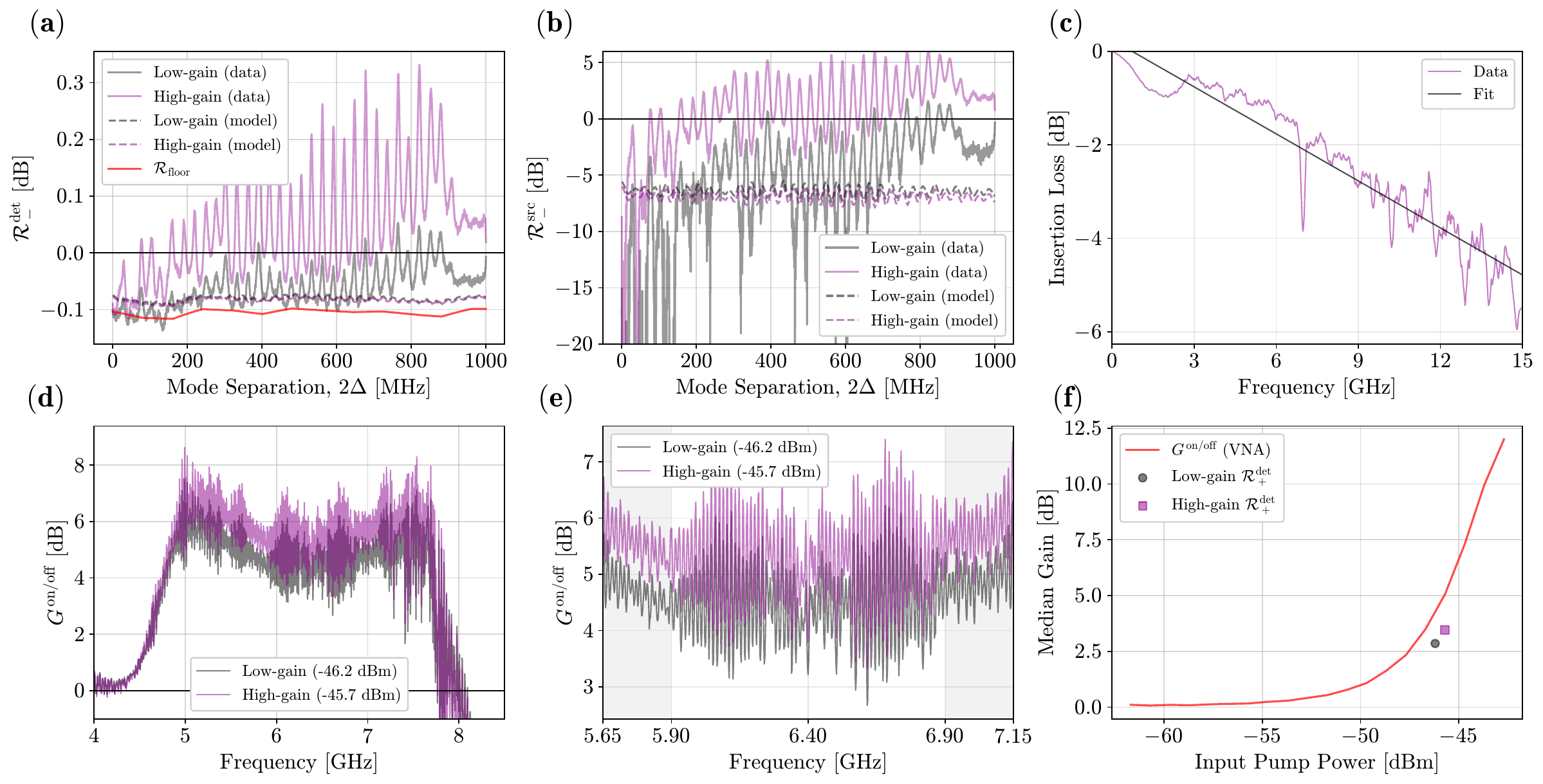}
	\caption{Detected and reconstructed vacuum squeezing spectra. \textbf{(a)} Solid lines show $\mathcal{R}_-^{\mathrm{det}}$ as a function of mode separation for low and high gain operation. Dashed lines show the model prediction obtained by fixing the interaction strength and loss from $G$ and the measured insertion loss, calculating the source PSD using Eq.~(\ref{eq:v6_houde_asym}), and applying the receiver model of Eq.~(\ref{eq:detected_ratio}). The red trace shows the expected maximum physically-detectable squeezing, $\mathcal{R}_{\mathrm{floor}}$, based on our system noise calibration. \textbf{(b)} Reconstructed squeezer-output squeezing levels, $\mathcal{R}_-^{\mathrm{src}}$, for the low and high gain tuning. Points where $R_-^{\mathrm{det}}<R_{\mathrm{floor}}$ are omitted. \textbf{(c)} Device insertion loss measured at 3~K, with the smoothed data in magenta and a linear fit in black. \textbf{(d)} VNA phase-insensitive on/off gain profiles at the low- and high-gain operating points. \textbf{(e)} Enlarged view of the gain profiles around the acquisition band, with frequencies outside the acquisition band shaded gray. \textbf{(f)} Squeezing acquisition band median VNA phase-insensitive on/off gain, $G^\text{on/off}$, versus pump power. Markers indicate the detected amplified SCQ level, $\mathcal{R}_+^{\mathrm{det}}$, using vacuum as the input for an optimal low gain point and a high gain tuning point.}
	\label{fig:v6_reconstruction}
\end{figure*}

The coherent-tone measurements above provide an expedient procedure for tuning the pump, bias, and pump--LO phase required for optimal phase-sensitive KTWPA operation, but coherent tone deamplification is not by itself a measurement of the squeezed vacuum. Using the KTWPA squeezers detailed above to demonstrate vacuum squeezing proved experimentally difficult because of their non-negligible, frequency-dependent insertion loss. Both the coherent tone characterization of Sec.~\ref{sec:ppump_phase_sweep} and \ref{sec:coherent_sqz_detuning_sweeps}, and the distributed-loss model presented in Sec.~\ref{sec:analytic_model} reveal particularly stringent requirements on the mean loss and the signal--idler loss asymmetry for strong, broadband squeezing. Further, the squeezing levels presented in Fig.~\ref{fig:analytic_sqz_loss_comparison} for the high loss cases only exceeds a modest -2~dB or -3~dB at amplified quadrature gains which exceed the breakdown gain -- indicating a strained experimental configuration for observation of wideband vacuum squeezing.

To improve broadband squeezing using a KTWPA we fabricated new devices which lower the insertion loss by increasing the amorphous silicon dielectric thickness from 100~nm to 150~nm. This dilutes the electric field strength in the dielectric and lowers the unit-length loss by more than a factor of three. Indeed, these new devices are well-described by a linear frequency-dependent loss of 0.3~dB/GHz -- compared to the 1.1~dB/GHz of the initial devices \cite{howe2025kinetic}.

We apply the same coherent tone phase-sensitive amplification bringup procedure detailed thus far to place the system in its most favorable operating regime to produce broadband squeezed vacuua. For this vacuum squeezing measurement, in order to reduce complexity (at the cost of system noise), the second-stage KTWPA is removed from the readout chain -- leaving the 4~K HEMT to set the receiver's noise floor. Once the desired $\mathcal{G}$ and $\theta$ are selected from the coherent tone measurements we present the vacuum as the squeezer's seminal field, by disabling the probe tone, and acquire many digitized timestreams. Mirroring the coherent tone case, each timestream is individually Fourier-transformed to estimate the single-sided power spectral density (PSD) of each SCQ and all PSDs are averaged for a total of 2500 averages. However in this case we omit the narrowband tone power integration of Eq.~\eqref{eq:psd_tone_integration} to obtain the PSD over the full detection bandwidth. We repeat the measurement protocol for the pump-on and pump-off case to extract the output power ratios pertaining to each respective SCQ:
\begin{equation}
	R_{\pm}^{\mathrm{det}}
	=\frac{\left\langle P_{\pm}^{\mathrm{on}}\right\rangle}
	{\left\langle P_{\pm}^{\mathrm{off}}\right\rangle},
	\label{eq:periodogram_ratio}
\end{equation}
where $P_\pm^{\mathrm{on/off}}$ are the digitizer PSDs and the brackets denote the ensemble average. The common digitizer-voltage-to-power calibration \cite{qiu2023broadband} and single-sided PSD normalization cancel in this ratio and, as in Sec.~\ref{sec:analytic_model}, the photon-normalized source PSD is $S_\pm^{\mathrm{src}}$ with vacuum level $1/2$. The native PSDs have a Fourier-bin spacing of approximately 953~Hz, set by each record's duration.

To construct the degree of squeezing at the squeezer output, characterization of the system noise is performed. We use a self-calibrating diffusive nanowire hot electron noise source \cite{howe2026multi, bergeal2012mesoscopic} located at the squeezer's output reference plane in a separate cooldown to exactly obtain the measurement efficiency at the squeezer output reference plane. We obtain an acquisition band mean system noise of $N_\text{sys}=20.4$~quanta; corresponding to a measurement efficiency of $\eta_{\mathrm{meas}} \simeq 4.8\%$. More details are provided in Appendix~\ref{app:hemt_noise}.

The source ratios are then reconstructed using Eq.~(\ref{eq:receiver_inversion}),
\begin{equation}
	\begin{split}
		R_{\pm}^{\mathrm{src}}
		&=2S_\pm^{\mathrm{src}}
		=1+\left(1+2N_{\mathrm{sys}}\right)
		\left(R_{\pm}^{\mathrm{det}}-1\right),\\
		\mathcal{R}_\pm^{\mathrm{src}}&=10\log_{10}R_\pm^{\mathrm{src}}.
	\end{split}
	\label{eq:v6_direct_reconstruction}
\end{equation}
Fig.~\ref{fig:v6_reconstruction}(a) shows the detected levels, ($\mathcal{R}_-^{\mathrm{det}}$) for a \textit{low-gain} and \textit{high-gain} setpoint, and the squeezing detection floor ($R_\text{floor}$) set by $\eta_\text{meas}$. The purpose of the high- and low-gain operating regimes is to clearly demonstrate the gain-amplified idler-leak physics which destroys squeezing for even modest mode separations. Instead, adjusting the gain to be only a few decibels lower grants wideband squeezing which is expected to extend beyond the bandwidth possible with the current room temperature hardware. Fig.~\ref{fig:v6_reconstruction}(b) displays the reconstructed squeezing spectrum at the squeezer output, $\mathcal{R}_-^{\mathrm{src}}$. Here we see broadband squeezing, with a mean of -4.8~dB, extending to the limits of our acquisition system bandwidth. Apparent in these data, and mirroring the coherent tone results, is the strong interplay between vacuum squeezing and gain ripple. Details of the processes at play which limit squeezed vacuua quality are the focus of forthcoming work relying on capability expansions of our coupled mode equation solver package \cite{twpasolver}.

We also use the framework of Sec.~\ref{sec:analytic_model} and VNA measurements of the phase-insensitive gain and insertion loss to cross-validate our squeezing reconstruction. From these quantities we extract both the parametric and loss rates, and inject them into Eq.~\eqref{eq:v6_houde_asym} to obtain the dashed curves of Fig.~\ref{fig:v6_reconstruction}(a) and (b). The phase-insensitive gain acquisition band median is shown in Fig.~\ref{fig:v6_reconstruction}(f) alongside the detected amplified quadrature gains.

\section{Conclusion}
We have performed the first wideband study of phase-sensitive operation in KTWPAs using both coherent probes and vacuum input fields. Coherent-tone measurements reveal deamplification over signal--idler mode separations up to 1~GHz and provide a rapid method for selecting the pump, bias, and phase conditions required for squeezing. We implement a low-insertion-loss KTWPA and, using the phase-sensitive coherent tone tuneup procedure, observe squeezing over a 1~GHz mode separation bandwidth with a mean squeezing level of -4.8~dB. Coupled with our characterization of the system measurement efficiency over the acquisition bandwidth, these results mark the broadest calibrated squeezing of any superconducting amplifier to-date -- with a squeezing strength competitive with state-of-the-art JTWPA squeezers.

We also uncover and experimentally detail the effects of asymmetric loss, leading to squeezing breakdown, which is an important consideration in implementation of large bandwidth squeezers. These results  establish KTWPAs as promising high-dynamic-range, magnetic-field-tolerant broadband squeezed illumination sources and enablers of beyond-quantum-limited detection. Applications range from superconducting quantum information, enhanced detector array readout, and rare physics experiments -- especially in settings requiring high dynamic range and large magnetic fields.

\begin{acknowledgments}
This work is supported by the NIST Innovations in Measurement Science program, the National Aeronautics and Space Administration (NASA) under Grant No. NNH18ZDA001N-APRA, the Department of Energy (DOE) Accelerator and Detector Research Program under Grant No. 89243020SSC000058, and DARTWARS, a project funded by the European Union’s H2020-MSCA under Grant No. 101027746. A.~Giachero is also supported by the Italian National Quantum Science and Technology Institute through the PNRR MUR Project under Grant PE0000023-NQSTI.

L. Howe thanks M. Castellanos-Beltran for numerous fruitful discussions which contributed greatly to the success of this work.
\end{acknowledgments}

\newpage

\bibliography{references.bib}%

\begin{thebibliography}{54}%
\makeatletter
\providecommand \@ifxundefined [1]{%
 \@ifx{#1\undefined}
}%
\providecommand \@ifnum [1]{%
 \ifnum #1\expandafter \@firstoftwo
 \else \expandafter \@secondoftwo
 \fi
}%
\providecommand \@ifx [1]{%
 \ifx #1\expandafter \@firstoftwo
 \else \expandafter \@secondoftwo
 \fi
}%
\providecommand \natexlab [1]{#1}%
\providecommand \enquote  [1]{``#1''}%
\providecommand \bibnamefont  [1]{#1}%
\providecommand \bibfnamefont [1]{#1}%
\providecommand \citenamefont [1]{#1}%
\providecommand \href@noop [0]{\@secondoftwo}%
\providecommand \href [0]{\begingroup \@sanitize@url \@href}%
\providecommand \@href[1]{\@@startlink{#1}\@@href}%
\providecommand \@@href[1]{\endgroup#1\@@endlink}%
\providecommand \@sanitize@url [0]{\catcode `\\12\catcode `\$12\catcode
  `\&12\catcode `\#12\catcode `\^12\catcode `\_12\catcode `\%12\relax}%
\providecommand \@@startlink[1]{}%
\providecommand \@@endlink[0]{}%
\providecommand \url  [0]{\begingroup\@sanitize@url \@url }%
\providecommand \@url [1]{\endgroup\@href {#1}{\urlprefix }}%
\providecommand \urlprefix  [0]{URL }%
\providecommand \Eprint [0]{\href }%
\providecommand \doibase [0]{https://doi.org/}%
\providecommand \selectlanguage [0]{\@gobble}%
\providecommand \bibinfo  [0]{\@secondoftwo}%
\providecommand \bibfield  [0]{\@secondoftwo}%
\providecommand \translation [1]{[#1]}%
\providecommand \BibitemOpen [0]{}%
\providecommand \bibitemStop [0]{}%
\providecommand \bibitemNoStop [0]{.\EOS\space}%
\providecommand \EOS [0]{\spacefactor3000\relax}%
\providecommand \BibitemShut  [1]{\csname bibitem#1\endcsname}%
\let\auto@bib@innerbib\@empty
\bibitem [{\citenamefont {Castellanos-Beltran}\ \emph
  {et~al.}(2008)\citenamefont {Castellanos-Beltran}, \citenamefont {Irwin},
  \citenamefont {Hilton}, \citenamefont {Vale},\ and\ \citenamefont
  {Lehnert}}]{castellanos2008amplification}%
  \BibitemOpen
  \bibfield  {author} {\bibinfo {author} {\bibfnamefont {M.~A.}\ \bibnamefont
  {Castellanos-Beltran}}, \bibinfo {author} {\bibfnamefont {K.}~\bibnamefont
  {Irwin}}, \bibinfo {author} {\bibfnamefont {G.}~\bibnamefont {Hilton}},
  \bibinfo {author} {\bibfnamefont {L.}~\bibnamefont {Vale}},\ and\ \bibinfo
  {author} {\bibfnamefont {K.}~\bibnamefont {Lehnert}},\ }\bibfield  {title}
  {\bibinfo {title} {\textit{Amplification and squeezing of quantum noise with
  a tunable Josephson metamaterial}},\ }\href
  {https://www.nature.com/articles/nphys1090} {\bibfield  {journal} {\bibinfo
  {journal} {Nature Physics}\ }\textbf {\bibinfo {volume} {4}},\ \bibinfo
  {pages} {929} (\bibinfo {year} {2008})}\BibitemShut {NoStop}%
\bibitem [{\citenamefont {Mutus}\ \emph {et~al.}(2014)\citenamefont {Mutus},
  \citenamefont {White}, \citenamefont {Barends}, \citenamefont {Chen},
  \citenamefont {Chen}, \citenamefont {Chiaro}, \citenamefont {Dunsworth},
  \citenamefont {Jeffrey}, \citenamefont {Kelly}, \citenamefont {Megrant} \emph
  {et~al.}}]{mutus2014strong}%
  \BibitemOpen
  \bibfield  {author} {\bibinfo {author} {\bibfnamefont {J.~Y.}\ \bibnamefont
  {Mutus}}, \bibinfo {author} {\bibfnamefont {T.~C.}\ \bibnamefont {White}},
  \bibinfo {author} {\bibfnamefont {R.}~\bibnamefont {Barends}}, \bibinfo
  {author} {\bibfnamefont {Y.}~\bibnamefont {Chen}}, \bibinfo {author}
  {\bibfnamefont {Z.}~\bibnamefont {Chen}}, \bibinfo {author} {\bibfnamefont
  {B.}~\bibnamefont {Chiaro}}, \bibinfo {author} {\bibfnamefont
  {A.}~\bibnamefont {Dunsworth}}, \bibinfo {author} {\bibfnamefont
  {E.}~\bibnamefont {Jeffrey}}, \bibinfo {author} {\bibfnamefont
  {J.}~\bibnamefont {Kelly}}, \bibinfo {author} {\bibfnamefont
  {A.}~\bibnamefont {Megrant}}, \emph {et~al.},\ }\bibfield  {title} {\bibinfo
  {title} {\textit{Strong environmental coupling in a Josephson parametric
  amplifier}},\ }\href
  {https://pubs.aip.org/aip/apl/article/104/26/263513/983058} {\bibfield
  {journal} {\bibinfo  {journal} {Applied Physics Letters}\ }\textbf {\bibinfo
  {volume} {104}} (\bibinfo {year} {2014})}\BibitemShut {NoStop}%
\bibitem [{\citenamefont {Arute}\ \emph {et~al.}(2019)\citenamefont {Arute},
  \citenamefont {Arya}, \citenamefont {Babbush}, \citenamefont {Bacon},
  \citenamefont {Bardin}, \citenamefont {Barends}, \citenamefont {Biswas},
  \citenamefont {Boixo}, \citenamefont {Brandao}, \citenamefont {Buell} \emph
  {et~al.}}]{arute2019quantum}%
  \BibitemOpen
  \bibfield  {author} {\bibinfo {author} {\bibfnamefont {F.}~\bibnamefont
  {Arute}}, \bibinfo {author} {\bibfnamefont {K.}~\bibnamefont {Arya}},
  \bibinfo {author} {\bibfnamefont {R.}~\bibnamefont {Babbush}}, \bibinfo
  {author} {\bibfnamefont {D.}~\bibnamefont {Bacon}}, \bibinfo {author}
  {\bibfnamefont {J.~C.}\ \bibnamefont {Bardin}}, \bibinfo {author}
  {\bibfnamefont {R.}~\bibnamefont {Barends}}, \bibinfo {author} {\bibfnamefont
  {R.}~\bibnamefont {Biswas}}, \bibinfo {author} {\bibfnamefont
  {S.}~\bibnamefont {Boixo}}, \bibinfo {author} {\bibfnamefont {F.~G.}\
  \bibnamefont {Brandao}}, \bibinfo {author} {\bibfnamefont {D.~A.}\
  \bibnamefont {Buell}}, \emph {et~al.},\ }\bibfield  {title} {\bibinfo {title}
  {\textit{Quantum supremacy using a programmable superconducting processor}},\
  }\href {https://www.nature.com/articles/s41586-019-1666-5} {\bibfield
  {journal} {\bibinfo  {journal} {Nature}\ }\textbf {\bibinfo {volume} {574}},\
  \bibinfo {pages} {505} (\bibinfo {year} {2019})}\BibitemShut {NoStop}%
\bibitem [{\citenamefont {Walter}\ \emph {et~al.}(2017)\citenamefont {Walter},
  \citenamefont {Kurpiers}, \citenamefont {Gasparinetti}, \citenamefont
  {Magnard}, \citenamefont {Poto{\v{c}}nik}, \citenamefont {Salath{\'e}},
  \citenamefont {Pechal}, \citenamefont {Mondal}, \citenamefont {Oppliger},
  \citenamefont {Eichler} \emph {et~al.}}]{walter2017rapid}%
  \BibitemOpen
  \bibfield  {author} {\bibinfo {author} {\bibfnamefont {T.}~\bibnamefont
  {Walter}}, \bibinfo {author} {\bibfnamefont {P.}~\bibnamefont {Kurpiers}},
  \bibinfo {author} {\bibfnamefont {S.}~\bibnamefont {Gasparinetti}}, \bibinfo
  {author} {\bibfnamefont {P.}~\bibnamefont {Magnard}}, \bibinfo {author}
  {\bibfnamefont {A.}~\bibnamefont {Poto{\v{c}}nik}}, \bibinfo {author}
  {\bibfnamefont {Y.}~\bibnamefont {Salath{\'e}}}, \bibinfo {author}
  {\bibfnamefont {M.}~\bibnamefont {Pechal}}, \bibinfo {author} {\bibfnamefont
  {M.}~\bibnamefont {Mondal}}, \bibinfo {author} {\bibfnamefont
  {M.}~\bibnamefont {Oppliger}}, \bibinfo {author} {\bibfnamefont
  {C.}~\bibnamefont {Eichler}}, \emph {et~al.},\ }\bibfield  {title} {\bibinfo
  {title} {\textit{Rapid high-fidelity single-shot dispersive readout of
  superconducting qubits}},\ }\href
  {https://journals.aps.org/prapplied/abstract/10.1103/PhysRevApplied.7.054020}
  {\bibfield  {journal} {\bibinfo  {journal} {Physical Review Applied}\
  }\textbf {\bibinfo {volume} {7}},\ \bibinfo {pages} {054020} (\bibinfo {year}
  {2017})}\BibitemShut {NoStop}%
\bibitem [{\citenamefont {Joshi}\ \emph {et~al.}(2025)\citenamefont {Joshi},
  \citenamefont {Hazra}, \citenamefont {Ding}, \citenamefont {Miano},
  \citenamefont {Dai}, \citenamefont {Umasankar}, \citenamefont {Kottandavida},
  \citenamefont {Liu}, \citenamefont {Frunzio},\ and\ \citenamefont
  {Devoret}}]{joshi2025lumped}%
  \BibitemOpen
  \bibfield  {author} {\bibinfo {author} {\bibfnamefont {V.}~\bibnamefont
  {Joshi}}, \bibinfo {author} {\bibfnamefont {S.}~\bibnamefont {Hazra}},
  \bibinfo {author} {\bibfnamefont {A.}~\bibnamefont {Ding}}, \bibinfo {author}
  {\bibfnamefont {A.}~\bibnamefont {Miano}}, \bibinfo {author} {\bibfnamefont
  {W.}~\bibnamefont {Dai}}, \bibinfo {author} {\bibfnamefont {G.}~\bibnamefont
  {Umasankar}}, \bibinfo {author} {\bibfnamefont {A.}~\bibnamefont
  {Kottandavida}}, \bibinfo {author} {\bibfnamefont {G.}~\bibnamefont {Liu}},
  \bibinfo {author} {\bibfnamefont {L.}~\bibnamefont {Frunzio}},\ and\ \bibinfo
  {author} {\bibfnamefont {M.}~\bibnamefont {Devoret}},\ }\bibfield  {title}
  {\bibinfo {title} {\textit{Lumped-element broadband SNAIL parametric
  amplifier with on-chip pump filter for multiplexed readout}},\ }\href
  {https://arxiv.org/abs/2505.02740} {\bibfield  {journal} {\bibinfo  {journal}
  {arXiv preprint arXiv:2505.02740}\ } (\bibinfo {year} {2025})}\BibitemShut
  {NoStop}%
\bibitem [{\citenamefont {Caves}(1982)}]{caves1982quantum}%
  \BibitemOpen
  \bibfield  {author} {\bibinfo {author} {\bibfnamefont {C.~M.}\ \bibnamefont
  {Caves}},\ }\bibfield  {title} {\bibinfo {title} {\textit{Quantum limits on
  noise in linear amplifiers}},\ }\href
  {https://link.aps.org/doi/10.1103/PhysRevD.26.1817} {\bibfield  {journal}
  {\bibinfo  {journal} {Phys. Rev. D}\ }\textbf {\bibinfo {volume} {26}},\
  \bibinfo {pages} {1817} (\bibinfo {year} {1982})}\BibitemShut {NoStop}%
\bibitem [{\citenamefont {Malnou}\ \emph {et~al.}(2024)\citenamefont {Malnou},
  \citenamefont {Larson}, \citenamefont {Teufel}, \citenamefont {Lecocq},\ and\
  \citenamefont {Aumentado}}]{malnou2024low}%
  \BibitemOpen
  \bibfield  {author} {\bibinfo {author} {\bibfnamefont {M.}~\bibnamefont
  {Malnou}}, \bibinfo {author} {\bibfnamefont {T.~F.~Q.}\ \bibnamefont
  {Larson}}, \bibinfo {author} {\bibfnamefont {J.~D.}\ \bibnamefont {Teufel}},
  \bibinfo {author} {\bibfnamefont {F.}~\bibnamefont {Lecocq}},\ and\ \bibinfo
  {author} {\bibfnamefont {J.}~\bibnamefont {Aumentado}},\ }\bibfield  {title}
  {\bibinfo {title} {\textit{Low-noise cryogenic microwave amplifier
  characterization with a calibrated noise source}},\ }\href
  {https://doi.org/10.1063/5.0193591} {\bibfield  {journal} {\bibinfo
  {journal} {Review of Scientific Instruments}\ }\textbf {\bibinfo {volume}
  {95}},\ \bibinfo {pages} {034703} (\bibinfo {year} {2024})}\BibitemShut
  {NoStop}%
\bibitem [{\citenamefont {Mallet}\ \emph {et~al.}(2011)\citenamefont {Mallet},
  \citenamefont {Castellanos-Beltran}, \citenamefont {Ku}, \citenamefont
  {Glancy}, \citenamefont {Knill}, \citenamefont {Irwin}, \citenamefont
  {Hilton}, \citenamefont {Vale},\ and\ \citenamefont
  {Lehnert}}]{mallet2011quantum}%
  \BibitemOpen
  \bibfield  {author} {\bibinfo {author} {\bibfnamefont {F.}~\bibnamefont
  {Mallet}}, \bibinfo {author} {\bibfnamefont {M.~A.}\ \bibnamefont
  {Castellanos-Beltran}}, \bibinfo {author} {\bibfnamefont {H.~S.}\
  \bibnamefont {Ku}}, \bibinfo {author} {\bibfnamefont {S.}~\bibnamefont
  {Glancy}}, \bibinfo {author} {\bibfnamefont {E.}~\bibnamefont {Knill}},
  \bibinfo {author} {\bibfnamefont {K.~D.}\ \bibnamefont {Irwin}}, \bibinfo
  {author} {\bibfnamefont {G.~C.}\ \bibnamefont {Hilton}}, \bibinfo {author}
  {\bibfnamefont {L.~R.}\ \bibnamefont {Vale}},\ and\ \bibinfo {author}
  {\bibfnamefont {K.~W.}\ \bibnamefont {Lehnert}},\ }\bibfield  {title}
  {\bibinfo {title} {\textit{Quantum State Tomography of an Itinerant Squeezed
  Microwave Field}},\ }\href {https://doi.org/10.1103/PhysRevLett.106.220502}
  {\bibfield  {journal} {\bibinfo  {journal} {Phys. Rev. Lett.}\ }\textbf
  {\bibinfo {volume} {106}},\ \bibinfo {pages} {220502} (\bibinfo {year}
  {2011})}\BibitemShut {NoStop}%
\bibitem [{\citenamefont {Clark}\ \emph {et~al.}(2016)\citenamefont {Clark},
  \citenamefont {Lecocq}, \citenamefont {Simmonds}, \citenamefont {Aumentado},\
  and\ \citenamefont {Teufel}}]{clark2016observation}%
  \BibitemOpen
  \bibfield  {author} {\bibinfo {author} {\bibfnamefont {J.~B.}\ \bibnamefont
  {Clark}}, \bibinfo {author} {\bibfnamefont {F.}~\bibnamefont {Lecocq}},
  \bibinfo {author} {\bibfnamefont {R.~W.}\ \bibnamefont {Simmonds}}, \bibinfo
  {author} {\bibfnamefont {J.}~\bibnamefont {Aumentado}},\ and\ \bibinfo
  {author} {\bibfnamefont {J.~D.}\ \bibnamefont {Teufel}},\ }\bibfield  {title}
  {\bibinfo {title} {\textit{Observation of strong radiation pressure forces
  from squeezed light on a mechanical oscillator}},\ }\href
  {https://www.nature.com/articles/nphys3701} {\bibfield  {journal} {\bibinfo
  {journal} {Nature Physics}\ }\textbf {\bibinfo {volume} {12}},\ \bibinfo
  {pages} {683} (\bibinfo {year} {2016})}\BibitemShut {NoStop}%
\bibitem [{\citenamefont {Clark}\ \emph {et~al.}(2017)\citenamefont {Clark},
  \citenamefont {Lecocq}, \citenamefont {Simmonds}, \citenamefont {Aumentado},\
  and\ \citenamefont {Teufel}}]{clark2017sideband}%
  \BibitemOpen
  \bibfield  {author} {\bibinfo {author} {\bibfnamefont {J.~B.}\ \bibnamefont
  {Clark}}, \bibinfo {author} {\bibfnamefont {F.}~\bibnamefont {Lecocq}},
  \bibinfo {author} {\bibfnamefont {R.~W.}\ \bibnamefont {Simmonds}}, \bibinfo
  {author} {\bibfnamefont {J.}~\bibnamefont {Aumentado}},\ and\ \bibinfo
  {author} {\bibfnamefont {J.~D.}\ \bibnamefont {Teufel}},\ }\bibfield  {title}
  {\bibinfo {title} {\textit{Sideband cooling beyond the quantum backaction
  limit with squeezed light}},\ }\href
  {https://www.nature.com/articles/nature20604} {\bibfield  {journal} {\bibinfo
   {journal} {Nature}\ }\textbf {\bibinfo {volume} {541}},\ \bibinfo {pages}
  {191} (\bibinfo {year} {2017})}\BibitemShut {NoStop}%
\bibitem [{\citenamefont {Eddins}\ \emph {et~al.}(2018)\citenamefont {Eddins},
  \citenamefont {Schreppler}, \citenamefont {Toyli}, \citenamefont {Martin},
  \citenamefont {Hacohen-Gourgy}, \citenamefont {Govia}, \citenamefont
  {Ribeiro}, \citenamefont {Clerk},\ and\ \citenamefont
  {Siddiqi}}]{eddins2018stroboscopic}%
  \BibitemOpen
  \bibfield  {author} {\bibinfo {author} {\bibfnamefont {A.}~\bibnamefont
  {Eddins}}, \bibinfo {author} {\bibfnamefont {S.}~\bibnamefont {Schreppler}},
  \bibinfo {author} {\bibfnamefont {D.~M.}\ \bibnamefont {Toyli}}, \bibinfo
  {author} {\bibfnamefont {L.~S.}\ \bibnamefont {Martin}}, \bibinfo {author}
  {\bibfnamefont {S.}~\bibnamefont {Hacohen-Gourgy}}, \bibinfo {author}
  {\bibfnamefont {L.~C.}\ \bibnamefont {Govia}}, \bibinfo {author}
  {\bibfnamefont {H.}~\bibnamefont {Ribeiro}}, \bibinfo {author} {\bibfnamefont
  {A.~A.}\ \bibnamefont {Clerk}},\ and\ \bibinfo {author} {\bibfnamefont
  {I.}~\bibnamefont {Siddiqi}},\ }\bibfield  {title} {\bibinfo {title}
  {\textit{Stroboscopic qubit measurement with squeezed illumination}},\ }\href
  {https://journals.aps.org/prl/abstract/10.1103/PhysRevLett.120.040505}
  {\bibfield  {journal} {\bibinfo  {journal} {Physical review letters}\
  }\textbf {\bibinfo {volume} {120}},\ \bibinfo {pages} {040505} (\bibinfo
  {year} {2018})}\BibitemShut {NoStop}%
\bibitem [{\citenamefont {Eddins}\ \emph {et~al.}(2019)\citenamefont {Eddins},
  \citenamefont {Kreikebaum}, \citenamefont {Toyli}, \citenamefont
  {Levenson-Falk}, \citenamefont {Dove}, \citenamefont {Livingston},
  \citenamefont {Levitan}, \citenamefont {Govia}, \citenamefont {Clerk},\ and\
  \citenamefont {Siddiqi}}]{eddins2019high}%
  \BibitemOpen
  \bibfield  {author} {\bibinfo {author} {\bibfnamefont {A.}~\bibnamefont
  {Eddins}}, \bibinfo {author} {\bibfnamefont {J.}~\bibnamefont {Kreikebaum}},
  \bibinfo {author} {\bibfnamefont {D.}~\bibnamefont {Toyli}}, \bibinfo
  {author} {\bibfnamefont {E.}~\bibnamefont {Levenson-Falk}}, \bibinfo {author}
  {\bibfnamefont {A.}~\bibnamefont {Dove}}, \bibinfo {author} {\bibfnamefont
  {W.}~\bibnamefont {Livingston}}, \bibinfo {author} {\bibfnamefont
  {B.}~\bibnamefont {Levitan}}, \bibinfo {author} {\bibfnamefont
  {L.}~\bibnamefont {Govia}}, \bibinfo {author} {\bibfnamefont
  {A.}~\bibnamefont {Clerk}},\ and\ \bibinfo {author} {\bibfnamefont
  {I.}~\bibnamefont {Siddiqi}},\ }\bibfield  {title} {\bibinfo {title}
  {\textit{High-efficiency measurement of an artificial atom embedded in a
  parametric amplifier}},\ }\href
  {https://journals.aps.org/prx/abstract/10.1103/PhysRevX.9.011004} {\bibfield
  {journal} {\bibinfo  {journal} {Physical Review X}\ }\textbf {\bibinfo
  {volume} {9}},\ \bibinfo {pages} {011004} (\bibinfo {year}
  {2019})}\BibitemShut {NoStop}%
\bibitem [{\citenamefont {Lecocq}\ \emph {et~al.}(2015)\citenamefont {Lecocq},
  \citenamefont {Clark}, \citenamefont {Simmonds}, \citenamefont {Aumentado},\
  and\ \citenamefont {Teufel}}]{lecocq2015quantum}%
  \BibitemOpen
  \bibfield  {author} {\bibinfo {author} {\bibfnamefont {F.}~\bibnamefont
  {Lecocq}}, \bibinfo {author} {\bibfnamefont {J.~B.}\ \bibnamefont {Clark}},
  \bibinfo {author} {\bibfnamefont {R.~W.}\ \bibnamefont {Simmonds}}, \bibinfo
  {author} {\bibfnamefont {J.}~\bibnamefont {Aumentado}},\ and\ \bibinfo
  {author} {\bibfnamefont {J.~D.}\ \bibnamefont {Teufel}},\ }\bibfield  {title}
  {\bibinfo {title} {\textit{Quantum Nondemolition Measurement of a
  Nonclassical State of a Massive Object}},\ }\href
  {https://link.aps.org/doi/10.1103/PhysRevX.5.041037} {\bibfield  {journal}
  {\bibinfo  {journal} {Phys. Rev. X}\ }\textbf {\bibinfo {volume} {5}},\
  \bibinfo {pages} {041037} (\bibinfo {year} {2015})}\BibitemShut {NoStop}%
\bibitem [{\citenamefont {Parker}\ \emph {et~al.}(2022)\citenamefont {Parker},
  \citenamefont {Savytskyi}, \citenamefont {Vine}, \citenamefont {Laucht},
  \citenamefont {Duty}, \citenamefont {Morello}, \citenamefont {Grimsmo},\ and\
  \citenamefont {Pla}}]{parker2022degenerate}%
  \BibitemOpen
  \bibfield  {author} {\bibinfo {author} {\bibfnamefont {D.~J.}\ \bibnamefont
  {Parker}}, \bibinfo {author} {\bibfnamefont {M.}~\bibnamefont {Savytskyi}},
  \bibinfo {author} {\bibfnamefont {W.}~\bibnamefont {Vine}}, \bibinfo {author}
  {\bibfnamefont {A.}~\bibnamefont {Laucht}}, \bibinfo {author} {\bibfnamefont
  {T.}~\bibnamefont {Duty}}, \bibinfo {author} {\bibfnamefont {A.}~\bibnamefont
  {Morello}}, \bibinfo {author} {\bibfnamefont {A.~L.}\ \bibnamefont
  {Grimsmo}},\ and\ \bibinfo {author} {\bibfnamefont {J.~J.}\ \bibnamefont
  {Pla}},\ }\bibfield  {title} {\bibinfo {title} {\textit{Degenerate Parametric
  Amplification via Three-Wave Mixing Using Kinetic Inductance}},\ }\href
  {https://link.aps.org/doi/10.1103/PhysRevApplied.17.034064} {\bibfield
  {journal} {\bibinfo  {journal} {Phys. Rev. Appl.}\ }\textbf {\bibinfo
  {volume} {17}},\ \bibinfo {pages} {034064} (\bibinfo {year}
  {2022})}\BibitemShut {NoStop}%
\bibitem [{\citenamefont {Vaartjes}\ \emph {et~al.}(2024)\citenamefont
  {Vaartjes}, \citenamefont {Kringh{\o}j}, \citenamefont {Vine}, \citenamefont
  {Day}, \citenamefont {Morello},\ and\ \citenamefont
  {Pla}}]{vaartjes2024strong}%
  \BibitemOpen
  \bibfield  {author} {\bibinfo {author} {\bibfnamefont {A.}~\bibnamefont
  {Vaartjes}}, \bibinfo {author} {\bibfnamefont {A.}~\bibnamefont
  {Kringh{\o}j}}, \bibinfo {author} {\bibfnamefont {W.}~\bibnamefont {Vine}},
  \bibinfo {author} {\bibfnamefont {T.}~\bibnamefont {Day}}, \bibinfo {author}
  {\bibfnamefont {A.}~\bibnamefont {Morello}},\ and\ \bibinfo {author}
  {\bibfnamefont {J.~J.}\ \bibnamefont {Pla}},\ }\bibfield  {title} {\bibinfo
  {title} {\textit{Strong microwave squeezing above 1 Tesla and 1 Kelvin}},\
  }\href {https://www.nature.com/articles/s41467-024-48519-3} {\bibfield
  {journal} {\bibinfo  {journal} {Nature Communications}\ }\textbf {\bibinfo
  {volume} {15}},\ \bibinfo {pages} {4229} (\bibinfo {year}
  {2024})}\BibitemShut {NoStop}%
\bibitem [{\citenamefont {Mohamed}\ and\ \citenamefont
  {Barzanjeh}(2024)}]{mohamed2024path}%
  \BibitemOpen
  \bibfield  {author} {\bibinfo {author} {\bibfnamefont {A.}~\bibnamefont
  {Mohamed}}\ and\ \bibinfo {author} {\bibfnamefont {S.}~\bibnamefont
  {Barzanjeh}},\ }\bibfield  {title} {\bibinfo {title} {\textit{Path-entangled
  radiation from a kinetic inductance amplifier}},\ }\href
  {https://journals.aps.org/prapplied/abstract/10.1103/PhysRevApplied.22.044055}
  {\bibfield  {journal} {\bibinfo  {journal} {Physical Review Applied}\
  }\textbf {\bibinfo {volume} {22}},\ \bibinfo {pages} {044055} (\bibinfo
  {year} {2024})}\BibitemShut {NoStop}%
\bibitem [{\citenamefont {Kuenstner}\ \emph {et~al.}(2025)\citenamefont
  {Kuenstner}, \citenamefont {van Assendelft}, \citenamefont {Chaudhuri},
  \citenamefont {Cho}, \citenamefont {Corbin}, \citenamefont {Henderson},
  \citenamefont {Kadribasic}, \citenamefont {Li}, \citenamefont {Phipps},
  \citenamefont {Rapidis}, \citenamefont {Simanovskaia}, \citenamefont {Singh},
  \citenamefont {Yu},\ and\ \citenamefont {Irwin}}]{kuenster2025quantum}%
  \BibitemOpen
  \bibfield  {author} {\bibinfo {author} {\bibfnamefont {S.~E.}\ \bibnamefont
  {Kuenstner}}, \bibinfo {author} {\bibfnamefont {E.~C.}\ \bibnamefont {van
  Assendelft}}, \bibinfo {author} {\bibfnamefont {S.}~\bibnamefont
  {Chaudhuri}}, \bibinfo {author} {\bibfnamefont {H.-M.}\ \bibnamefont {Cho}},
  \bibinfo {author} {\bibfnamefont {J.}~\bibnamefont {Corbin}}, \bibinfo
  {author} {\bibfnamefont {S.~W.}\ \bibnamefont {Henderson}}, \bibinfo {author}
  {\bibfnamefont {F.}~\bibnamefont {Kadribasic}}, \bibinfo {author}
  {\bibfnamefont {D.}~\bibnamefont {Li}}, \bibinfo {author} {\bibfnamefont
  {A.}~\bibnamefont {Phipps}}, \bibinfo {author} {\bibfnamefont {N.~M.}\
  \bibnamefont {Rapidis}}, \bibinfo {author} {\bibfnamefont {M.}~\bibnamefont
  {Simanovskaia}}, \bibinfo {author} {\bibfnamefont {J.}~\bibnamefont {Singh}},
  \bibinfo {author} {\bibfnamefont {C.}~\bibnamefont {Yu}},\ and\ \bibinfo
  {author} {\bibfnamefont {K.~D.}\ \bibnamefont {Irwin}},\ }\bibfield  {title}
  {\bibinfo {title} {Quantum metrology of low-frequency electromagnetic modes
  with frequency upconverters},\ }\href
  {https://doi.org/10.1103/PhysRevResearch.7.013281} {\bibfield  {journal}
  {\bibinfo  {journal} {Phys. Rev. Res.}\ }\textbf {\bibinfo {volume} {7}},\
  \bibinfo {pages} {013281} (\bibinfo {year} {2025})}\BibitemShut {NoStop}%
\bibitem [{\citenamefont {Bai}\ \emph {et~al.}(2025)\citenamefont {Bai},
  \citenamefont {Jewell}, \citenamefont {Echevers}, \citenamefont {van Bibber},
  \citenamefont {Droster}, \citenamefont {Esmat}, \citenamefont {Ghosh},
  \citenamefont {Graham}, \citenamefont {Jackson}, \citenamefont {Laffan},
  \citenamefont {Lamoreaux}, \citenamefont {Leder}, \citenamefont {Lehnert},
  \citenamefont {Lewis}, \citenamefont {Maruyama}, \citenamefont {Nath},
  \citenamefont {Rapidis}, \citenamefont {Ruddy}, \citenamefont {Silva-Feaver},
  \citenamefont {Simanovskaia}, \citenamefont {Singh}, \citenamefont {Speller},
  \citenamefont {Zacarias},\ and\ \citenamefont {Zhu}}]{bai2025dark}%
  \BibitemOpen
  \bibfield  {author} {\bibinfo {author} {\bibfnamefont {X.}~\bibnamefont
  {Bai}}, \bibinfo {author} {\bibfnamefont {M.~J.}\ \bibnamefont {Jewell}},
  \bibinfo {author} {\bibfnamefont {J.}~\bibnamefont {Echevers}}, \bibinfo
  {author} {\bibfnamefont {K.}~\bibnamefont {van Bibber}}, \bibinfo {author}
  {\bibfnamefont {A.}~\bibnamefont {Droster}}, \bibinfo {author} {\bibfnamefont
  {M.~H.}\ \bibnamefont {Esmat}}, \bibinfo {author} {\bibfnamefont
  {S.}~\bibnamefont {Ghosh}}, \bibinfo {author} {\bibfnamefont
  {E.}~\bibnamefont {Graham}}, \bibinfo {author} {\bibfnamefont
  {H.}~\bibnamefont {Jackson}}, \bibinfo {author} {\bibfnamefont
  {C.}~\bibnamefont {Laffan}}, \bibinfo {author} {\bibfnamefont {S.~K.}\
  \bibnamefont {Lamoreaux}}, \bibinfo {author} {\bibfnamefont {A.~F.}\
  \bibnamefont {Leder}}, \bibinfo {author} {\bibfnamefont {K.~W.}\ \bibnamefont
  {Lehnert}}, \bibinfo {author} {\bibfnamefont {S.~M.}\ \bibnamefont {Lewis}},
  \bibinfo {author} {\bibfnamefont {R.~H.}\ \bibnamefont {Maruyama}}, \bibinfo
  {author} {\bibfnamefont {R.~D.}\ \bibnamefont {Nath}}, \bibinfo {author}
  {\bibfnamefont {N.~M.}\ \bibnamefont {Rapidis}}, \bibinfo {author}
  {\bibfnamefont {E.~P.}\ \bibnamefont {Ruddy}}, \bibinfo {author}
  {\bibfnamefont {M.}~\bibnamefont {Silva-Feaver}}, \bibinfo {author}
  {\bibfnamefont {M.}~\bibnamefont {Simanovskaia}}, \bibinfo {author}
  {\bibfnamefont {S.}~\bibnamefont {Singh}}, \bibinfo {author} {\bibfnamefont
  {D.~H.}\ \bibnamefont {Speller}}, \bibinfo {author} {\bibfnamefont
  {S.}~\bibnamefont {Zacarias}},\ and\ \bibinfo {author} {\bibfnamefont
  {Y.}~\bibnamefont {Zhu}} (\bibinfo {collaboration} {HAYSTAC Collaboration}),\
  }\bibfield  {title} {\bibinfo {title} {\textit{Dark Matter Axion Search with
  HAYSTAC Phase II}},\ }\href
  {https://link.aps.org/doi/10.1103/PhysRevLett.134.151006} {\bibfield
  {journal} {\bibinfo  {journal} {Phys. Rev. Lett.}\ }\textbf {\bibinfo
  {volume} {134}},\ \bibinfo {pages} {151006} (\bibinfo {year}
  {2025})}\BibitemShut {NoStop}%
\bibitem [{\citenamefont {Backes}\ \emph {et~al.}(2021)\citenamefont {Backes},
  \citenamefont {Palken}, \citenamefont {Kenany}, \citenamefont {Brubaker},
  \citenamefont {Cahn}, \citenamefont {Droster}, \citenamefont {Hilton},
  \citenamefont {Ghosh}, \citenamefont {Jackson}, \citenamefont {Lamoreaux}
  \emph {et~al.}}]{backes2021quantum}%
  \BibitemOpen
  \bibfield  {author} {\bibinfo {author} {\bibfnamefont {K.~M.}\ \bibnamefont
  {Backes}}, \bibinfo {author} {\bibfnamefont {D.~A.}\ \bibnamefont {Palken}},
  \bibinfo {author} {\bibfnamefont {S.~A.}\ \bibnamefont {Kenany}}, \bibinfo
  {author} {\bibfnamefont {B.~M.}\ \bibnamefont {Brubaker}}, \bibinfo {author}
  {\bibfnamefont {S.}~\bibnamefont {Cahn}}, \bibinfo {author} {\bibfnamefont
  {A.}~\bibnamefont {Droster}}, \bibinfo {author} {\bibfnamefont {G.~C.}\
  \bibnamefont {Hilton}}, \bibinfo {author} {\bibfnamefont {S.}~\bibnamefont
  {Ghosh}}, \bibinfo {author} {\bibfnamefont {H.}~\bibnamefont {Jackson}},
  \bibinfo {author} {\bibfnamefont {S.~K.}\ \bibnamefont {Lamoreaux}}, \emph
  {et~al.},\ }\bibfield  {title} {\bibinfo {title} {\textit{A quantum enhanced
  search for dark matter axions}},\ }\href
  {https://www.nature.com/articles/s41586-021-03226-7} {\bibfield  {journal}
  {\bibinfo  {journal} {Nature}\ }\textbf {\bibinfo {volume} {590}},\ \bibinfo
  {pages} {238} (\bibinfo {year} {2021})}\BibitemShut {NoStop}%
\bibitem [{\citenamefont {Malnou}\ \emph {et~al.}(2019)\citenamefont {Malnou},
  \citenamefont {Palken}, \citenamefont {Brubaker}, \citenamefont {Vale},
  \citenamefont {Hilton},\ and\ \citenamefont {Lehnert}}]{malnou2019squeezed}%
  \BibitemOpen
  \bibfield  {author} {\bibinfo {author} {\bibfnamefont {M.}~\bibnamefont
  {Malnou}}, \bibinfo {author} {\bibfnamefont {D.~A.}\ \bibnamefont {Palken}},
  \bibinfo {author} {\bibfnamefont {B.~M.}\ \bibnamefont {Brubaker}}, \bibinfo
  {author} {\bibfnamefont {L.~R.}\ \bibnamefont {Vale}}, \bibinfo {author}
  {\bibfnamefont {G.~C.}\ \bibnamefont {Hilton}},\ and\ \bibinfo {author}
  {\bibfnamefont {K.~W.}\ \bibnamefont {Lehnert}},\ }\bibfield  {title}
  {\bibinfo {title} {\textit{Squeezed Vacuum Used to Accelerate the Search for
  a Weak Classical Signal}},\ }\href
  {https://doi.org/10.1103/PhysRevX.9.021023} {\bibfield  {journal} {\bibinfo
  {journal} {Phys. Rev. X}\ }\textbf {\bibinfo {volume} {9}},\ \bibinfo {pages}
  {021023} (\bibinfo {year} {2019})}\BibitemShut {NoStop}%
\bibitem [{\citenamefont {Gard}\ \emph {et~al.}(2024)\citenamefont {Gard},
  \citenamefont {Parrott}, \citenamefont {Jacobs}, \citenamefont {Aumentado},\
  and\ \citenamefont {Simmonds}}]{gard2024fast}%
  \BibitemOpen
  \bibfield  {author} {\bibinfo {author} {\bibfnamefont {B.~T.}\ \bibnamefont
  {Gard}}, \bibinfo {author} {\bibfnamefont {Z.}~\bibnamefont {Parrott}},
  \bibinfo {author} {\bibfnamefont {K.}~\bibnamefont {Jacobs}}, \bibinfo
  {author} {\bibfnamefont {J.}~\bibnamefont {Aumentado}},\ and\ \bibinfo
  {author} {\bibfnamefont {R.~W.}\ \bibnamefont {Simmonds}},\ }\bibfield
  {title} {\bibinfo {title} {\textit{Fast high-fidelity quantum nondemolition
  readout of a superconducting qubit with tunable transverse couplings}},\
  }\href {https://doi.org/10.1103/PhysRevApplied.21.024008} {\bibfield
  {journal} {\bibinfo  {journal} {Phys. Rev. Appl.}\ }\textbf {\bibinfo
  {volume} {21}},\ \bibinfo {pages} {024008} (\bibinfo {year}
  {2024})}\BibitemShut {NoStop}%
\bibitem [{\citenamefont {Govia}\ \emph {et~al.}(2022)\citenamefont {Govia},
  \citenamefont {Lingenfelter},\ and\ \citenamefont
  {Clerk}}]{govia2022stabilizing}%
  \BibitemOpen
  \bibfield  {author} {\bibinfo {author} {\bibfnamefont {L.~C.~G.}\
  \bibnamefont {Govia}}, \bibinfo {author} {\bibfnamefont {A.}~\bibnamefont
  {Lingenfelter}},\ and\ \bibinfo {author} {\bibfnamefont {A.~A.}\ \bibnamefont
  {Clerk}},\ }\bibfield  {title} {\bibinfo {title} {\textit{Stabilizing
  two-qubit entanglement by mimicking a squeezed environment}},\ }\href
  {https://doi.org/10.1103/PhysRevResearch.4.023010} {\bibfield  {journal}
  {\bibinfo  {journal} {Phys. Rev. Res.}\ }\textbf {\bibinfo {volume} {4}},\
  \bibinfo {pages} {023010} (\bibinfo {year} {2022})}\BibitemShut {NoStop}%
\bibitem [{\citenamefont {Dassonneville}\ \emph {et~al.}(2021)\citenamefont
  {Dassonneville}, \citenamefont {Assouly}, \citenamefont {Peronnin},
  \citenamefont {Clerk}, \citenamefont {Bienfait},\ and\ \citenamefont
  {Huard}}]{dassoneville2021dissipative}%
  \BibitemOpen
  \bibfield  {author} {\bibinfo {author} {\bibfnamefont {R.}~\bibnamefont
  {Dassonneville}}, \bibinfo {author} {\bibfnamefont {R.}~\bibnamefont
  {Assouly}}, \bibinfo {author} {\bibfnamefont {T.}~\bibnamefont {Peronnin}},
  \bibinfo {author} {\bibfnamefont {A.}~\bibnamefont {Clerk}}, \bibinfo
  {author} {\bibfnamefont {A.}~\bibnamefont {Bienfait}},\ and\ \bibinfo
  {author} {\bibfnamefont {B.}~\bibnamefont {Huard}},\ }\bibfield  {title}
  {\bibinfo {title} {\textit{Dissipative Stabilization of Squeezing Beyond 3 dB
  in a Microwave Mode}},\ }\href {https://doi.org/10.1103/PRXQuantum.2.020323}
  {\bibfield  {journal} {\bibinfo  {journal} {PRX Quantum}\ }\textbf {\bibinfo
  {volume} {2}},\ \bibinfo {pages} {020323} (\bibinfo {year}
  {2021})}\BibitemShut {NoStop}%
\bibitem [{\citenamefont {Villiers}\ \emph {et~al.}(2024)\citenamefont
  {Villiers}, \citenamefont {Smith}, \citenamefont {Petrescu}, \citenamefont
  {Borgognoni}, \citenamefont {Delbecq}, \citenamefont {Sarlette},
  \citenamefont {Mirrahimi}, \citenamefont {Campagne-Ibarcq}, \citenamefont
  {Kontos},\ and\ \citenamefont {Leghtas}}]{villiers2024dynamically}%
  \BibitemOpen
  \bibfield  {author} {\bibinfo {author} {\bibfnamefont {M.}~\bibnamefont
  {Villiers}}, \bibinfo {author} {\bibfnamefont {W.}~\bibnamefont {Smith}},
  \bibinfo {author} {\bibfnamefont {A.}~\bibnamefont {Petrescu}}, \bibinfo
  {author} {\bibfnamefont {A.}~\bibnamefont {Borgognoni}}, \bibinfo {author}
  {\bibfnamefont {M.}~\bibnamefont {Delbecq}}, \bibinfo {author} {\bibfnamefont
  {A.}~\bibnamefont {Sarlette}}, \bibinfo {author} {\bibfnamefont
  {M.}~\bibnamefont {Mirrahimi}}, \bibinfo {author} {\bibfnamefont
  {P.}~\bibnamefont {Campagne-Ibarcq}}, \bibinfo {author} {\bibfnamefont
  {T.}~\bibnamefont {Kontos}},\ and\ \bibinfo {author} {\bibfnamefont
  {Z.}~\bibnamefont {Leghtas}},\ }\bibfield  {title} {\bibinfo {title}
  {\textit{Dynamically Enhancing Qubit-Photon Interactions with
  Antisqueezing}},\ }\href {https://doi.org/10.1103/PRXQuantum.5.020306}
  {\bibfield  {journal} {\bibinfo  {journal} {PRX Quantum}\ }\textbf {\bibinfo
  {volume} {5}},\ \bibinfo {pages} {020306} (\bibinfo {year}
  {2024})}\BibitemShut {NoStop}%
\bibitem [{\citenamefont {Aasi}\ \emph {et~al.}(2013)\citenamefont {Aasi},
  \citenamefont {Abadie}, \citenamefont {Abbott}, \citenamefont {Abbott},
  \citenamefont {Abbott}, \citenamefont {Abernathy}, \citenamefont {Adams},
  \citenamefont {Adams}, \citenamefont {Addesso}, \citenamefont {Adhikari}
  \emph {et~al.}}]{aasi2013enhanced}%
  \BibitemOpen
  \bibfield  {author} {\bibinfo {author} {\bibfnamefont {J.}~\bibnamefont
  {Aasi}}, \bibinfo {author} {\bibfnamefont {J.}~\bibnamefont {Abadie}},
  \bibinfo {author} {\bibfnamefont {B.}~\bibnamefont {Abbott}}, \bibinfo
  {author} {\bibfnamefont {R.}~\bibnamefont {Abbott}}, \bibinfo {author}
  {\bibfnamefont {T.}~\bibnamefont {Abbott}}, \bibinfo {author} {\bibfnamefont
  {M.}~\bibnamefont {Abernathy}}, \bibinfo {author} {\bibfnamefont
  {C.}~\bibnamefont {Adams}}, \bibinfo {author} {\bibfnamefont
  {T.}~\bibnamefont {Adams}}, \bibinfo {author} {\bibfnamefont
  {P.}~\bibnamefont {Addesso}}, \bibinfo {author} {\bibfnamefont
  {R.}~\bibnamefont {Adhikari}}, \emph {et~al.},\ }\bibfield  {title} {\bibinfo
  {title} {Enhanced sensitivity of the ligo gravitational wave detector by
  using squeezed states of light},\ }\href
  {https://www.nature.com/articles/nphoton.2013.177} {\bibfield  {journal}
  {\bibinfo  {journal} {Nature Photonics}\ }\textbf {\bibinfo {volume} {7}},\
  \bibinfo {pages} {613} (\bibinfo {year} {2013})}\BibitemShut {NoStop}%
\bibitem [{\citenamefont {McCuller}\ \emph {et~al.}(2020)\citenamefont
  {McCuller}, \citenamefont {Whittle}, \citenamefont {Ganapathy}, \citenamefont
  {Komori}, \citenamefont {Tse}, \citenamefont {Fernandez-Galiana},
  \citenamefont {Barsotti}, \citenamefont {Fritschel}, \citenamefont
  {MacInnis}, \citenamefont {Matichard} \emph
  {et~al.}}]{mcculler2020frequency}%
  \BibitemOpen
  \bibfield  {author} {\bibinfo {author} {\bibfnamefont {L.}~\bibnamefont
  {McCuller}}, \bibinfo {author} {\bibfnamefont {C.}~\bibnamefont {Whittle}},
  \bibinfo {author} {\bibfnamefont {D.}~\bibnamefont {Ganapathy}}, \bibinfo
  {author} {\bibfnamefont {K.}~\bibnamefont {Komori}}, \bibinfo {author}
  {\bibfnamefont {M.}~\bibnamefont {Tse}}, \bibinfo {author} {\bibfnamefont
  {A.}~\bibnamefont {Fernandez-Galiana}}, \bibinfo {author} {\bibfnamefont
  {L.}~\bibnamefont {Barsotti}}, \bibinfo {author} {\bibfnamefont
  {P.}~\bibnamefont {Fritschel}}, \bibinfo {author} {\bibfnamefont
  {M.}~\bibnamefont {MacInnis}}, \bibinfo {author} {\bibfnamefont
  {F.}~\bibnamefont {Matichard}}, \emph {et~al.},\ }\bibfield  {title}
  {\bibinfo {title} {Frequency-dependent squeezing for advanced ligo},\ }\href
  {https://journals.aps.org/prl/abstract/10.1103/PhysRevLett.124.171102}
  {\bibfield  {journal} {\bibinfo  {journal} {Physical review letters}\
  }\textbf {\bibinfo {volume} {124}},\ \bibinfo {pages} {171102} (\bibinfo
  {year} {2020})}\BibitemShut {NoStop}%
\bibitem [{\citenamefont {Macklin}\ \emph {et~al.}(2015)\citenamefont
  {Macklin}, \citenamefont {O’Brien}, \citenamefont {Hover}, \citenamefont
  {Schwartz}, \citenamefont {Bolkhovsky}, \citenamefont {Zhang}, \citenamefont
  {Oliver},\ and\ \citenamefont {Siddiqi}}]{macklin2015near}%
  \BibitemOpen
  \bibfield  {author} {\bibinfo {author} {\bibfnamefont {C.}~\bibnamefont
  {Macklin}}, \bibinfo {author} {\bibfnamefont {K.}~\bibnamefont {O’Brien}},
  \bibinfo {author} {\bibfnamefont {D.}~\bibnamefont {Hover}}, \bibinfo
  {author} {\bibfnamefont {M.~E.}\ \bibnamefont {Schwartz}}, \bibinfo {author}
  {\bibfnamefont {V.}~\bibnamefont {Bolkhovsky}}, \bibinfo {author}
  {\bibfnamefont {X.}~\bibnamefont {Zhang}}, \bibinfo {author} {\bibfnamefont
  {W.~D.}\ \bibnamefont {Oliver}},\ and\ \bibinfo {author} {\bibfnamefont
  {I.}~\bibnamefont {Siddiqi}},\ }\bibfield  {title} {\bibinfo {title}
  {\textit{A near–quantum-limited Josephson traveling-wave parametric
  amplifier}},\ }\href {https://doi.org/10.1126/science.aaa8525} {\bibfield
  {journal} {\bibinfo  {journal} {Science}\ }\textbf {\bibinfo {volume}
  {350}},\ \bibinfo {pages} {307} (\bibinfo {year} {2015})}\BibitemShut
  {NoStop}%
\bibitem [{\citenamefont {Planat}\ \emph {et~al.}(2020)\citenamefont {Planat},
  \citenamefont {Ranadive}, \citenamefont {Dassonneville}, \citenamefont
  {Puertas~Mart{\'\i}nez}, \citenamefont {L{\'e}ger}, \citenamefont {Naud},
  \citenamefont {Buisson}, \citenamefont {Hasch-Guichard}, \citenamefont
  {Basko},\ and\ \citenamefont {Roch}}]{planat2020photonic}%
  \BibitemOpen
  \bibfield  {author} {\bibinfo {author} {\bibfnamefont {L.}~\bibnamefont
  {Planat}}, \bibinfo {author} {\bibfnamefont {A.}~\bibnamefont {Ranadive}},
  \bibinfo {author} {\bibfnamefont {R.}~\bibnamefont {Dassonneville}}, \bibinfo
  {author} {\bibfnamefont {J.}~\bibnamefont {Puertas~Mart{\'\i}nez}}, \bibinfo
  {author} {\bibfnamefont {S.}~\bibnamefont {L{\'e}ger}}, \bibinfo {author}
  {\bibfnamefont {C.}~\bibnamefont {Naud}}, \bibinfo {author} {\bibfnamefont
  {O.}~\bibnamefont {Buisson}}, \bibinfo {author} {\bibfnamefont
  {W.}~\bibnamefont {Hasch-Guichard}}, \bibinfo {author} {\bibfnamefont
  {D.~M.}\ \bibnamefont {Basko}},\ and\ \bibinfo {author} {\bibfnamefont
  {N.}~\bibnamefont {Roch}},\ }\bibfield  {title} {\bibinfo {title}
  {\textit{Photonic-crystal Josephson traveling-wave parametric amplifier}},\
  }\href {https://journals.aps.org/prx/abstract/10.1103/PhysRevX.10.021021}
  {\bibfield  {journal} {\bibinfo  {journal} {Physical Review X}\ }\textbf
  {\bibinfo {volume} {10}},\ \bibinfo {pages} {021021} (\bibinfo {year}
  {2020})}\BibitemShut {NoStop}%
\bibitem [{\citenamefont {Ranadive}\ \emph {et~al.}(2022)\citenamefont
  {Ranadive}, \citenamefont {Esposito}, \citenamefont {Planat}, \citenamefont
  {Bonet}, \citenamefont {Naud}, \citenamefont {Buisson}, \citenamefont
  {Guichard},\ and\ \citenamefont {Roch}}]{ranadive2022kerr}%
  \BibitemOpen
  \bibfield  {author} {\bibinfo {author} {\bibfnamefont {A.}~\bibnamefont
  {Ranadive}}, \bibinfo {author} {\bibfnamefont {M.}~\bibnamefont {Esposito}},
  \bibinfo {author} {\bibfnamefont {L.}~\bibnamefont {Planat}}, \bibinfo
  {author} {\bibfnamefont {E.}~\bibnamefont {Bonet}}, \bibinfo {author}
  {\bibfnamefont {C.}~\bibnamefont {Naud}}, \bibinfo {author} {\bibfnamefont
  {O.}~\bibnamefont {Buisson}}, \bibinfo {author} {\bibfnamefont
  {W.}~\bibnamefont {Guichard}},\ and\ \bibinfo {author} {\bibfnamefont
  {N.}~\bibnamefont {Roch}},\ }\bibfield  {title} {\bibinfo {title}
  {\textit{Kerr reversal in Josephson meta-material and traveling wave
  parametric amplification}},\ }\href
  {https://www.nature.com/articles/s41467-022-29375-5} {\bibfield  {journal}
  {\bibinfo  {journal} {Nature communications}\ }\textbf {\bibinfo {volume}
  {13}},\ \bibinfo {pages} {1737} (\bibinfo {year} {2022})}\BibitemShut
  {NoStop}%
\bibitem [{\citenamefont {Esposito}\ \emph {et~al.}(2022)\citenamefont
  {Esposito}, \citenamefont {Ranadive}, \citenamefont {Planat}, \citenamefont
  {Leger}, \citenamefont {Fraudet}, \citenamefont {Jouanny}, \citenamefont
  {Buisson}, \citenamefont {Guichard}, \citenamefont {Naud}, \citenamefont
  {Aumentado}, \citenamefont {Lecocq},\ and\ \citenamefont
  {Roch}}]{esposito2022observation}%
  \BibitemOpen
  \bibfield  {author} {\bibinfo {author} {\bibfnamefont {M.}~\bibnamefont
  {Esposito}}, \bibinfo {author} {\bibfnamefont {A.}~\bibnamefont {Ranadive}},
  \bibinfo {author} {\bibfnamefont {L.}~\bibnamefont {Planat}}, \bibinfo
  {author} {\bibfnamefont {S.}~\bibnamefont {Leger}}, \bibinfo {author}
  {\bibfnamefont {D.}~\bibnamefont {Fraudet}}, \bibinfo {author} {\bibfnamefont
  {V.}~\bibnamefont {Jouanny}}, \bibinfo {author} {\bibfnamefont
  {O.}~\bibnamefont {Buisson}}, \bibinfo {author} {\bibfnamefont
  {W.}~\bibnamefont {Guichard}}, \bibinfo {author} {\bibfnamefont
  {C.}~\bibnamefont {Naud}}, \bibinfo {author} {\bibfnamefont {J.}~\bibnamefont
  {Aumentado}}, \bibinfo {author} {\bibfnamefont {F.}~\bibnamefont {Lecocq}},\
  and\ \bibinfo {author} {\bibfnamefont {N.}~\bibnamefont {Roch}},\ }\bibfield
  {title} {\bibinfo {title} {\textit{Observation of Two-Mode Squeezing in a
  Traveling Wave Parametric Amplifier}},\ }\href
  {https://doi.org/10.1103/PhysRevLett.128.153603} {\bibfield  {journal}
  {\bibinfo  {journal} {Phys. Rev. Lett.}\ }\textbf {\bibinfo {volume} {128}},\
  \bibinfo {pages} {153603} (\bibinfo {year} {2022})}\BibitemShut {NoStop}%
\bibitem [{\citenamefont {Qiu}\ \emph {et~al.}(2023)\citenamefont {Qiu},
  \citenamefont {Grimsmo}, \citenamefont {Peng}, \citenamefont {Kannan},
  \citenamefont {Lienhard}, \citenamefont {Sung}, \citenamefont {Krantz},
  \citenamefont {Bolkhovsky}, \citenamefont {Calusine}, \citenamefont {Kim}
  \emph {et~al.}}]{qiu2023broadband}%
  \BibitemOpen
  \bibfield  {author} {\bibinfo {author} {\bibfnamefont {J.~Y.}\ \bibnamefont
  {Qiu}}, \bibinfo {author} {\bibfnamefont {A.}~\bibnamefont {Grimsmo}},
  \bibinfo {author} {\bibfnamefont {K.}~\bibnamefont {Peng}}, \bibinfo {author}
  {\bibfnamefont {B.}~\bibnamefont {Kannan}}, \bibinfo {author} {\bibfnamefont
  {B.}~\bibnamefont {Lienhard}}, \bibinfo {author} {\bibfnamefont
  {Y.}~\bibnamefont {Sung}}, \bibinfo {author} {\bibfnamefont {P.}~\bibnamefont
  {Krantz}}, \bibinfo {author} {\bibfnamefont {V.}~\bibnamefont {Bolkhovsky}},
  \bibinfo {author} {\bibfnamefont {G.}~\bibnamefont {Calusine}}, \bibinfo
  {author} {\bibfnamefont {D.}~\bibnamefont {Kim}}, \emph {et~al.},\ }\bibfield
   {title} {\bibinfo {title} {\textit{Broadband squeezed microwaves and
  amplification with a Josephson travelling-wave parametric amplifier}},\
  }\href {https://www.nature.com/articles/s41567-022-01929-w} {\bibfield
  {journal} {\bibinfo  {journal} {Nature Physics}\ }\textbf {\bibinfo {volume}
  {19}},\ \bibinfo {pages} {706} (\bibinfo {year} {2023})}\BibitemShut
  {NoStop}%
\bibitem [{\citenamefont {Janssen}\ \emph {et~al.}(2024)\citenamefont
  {Janssen}, \citenamefont {Butseraen}, \citenamefont {Krause}, \citenamefont
  {Coissard}, \citenamefont {Planat}, \citenamefont {Roch}, \citenamefont
  {Catelani}, \citenamefont {Ando},\ and\ \citenamefont
  {Dickel}}]{janssen2024magnetic}%
  \BibitemOpen
  \bibfield  {author} {\bibinfo {author} {\bibfnamefont {L.}~\bibnamefont
  {Janssen}}, \bibinfo {author} {\bibfnamefont {G.}~\bibnamefont {Butseraen}},
  \bibinfo {author} {\bibfnamefont {J.}~\bibnamefont {Krause}}, \bibinfo
  {author} {\bibfnamefont {A.}~\bibnamefont {Coissard}}, \bibinfo {author}
  {\bibfnamefont {L.}~\bibnamefont {Planat}}, \bibinfo {author} {\bibfnamefont
  {N.}~\bibnamefont {Roch}}, \bibinfo {author} {\bibfnamefont {G.}~\bibnamefont
  {Catelani}}, \bibinfo {author} {\bibfnamefont {Y.}~\bibnamefont {Ando}},\
  and\ \bibinfo {author} {\bibfnamefont {C.}~\bibnamefont {Dickel}},\
  }\bibfield  {title} {\bibinfo {title} {\textit{Magnetic field dependence of a
  Josephson traveling-wave parametric amplifier and integration into a
  high-field setup}},\ }\href
  {https://doi.org/10.1103/PhysRevApplied.22.054018} {\bibfield  {journal}
  {\bibinfo  {journal} {Phys. Rev. Appl.}\ }\textbf {\bibinfo {volume} {22}},\
  \bibinfo {pages} {054018} (\bibinfo {year} {2024})}\BibitemShut {NoStop}%
\bibitem [{\citenamefont {Ho~Eom}\ \emph {et~al.}(2012)\citenamefont {Ho~Eom},
  \citenamefont {Day}, \citenamefont {LeDuc},\ and\ \citenamefont
  {Zmuidzinas}}]{ho2012wideband}%
  \BibitemOpen
  \bibfield  {author} {\bibinfo {author} {\bibfnamefont {B.}~\bibnamefont
  {Ho~Eom}}, \bibinfo {author} {\bibfnamefont {P.~K.}\ \bibnamefont {Day}},
  \bibinfo {author} {\bibfnamefont {H.~G.}\ \bibnamefont {LeDuc}},\ and\
  \bibinfo {author} {\bibfnamefont {J.}~\bibnamefont {Zmuidzinas}},\ }\bibfield
   {title} {\bibinfo {title} {\textit{A wideband, low-noise superconducting
  amplifier with high dynamic range}},\ }\href
  {https://www.nature.com/articles/nphys2356} {\bibfield  {journal} {\bibinfo
  {journal} {Nature Physics}\ }\textbf {\bibinfo {volume} {8}},\ \bibinfo
  {pages} {623} (\bibinfo {year} {2012})}\BibitemShut {NoStop}%
\bibitem [{\citenamefont {Vissers}\ \emph {et~al.}(2016)\citenamefont
  {Vissers}, \citenamefont {Erickson}, \citenamefont {Ku}, \citenamefont
  {Vale}, \citenamefont {Wu}, \citenamefont {Hilton},\ and\ \citenamefont
  {Pappas}}]{vissers2016low}%
  \BibitemOpen
  \bibfield  {author} {\bibinfo {author} {\bibfnamefont {M.~R.}\ \bibnamefont
  {Vissers}}, \bibinfo {author} {\bibfnamefont {R.~P.}\ \bibnamefont
  {Erickson}}, \bibinfo {author} {\bibfnamefont {H.-S.}\ \bibnamefont {Ku}},
  \bibinfo {author} {\bibfnamefont {L.}~\bibnamefont {Vale}}, \bibinfo {author}
  {\bibfnamefont {X.}~\bibnamefont {Wu}}, \bibinfo {author} {\bibfnamefont
  {G.~C.}\ \bibnamefont {Hilton}},\ and\ \bibinfo {author} {\bibfnamefont
  {D.~P.}\ \bibnamefont {Pappas}},\ }\bibfield  {title} {\bibinfo {title}
  {\textit{Low-noise kinetic inductance traveling-wave amplifier using
  three-wave mixing}},\ }\href {https://doi.org/10.1063/1.4937922} {\bibfield
  {journal} {\bibinfo  {journal} {Applied Physics Letters}\ }\textbf {\bibinfo
  {volume} {108}},\ \bibinfo {pages} {012601} (\bibinfo {year}
  {2016})}\BibitemShut {NoStop}%
\bibitem [{\citenamefont {Shu}\ \emph {et~al.}(2021)\citenamefont {Shu},
  \citenamefont {Klimovich}, \citenamefont {Eom}, \citenamefont {Beyer},
  \citenamefont {Thakur}, \citenamefont {Leduc},\ and\ \citenamefont
  {Day}}]{shu2021nonlinearity}%
  \BibitemOpen
  \bibfield  {author} {\bibinfo {author} {\bibfnamefont {S.}~\bibnamefont
  {Shu}}, \bibinfo {author} {\bibfnamefont {N.}~\bibnamefont {Klimovich}},
  \bibinfo {author} {\bibfnamefont {B.~H.}\ \bibnamefont {Eom}}, \bibinfo
  {author} {\bibfnamefont {A.~D.}\ \bibnamefont {Beyer}}, \bibinfo {author}
  {\bibfnamefont {R.~B.}\ \bibnamefont {Thakur}}, \bibinfo {author}
  {\bibfnamefont {H.~G.}\ \bibnamefont {Leduc}},\ and\ \bibinfo {author}
  {\bibfnamefont {P.~K.}\ \bibnamefont {Day}},\ }\bibfield  {title} {\bibinfo
  {title} {\textit{Nonlinearity and wide-band parametric amplification in a
  (Nb,Ti)N microstrip transmission line}},\ }\href
  {https://doi.org/10.1103/PhysRevResearch.3.023184} {\bibfield  {journal}
  {\bibinfo  {journal} {Phys. Rev. Res.}\ }\textbf {\bibinfo {volume} {3}},\
  \bibinfo {pages} {023184} (\bibinfo {year} {2021})}\BibitemShut {NoStop}%
\bibitem [{\citenamefont {Malnou}\ \emph {et~al.}(2021)\citenamefont {Malnou},
  \citenamefont {Vissers}, \citenamefont {Wheeler}, \citenamefont {Aumentado},
  \citenamefont {Hubmayr}, \citenamefont {Ullom},\ and\ \citenamefont
  {Gao}}]{malnou2021three}%
  \BibitemOpen
  \bibfield  {author} {\bibinfo {author} {\bibfnamefont {M.}~\bibnamefont
  {Malnou}}, \bibinfo {author} {\bibfnamefont {M.}~\bibnamefont {Vissers}},
  \bibinfo {author} {\bibfnamefont {J.}~\bibnamefont {Wheeler}}, \bibinfo
  {author} {\bibfnamefont {J.}~\bibnamefont {Aumentado}}, \bibinfo {author}
  {\bibfnamefont {J.}~\bibnamefont {Hubmayr}}, \bibinfo {author} {\bibfnamefont
  {J.}~\bibnamefont {Ullom}},\ and\ \bibinfo {author} {\bibfnamefont
  {J.}~\bibnamefont {Gao}},\ }\bibfield  {title} {\bibinfo {title}
  {\textit{Three-Wave Mixing Kinetic Inductance Traveling-Wave Amplifier with
  Near-Quantum-Limited Noise Performance}},\ }\href
  {https://link.aps.org/doi/10.1103/PRXQuantum.2.010302} {\bibfield  {journal}
  {\bibinfo  {journal} {PRX Quantum}\ }\textbf {\bibinfo {volume} {2}},\
  \bibinfo {pages} {010302} (\bibinfo {year} {2021})}\BibitemShut {NoStop}%
\bibitem [{\citenamefont {Howe}\ \emph
  {et~al.}(2025{\natexlab{a}})\citenamefont {Howe}, \citenamefont {Giachero},
  \citenamefont {Vissers}, \citenamefont {Campana}, \citenamefont {Wheeler},
  \citenamefont {Gao}, \citenamefont {Austermann}, \citenamefont {Hubmayr},
  \citenamefont {Nucciotti},\ and\ \citenamefont {Ullom}}]{howe2025kinetic}%
  \BibitemOpen
  \bibfield  {author} {\bibinfo {author} {\bibfnamefont {L.}~\bibnamefont
  {Howe}}, \bibinfo {author} {\bibfnamefont {A.}~\bibnamefont {Giachero}},
  \bibinfo {author} {\bibfnamefont {M.}~\bibnamefont {Vissers}}, \bibinfo
  {author} {\bibfnamefont {P.}~\bibnamefont {Campana}}, \bibinfo {author}
  {\bibfnamefont {J.}~\bibnamefont {Wheeler}}, \bibinfo {author} {\bibfnamefont
  {J.}~\bibnamefont {Gao}}, \bibinfo {author} {\bibfnamefont {J.}~\bibnamefont
  {Austermann}}, \bibinfo {author} {\bibfnamefont {J.}~\bibnamefont {Hubmayr}},
  \bibinfo {author} {\bibfnamefont {A.}~\bibnamefont {Nucciotti}},\ and\
  \bibinfo {author} {\bibfnamefont {J.}~\bibnamefont {Ullom}},\ }\bibfield
  {title} {\bibinfo {title} {\textit{Kinetic Inductance Traveling Wave
  Parametric Amplifiers Near the Quantum Limit: Methodology and
  Characterization}},\ }\href {https://arxiv.org/abs/2507.07706} {\bibfield
  {journal} {\bibinfo  {journal} {arXiv:2507.07706}\ } (\bibinfo {year}
  {2025}{\natexlab{a}})}\BibitemShut {NoStop}%
\bibitem [{\citenamefont {Boutan}\ \emph {et~al.}(2026)\citenamefont {Boutan},
  \citenamefont {Lentz}, \citenamefont {Shiu}, \citenamefont {Erdag},
  \citenamefont {Jones}, \citenamefont {Vlack}, \citenamefont {Howe},
  \citenamefont {Giachero}, \citenamefont {Szypryt}, \citenamefont {Vissers},
  \citenamefont {Austermann}, \citenamefont {Hubmayr}, \citenamefont {Knirck},
  \citenamefont {Bennett},\ and\ \citenamefont {Ullom}}]{boutan2026operation}%
  \BibitemOpen
  \bibfield  {author} {\bibinfo {author} {\bibfnamefont {C.}~\bibnamefont
  {Boutan}}, \bibinfo {author} {\bibfnamefont {E.}~\bibnamefont {Lentz}},
  \bibinfo {author} {\bibfnamefont {C.}~\bibnamefont {Shiu}}, \bibinfo {author}
  {\bibfnamefont {D.}~\bibnamefont {Erdag}}, \bibinfo {author} {\bibfnamefont
  {S.}~\bibnamefont {Jones}}, \bibinfo {author} {\bibfnamefont {J.~V.}\
  \bibnamefont {Vlack}}, \bibinfo {author} {\bibfnamefont {L.}~\bibnamefont
  {Howe}}, \bibinfo {author} {\bibfnamefont {A.}~\bibnamefont {Giachero}},
  \bibinfo {author} {\bibfnamefont {P.}~\bibnamefont {Szypryt}}, \bibinfo
  {author} {\bibfnamefont {M.}~\bibnamefont {Vissers}}, \bibinfo {author}
  {\bibfnamefont {J.}~\bibnamefont {Austermann}}, \bibinfo {author}
  {\bibfnamefont {J.}~\bibnamefont {Hubmayr}}, \bibinfo {author} {\bibfnamefont
  {S.}~\bibnamefont {Knirck}}, \bibinfo {author} {\bibfnamefont
  {D.}~\bibnamefont {Bennett}},\ and\ \bibinfo {author} {\bibfnamefont
  {J.}~\bibnamefont {Ullom}},\ }\bibfield  {title} {\bibinfo {title}
  {\textit{Operation of Unshielded Kinetic-Inductance Traveling-Wave Parametric
  Amplifiers in Multi-Tesla Fields}},\ }\href
  {https://arxiv.org/abs/2608.25328} {\bibfield  {journal} {\bibinfo  {journal}
  {arXiv preprint arXiv:2608.25328}\ } (\bibinfo {year} {2026})}\BibitemShut
  {NoStop}%
\bibitem [{\citenamefont {Frasca}\ \emph {et~al.}(2024)\citenamefont {Frasca},
  \citenamefont {Roy}, \citenamefont {Beaulieu},\ and\ \citenamefont
  {Scarlino}}]{frasca2024three}%
  \BibitemOpen
  \bibfield  {author} {\bibinfo {author} {\bibfnamefont {S.}~\bibnamefont
  {Frasca}}, \bibinfo {author} {\bibfnamefont {C.}~\bibnamefont {Roy}},
  \bibinfo {author} {\bibfnamefont {G.}~\bibnamefont {Beaulieu}},\ and\
  \bibinfo {author} {\bibfnamefont {P.}~\bibnamefont {Scarlino}},\ }\bibfield
  {title} {\bibinfo {title} {\textit{Three-wave-mixing quantum-limited kinetic
  inductance parametric amplifier operating at 6 T near 1 K}},\ }\href
  {https://journals.aps.org/prapplied/abstract/10.1103/PhysRevApplied.21.024011}
  {\bibfield  {journal} {\bibinfo  {journal} {Physical Review Applied}\
  }\textbf {\bibinfo {volume} {21}},\ \bibinfo {pages} {024011} (\bibinfo
  {year} {2024})}\BibitemShut {NoStop}%
\bibitem [{\citenamefont {Xu}\ \emph {et~al.}(2023)\citenamefont {Xu},
  \citenamefont {Cheng}, \citenamefont {Wu}, \citenamefont {Liu},\ and\
  \citenamefont {Tang}}]{xu2023magnetic}%
  \BibitemOpen
  \bibfield  {author} {\bibinfo {author} {\bibfnamefont {M.}~\bibnamefont
  {Xu}}, \bibinfo {author} {\bibfnamefont {R.}~\bibnamefont {Cheng}}, \bibinfo
  {author} {\bibfnamefont {Y.}~\bibnamefont {Wu}}, \bibinfo {author}
  {\bibfnamefont {G.}~\bibnamefont {Liu}},\ and\ \bibinfo {author}
  {\bibfnamefont {H.~X.}\ \bibnamefont {Tang}},\ }\bibfield  {title} {\bibinfo
  {title} {\textit{Magnetic field-resilient quantum-limited parametric
  amplifier}},\ }\href
  {https://journals.aps.org/prxquantum/abstract/10.1103/PRXQuantum.4.010322}
  {\bibfield  {journal} {\bibinfo  {journal} {PRX Quantum}\ }\textbf {\bibinfo
  {volume} {4}},\ \bibinfo {pages} {010322} (\bibinfo {year}
  {2023})}\BibitemShut {NoStop}%
\bibitem [{\citenamefont {Khalifa}\ and\ \citenamefont
  {Salfi}(2023)}]{khalifa2023nonlinearity}%
  \BibitemOpen
  \bibfield  {author} {\bibinfo {author} {\bibfnamefont {M.}~\bibnamefont
  {Khalifa}}\ and\ \bibinfo {author} {\bibfnamefont {J.}~\bibnamefont
  {Salfi}},\ }\bibfield  {title} {\bibinfo {title} {\textit{Nonlinearity and
  Parametric Amplification of Superconducting Nanowire Resonators in Magnetic
  Field}},\ }\href {https://doi.org/10.1103/PhysRevApplied.19.034024}
  {\bibfield  {journal} {\bibinfo  {journal} {Phys. Rev. Appl.}\ }\textbf
  {\bibinfo {volume} {19}},\ \bibinfo {pages} {034024} (\bibinfo {year}
  {2023})}\BibitemShut {NoStop}%
\bibitem [{\citenamefont {Malnou}\ \emph {et~al.}(2018)\citenamefont {Malnou},
  \citenamefont {Palken}, \citenamefont {Vale}, \citenamefont {Hilton},\ and\
  \citenamefont {Lehnert}}]{malnou2018optimal}%
  \BibitemOpen
  \bibfield  {author} {\bibinfo {author} {\bibfnamefont {M.}~\bibnamefont
  {Malnou}}, \bibinfo {author} {\bibfnamefont {D.~A.}\ \bibnamefont {Palken}},
  \bibinfo {author} {\bibfnamefont {L.~R.}\ \bibnamefont {Vale}}, \bibinfo
  {author} {\bibfnamefont {G.~C.}\ \bibnamefont {Hilton}},\ and\ \bibinfo
  {author} {\bibfnamefont {K.~W.}\ \bibnamefont {Lehnert}},\ }\bibfield
  {title} {\bibinfo {title} {\textit{Optimal Operation of a Josephson
  Parametric Amplifier for Vacuum Squeezing}},\ }\href
  {https://doi.org/10.1103/PhysRevApplied.9.044023} {\bibfield  {journal}
  {\bibinfo  {journal} {Phys. Rev. Appl.}\ }\textbf {\bibinfo {volume} {9}},\
  \bibinfo {pages} {044023} (\bibinfo {year} {2018})}\BibitemShut {NoStop}%
\bibitem [{\citenamefont {Howe}\ \emph
  {et~al.}(2025{\natexlab{b}})\citenamefont {Howe}, \citenamefont {Giachero},
  \citenamefont {Vissers}, \citenamefont {Wheeler}, \citenamefont {Austermann},
  \citenamefont {Hubmayr},\ and\ \citenamefont {Ullom}}]{howe2025compact}%
  \BibitemOpen
  \bibfield  {author} {\bibinfo {author} {\bibfnamefont {L.}~\bibnamefont
  {Howe}}, \bibinfo {author} {\bibfnamefont {A.}~\bibnamefont {Giachero}},
  \bibinfo {author} {\bibfnamefont {M.}~\bibnamefont {Vissers}}, \bibinfo
  {author} {\bibfnamefont {J.}~\bibnamefont {Wheeler}}, \bibinfo {author}
  {\bibfnamefont {J.}~\bibnamefont {Austermann}}, \bibinfo {author}
  {\bibfnamefont {J.}~\bibnamefont {Hubmayr}},\ and\ \bibinfo {author}
  {\bibfnamefont {J.}~\bibnamefont {Ullom}},\ }\bibfield  {title} {\bibinfo
  {title} {\textit{Compact superconducting kinetic inductance traveling wave
  parametric amplifiers with on-chip RF components}},\ }\href
  {https://ieeexplore.ieee.org/abstract/document/10937220/} {\bibfield
  {journal} {\bibinfo  {journal} {IEEE": Transactions on Applied
  Superconductivity}\ } (\bibinfo {year} {2025}{\natexlab{b}})}\BibitemShut
  {NoStop}%
\bibitem [{\citenamefont {Houde}\ \emph {et~al.}(2019)\citenamefont {Houde},
  \citenamefont {Govia},\ and\ \citenamefont {Clerk}}]{houde2019loss}%
  \BibitemOpen
  \bibfield  {author} {\bibinfo {author} {\bibfnamefont {M.}~\bibnamefont
  {Houde}}, \bibinfo {author} {\bibfnamefont {L.}~\bibnamefont {Govia}},\ and\
  \bibinfo {author} {\bibfnamefont {A.}~\bibnamefont {Clerk}},\ }\bibfield
  {title} {\bibinfo {title} {\textit{Loss Asymmetries in Quantum Traveling-Wave
  Parametric Amplifiers}},\ }\href
  {https://doi.org/10.1103/PhysRevApplied.12.034054} {\bibfield  {journal}
  {\bibinfo  {journal} {Phys. Rev. Appl.}\ }\textbf {\bibinfo {volume} {12}},\
  \bibinfo {pages} {034054} (\bibinfo {year} {2019})}\BibitemShut {NoStop}%
\bibitem [{\citenamefont {Bultink}\ \emph {et~al.}(2018)\citenamefont
  {Bultink}, \citenamefont {Tarasinski}, \citenamefont {Haandb{\ae}k},
  \citenamefont {Poletto}, \citenamefont {Haider}, \citenamefont {Michalak},
  \citenamefont {Bruno},\ and\ \citenamefont {DiCarlo}}]{bultink2018general}%
  \BibitemOpen
  \bibfield  {author} {\bibinfo {author} {\bibfnamefont {C.~C.}\ \bibnamefont
  {Bultink}}, \bibinfo {author} {\bibfnamefont {B.}~\bibnamefont {Tarasinski}},
  \bibinfo {author} {\bibfnamefont {N.}~\bibnamefont {Haandb{\ae}k}}, \bibinfo
  {author} {\bibfnamefont {S.}~\bibnamefont {Poletto}}, \bibinfo {author}
  {\bibfnamefont {N.}~\bibnamefont {Haider}}, \bibinfo {author} {\bibfnamefont
  {D.~J.}\ \bibnamefont {Michalak}}, \bibinfo {author} {\bibfnamefont
  {A.}~\bibnamefont {Bruno}},\ and\ \bibinfo {author} {\bibfnamefont
  {L.}~\bibnamefont {DiCarlo}},\ }\bibfield  {title} {\bibinfo {title}
  {\textit{General method for extracting the quantum efficiency of dispersive
  qubit readout in circuit QED}},\ }\href {https://doi.org/10.1063/1.5015954}
  {\bibfield  {journal} {\bibinfo  {journal} {Applied Physics Letters}\
  }\textbf {\bibinfo {volume} {112}},\ \bibinfo {pages} {092601} (\bibinfo
  {year} {2018})}\BibitemShut {NoStop}%
\bibitem [{\citenamefont {Wang}\ \emph {et~al.}(2025)\citenamefont {Wang},
  \citenamefont {Peng}, \citenamefont {Knecht}, \citenamefont {Cunningham},
  \citenamefont {Lombo}, \citenamefont {Yen}, \citenamefont {Zaidenberg},
  \citenamefont {Gingras}, \citenamefont {Niedzielski}, \citenamefont
  {Stickler} \emph {et~al.}}]{wang2025high}%
  \BibitemOpen
  \bibfield  {author} {\bibinfo {author} {\bibfnamefont {J.}~\bibnamefont
  {Wang}}, \bibinfo {author} {\bibfnamefont {K.}~\bibnamefont {Peng}}, \bibinfo
  {author} {\bibfnamefont {J.~M.}\ \bibnamefont {Knecht}}, \bibinfo {author}
  {\bibfnamefont {G.~D.}\ \bibnamefont {Cunningham}}, \bibinfo {author}
  {\bibfnamefont {A.~E.}\ \bibnamefont {Lombo}}, \bibinfo {author}
  {\bibfnamefont {A.}~\bibnamefont {Yen}}, \bibinfo {author} {\bibfnamefont
  {D.~A.}\ \bibnamefont {Zaidenberg}}, \bibinfo {author} {\bibfnamefont
  {M.}~\bibnamefont {Gingras}}, \bibinfo {author} {\bibfnamefont {B.~M.}\
  \bibnamefont {Niedzielski}}, \bibinfo {author} {\bibfnamefont
  {H.}~\bibnamefont {Stickler}}, \emph {et~al.},\ }\bibfield  {title} {\bibinfo
  {title} {\textit{High-Efficiency, Low-Loss Floquet-mode Traveling Wave
  Parametric Amplifier}},\ }\href {https://arxiv.org/abs/2503.11812} {\bibfield
   {journal} {\bibinfo  {journal} {arXiv:2503.11812}\ } (\bibinfo {year}
  {2025})}\BibitemShut {NoStop}%
\bibitem [{\citenamefont {Howe}\ \emph {et~al.}(2026)\citenamefont {Howe},
  \citenamefont {Giachero}, \citenamefont {Vissers}, \citenamefont {Shiu},
  \citenamefont {Duff}, \citenamefont {Austermann}, \citenamefont {Hubmayr},\
  and\ \citenamefont {Ullom}}]{howe2026multi}%
  \BibitemOpen
  \bibfield  {author} {\bibinfo {author} {\bibfnamefont {L.}~\bibnamefont
  {Howe}}, \bibinfo {author} {\bibfnamefont {A.}~\bibnamefont {Giachero}},
  \bibinfo {author} {\bibfnamefont {M.}~\bibnamefont {Vissers}}, \bibinfo
  {author} {\bibfnamefont {C.}~\bibnamefont {Shiu}}, \bibinfo {author}
  {\bibfnamefont {S.}~\bibnamefont {Duff}}, \bibinfo {author} {\bibfnamefont
  {J.}~\bibnamefont {Austermann}}, \bibinfo {author} {\bibfnamefont
  {J.}~\bibnamefont {Hubmayr}},\ and\ \bibinfo {author} {\bibfnamefont
  {J.}~\bibnamefont {Ullom}},\ }\bibfield  {title} {\bibinfo {title}
  {\textit{Multi-stage Quantum Amplifier Readout Chain}},\ }\href
  {https://arxiv.org/abs/2607.07614} {\bibfield  {journal} {\bibinfo  {journal}
  {arXiv preprint arXiv:2607.07614}\ } (\bibinfo {year} {2026})}\BibitemShut
  {NoStop}%
\bibitem [{\citenamefont {Yurke}\ and\ \citenamefont
  {Buks}(2006)}]{yurke2006performance}%
  \BibitemOpen
  \bibfield  {author} {\bibinfo {author} {\bibfnamefont {B.}~\bibnamefont
  {Yurke}}\ and\ \bibinfo {author} {\bibfnamefont {E.}~\bibnamefont {Buks}},\
  }\bibfield  {title} {\bibinfo {title} {\textit{Performance of
  Cavity-Parametric Amplifiers, Employing Kerr Nonlinearites, in the Presence
  of Two-Photon Loss}},\ }\href {https://doi.org/10.1109/JLT.2006.884490}
  {\bibfield  {journal} {\bibinfo  {journal} {Journal of Lightwave Technology}\
  }\textbf {\bibinfo {volume} {24}},\ \bibinfo {pages} {5054} (\bibinfo {year}
  {2006})}\BibitemShut {NoStop}%
\bibitem [{\citenamefont {Kern}\ \emph {et~al.}(2023)\citenamefont {Kern},
  \citenamefont {Neilinger}, \citenamefont {Il'Ichev}, \citenamefont
  {Sultanov}, \citenamefont {Schmelz}, \citenamefont {Linzen}, \citenamefont
  {Kunert}, \citenamefont {Oelsner}, \citenamefont {Stolz}, \citenamefont
  {Danilov} \emph {et~al.}}]{kern2023reflection}%
  \BibitemOpen
  \bibfield  {author} {\bibinfo {author} {\bibfnamefont {S.}~\bibnamefont
  {Kern}}, \bibinfo {author} {\bibfnamefont {P.}~\bibnamefont {Neilinger}},
  \bibinfo {author} {\bibfnamefont {E.}~\bibnamefont {Il'Ichev}}, \bibinfo
  {author} {\bibfnamefont {A.}~\bibnamefont {Sultanov}}, \bibinfo {author}
  {\bibfnamefont {M.}~\bibnamefont {Schmelz}}, \bibinfo {author} {\bibfnamefont
  {S.}~\bibnamefont {Linzen}}, \bibinfo {author} {\bibfnamefont
  {J.}~\bibnamefont {Kunert}}, \bibinfo {author} {\bibfnamefont
  {G.}~\bibnamefont {Oelsner}}, \bibinfo {author} {\bibfnamefont
  {R.}~\bibnamefont {Stolz}}, \bibinfo {author} {\bibfnamefont
  {A.}~\bibnamefont {Danilov}}, \emph {et~al.},\ }\bibfield  {title} {\bibinfo
  {title} {Reflection-enhanced gain in traveling-wave parametric amplifiers},\
  }\href@noop {} {\bibfield  {journal} {\bibinfo  {journal} {Physical Review
  B}\ }\textbf {\bibinfo {volume} {107}},\ \bibinfo {pages} {174520} (\bibinfo
  {year} {2023})}\BibitemShut {NoStop}%
\bibitem [{\citenamefont {Kaufman}\ \emph {et~al.}(2023)\citenamefont
  {Kaufman}, \citenamefont {White}, \citenamefont {Dykman}, \citenamefont
  {Iorio}, \citenamefont {Sterling}, \citenamefont {Hong}, \citenamefont
  {Opremcak}, \citenamefont {Bengtsson}, \citenamefont {Faoro}, \citenamefont
  {Bardin} \emph {et~al.}}]{kaufman2023josephson}%
  \BibitemOpen
  \bibfield  {author} {\bibinfo {author} {\bibfnamefont {R.}~\bibnamefont
  {Kaufman}}, \bibinfo {author} {\bibfnamefont {T.}~\bibnamefont {White}},
  \bibinfo {author} {\bibfnamefont {M.~I.}\ \bibnamefont {Dykman}}, \bibinfo
  {author} {\bibfnamefont {A.}~\bibnamefont {Iorio}}, \bibinfo {author}
  {\bibfnamefont {G.}~\bibnamefont {Sterling}}, \bibinfo {author}
  {\bibfnamefont {S.}~\bibnamefont {Hong}}, \bibinfo {author} {\bibfnamefont
  {A.}~\bibnamefont {Opremcak}}, \bibinfo {author} {\bibfnamefont
  {A.}~\bibnamefont {Bengtsson}}, \bibinfo {author} {\bibfnamefont
  {L.}~\bibnamefont {Faoro}}, \bibinfo {author} {\bibfnamefont {J.~C.}\
  \bibnamefont {Bardin}}, \emph {et~al.},\ }\bibfield  {title} {\bibinfo
  {title} {\textit{Josephson parametric amplifier with Chebyshev gain profile
  and high saturation}},\ }\href
  {https://journals.aps.org/prapplied/abstract/10.1103/PhysRevApplied.20.054058}
  {\bibfield  {journal} {\bibinfo  {journal} {Physical Review Applied}\
  }\textbf {\bibinfo {volume} {20}},\ \bibinfo {pages} {054058} (\bibinfo
  {year} {2023})}\BibitemShut {NoStop}%
\bibitem [{\citenamefont {Peng}\ \emph
  {et~al.}(2022{\natexlab{a}})\citenamefont {Peng}, \citenamefont {Poore},
  \citenamefont {Krantz}, \citenamefont {Root},\ and\ \citenamefont
  {O’Brien}}]{peng2022x}%
  \BibitemOpen
  \bibfield  {author} {\bibinfo {author} {\bibfnamefont {K.}~\bibnamefont
  {Peng}}, \bibinfo {author} {\bibfnamefont {R.}~\bibnamefont {Poore}},
  \bibinfo {author} {\bibfnamefont {P.}~\bibnamefont {Krantz}}, \bibinfo
  {author} {\bibfnamefont {D.~E.}\ \bibnamefont {Root}},\ and\ \bibinfo
  {author} {\bibfnamefont {K.~P.}\ \bibnamefont {O’Brien}},\ }\bibfield
  {title} {\bibinfo {title} {\textit{X-parameter based design and simulation of
  Josephson traveling-wave parametric amplifiers for quantum computing
  applications}},\ }in\ \href
  {https://ieeexplore.ieee.org/abstract/document/9951227} {\emph {\bibinfo
  {booktitle} {2022 IEEE International Conference on Quantum Computing and
  Engineering (QCE)}}}\ (\bibinfo {organization} {IEEE},\ \bibinfo {year}
  {2022})\ pp.\ \bibinfo {pages} {331--340}\BibitemShut {NoStop}%
\bibitem [{\citenamefont {Peng}\ \emph
  {et~al.}(2022{\natexlab{b}})\citenamefont {Peng}, \citenamefont {Naghiloo},
  \citenamefont {Wang}, \citenamefont {Cunningham}, \citenamefont {Ye},\ and\
  \citenamefont {O’Brien}}]{peng2022floquet}%
  \BibitemOpen
  \bibfield  {author} {\bibinfo {author} {\bibfnamefont {K.}~\bibnamefont
  {Peng}}, \bibinfo {author} {\bibfnamefont {M.}~\bibnamefont {Naghiloo}},
  \bibinfo {author} {\bibfnamefont {J.}~\bibnamefont {Wang}}, \bibinfo {author}
  {\bibfnamefont {G.~D.}\ \bibnamefont {Cunningham}}, \bibinfo {author}
  {\bibfnamefont {Y.}~\bibnamefont {Ye}},\ and\ \bibinfo {author}
  {\bibfnamefont {K.~P.}\ \bibnamefont {O’Brien}},\ }\bibfield  {title}
  {\bibinfo {title} {\textit{Floquet-mode traveling-wave parametric
  amplifiers}},\ }\href
  {https://journals.aps.org/prxquantum/abstract/10.1103/PRXQuantum.3.020306}
  {\bibfield  {journal} {\bibinfo  {journal} {PRX Quantum}\ }\textbf {\bibinfo
  {volume} {3}},\ \bibinfo {pages} {020306} (\bibinfo {year}
  {2022}{\natexlab{b}})}\BibitemShut {NoStop}%
\bibitem [{\citenamefont {Bergeal}\ \emph {et~al.}(2012)\citenamefont
  {Bergeal}, \citenamefont {Schackert}, \citenamefont {Frunzio}, \citenamefont
  {Prober},\ and\ \citenamefont {Devoret}}]{bergeal2012mesoscopic}%
  \BibitemOpen
  \bibfield  {author} {\bibinfo {author} {\bibfnamefont {N.}~\bibnamefont
  {Bergeal}}, \bibinfo {author} {\bibfnamefont {F.}~\bibnamefont {Schackert}},
  \bibinfo {author} {\bibfnamefont {L.}~\bibnamefont {Frunzio}}, \bibinfo
  {author} {\bibfnamefont {D.}~\bibnamefont {Prober}},\ and\ \bibinfo {author}
  {\bibfnamefont {M.}~\bibnamefont {Devoret}},\ }\bibfield  {title} {\bibinfo
  {title} {\textit{Mesoscopic resistor as a self-calibrating quantum noise
  source}},\ }\href {https://pubs.aip.org/aip/apl/article/100/20/203507/25498}
  {\bibfield  {journal} {\bibinfo  {journal} {Applied Physics Letters}\
  }\textbf {\bibinfo {volume} {100}} (\bibinfo {year} {2012})}\BibitemShut
  {NoStop}%
\bibitem [{\citenamefont {Campana}\ \emph {et~al.}(2024)\citenamefont
  {Campana}, \citenamefont {Howe},\ and\ \citenamefont
  {Giachero}}]{twpasolver}%
  \BibitemOpen
  \bibfield  {author} {\bibinfo {author} {\bibfnamefont {P.}~\bibnamefont
  {Campana}}, \bibinfo {author} {\bibfnamefont {L.}~\bibnamefont {Howe}},\ and\
  \bibinfo {author} {\bibfnamefont {A.}~\bibnamefont {Giachero}},\ }\href@noop
  {} {\bibinfo {title} {{\textit{Coupled Mode Equations solver for Traveling
  Wave Parametric Amplifiers}}}},\ \bibinfo {howpublished}
  {\url{https://github.com/twpalab/twpasolver}} (\bibinfo {year}
  {2024})\BibitemShut {NoStop}%
\end{thebibliography}%

\clearpage
\appendix

\renewcommand{\thefigure}{S.\arabic{figure}}
\renewcommand{\theHfigure}{S.\arabic{figure}}
\counterwithout*{equation}{section}
\renewcommand{\theequation}{S.\arabic{equation}}
\renewcommand{\theHequation}{S.\arabic{equation}}
\setcounter{figure}{0}
\setcounter{equation}{0}

\begin{titlepage}
  \centering
  \vskip 60pt
  \LARGE Wideband Kinetic Inductance Squeezer -- Supplementary Information \par
  \vspace{5mm}
\end{titlepage}

\onecolumngrid

\vspace{-5mm}

\section{Vacuum Squeezing Measurement Efficiency Calibration}
\label{app:hemt_noise}
\begin{figure*}[b]
	\centering
	\includegraphics[width=0.9\textwidth]{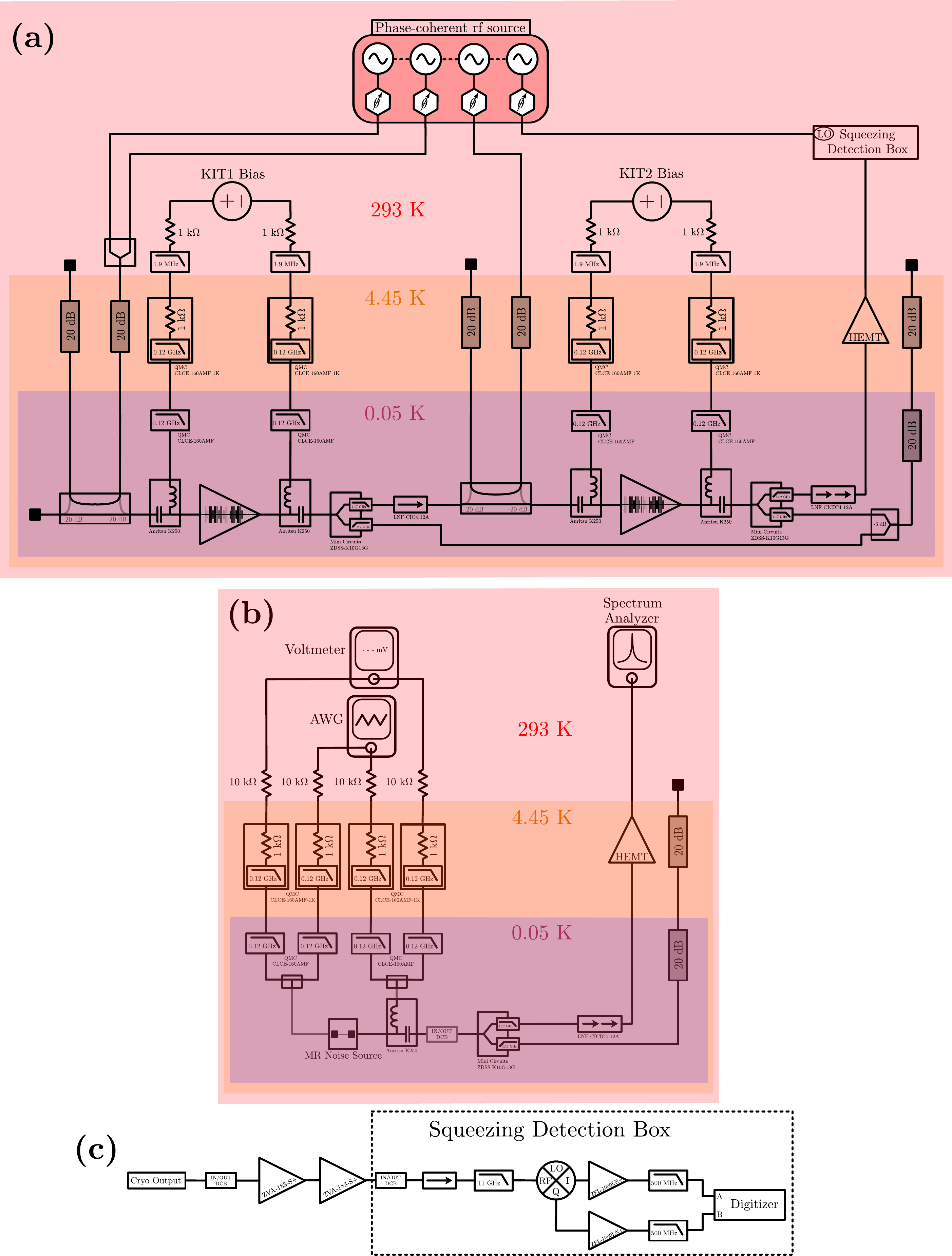}
	\caption{Complete experimental setups. \textbf{(a)} Dilution refrigerator wiring diagram for dual-KTWPA system. Switching to the single-KTWPA configuration amounts to removing the chain of components from the second isolator to the last bias tee. \textbf{(b)} Setup for measuring the system noise (measurement efficiency) for the vacuum squeezing measurement. The self-calibrating mesoscopic resistor (MR) noise source is placed at the squeezer output reference plane. \textbf{(c)} Homodyne, non-degenerate squeezing detection chain schematic.}
	\label{fig:full_schematics}
\end{figure*}

Reconstruction of the squeezing level at the squeezer output requires accurate calibration of the amplifier chain system noise at this reference plane. We use a diffusive nanowire as a calibrated hot electron noise source to determine the squeezed vacuum measurement efficiency, $\eta_\text{meas}$. After completing the vacuum squeezing measurements detailed in the main text we perform a second cooldown where we remove the squeezer and mount this mesoscopic resistor (MR) noise source exactly at the squeezer's output reference plane. Fig.~\ref{fig:full_schematics}(b) shows the experimental setup for this measurement. The squeezer output reference plane corresponds to the plane between the dc block and the diplexer -- where the bias tee and dc block are required for differential biasing (the bias tee and MR package are floated from cryostat ground) of the noise source.

The effective temperature of the resistor in the mesoscopic regime of $\ell_\text{e-e} < \ell < \ell_{e-ph}$ is a function of the applied voltage bias, $V$,
\begin{equation}
	T_{\mathrm{eff}}(V)
	=\frac{T_0}{2}
	\left[
	1+\left(\zeta+\frac{1}{\zeta}\right)\tan^{-1}\zeta
	\right],
	\qquad
	\zeta=\frac{\sqrt{3}}{2\pi}
	\frac{e(V-V_{\mathrm{off}})}{k_{\mathrm B}T_0}.
	\label{eq:rmeso_teff}
\end{equation}
$V_\text{off}$ is an offset voltage capturing trigger misalignment between the MR bias and each spectrum analyzer (SA) point, $e$ is the electron charge, $k_B$ is the Boltzmann constant, and $T_0$ is the thermal bath temperature. The noise (in photon-normalized units) emitted by the MR at signal frequency, $f$, is
\begin{equation}
	N_{\mathrm{in}}(V)
	=\frac{1}{2}
	\coth\left[\frac{hf}{2k_{\mathrm B}T_{\mathrm{eff}}(V)}\right].
	\label{eq:rmeso_noise}
\end{equation}
For each frequency a SA at room temperature captures an output noise power
\begin{equation}
	N_{\mathrm{out}}(V)
	=G_{\mathrm{sys}}
	\left[
	\eta_{\mathrm{cal}}N_{\mathrm R}(V)
	+(1-\eta_{\mathrm{cal}})N_{\mathrm{bath}}+N_{\mathrm{sys}}
	\right],
	\label{eq:rmeso_fit}
\end{equation}
with $G_{\mathrm{sys}}$ the total amplifier chain system gain, $N_{\mathrm{sys}}$ the receiver-added noise, and $\eta_\text{cal}$ the power transmission between the MR and the reference plane of interest. In this case $\eta_\text{cal}$ contains contributions from the MR impedance mismatch with the 50~$\Omega$ environment, packaging reflections, and the insertion loss of the bias tee and dc block -- which yields $\eta_\text{cal} = -1.3$~dB.

\begin{figure*}[b]
	\centering
	\includegraphics[width=0.99\textwidth]{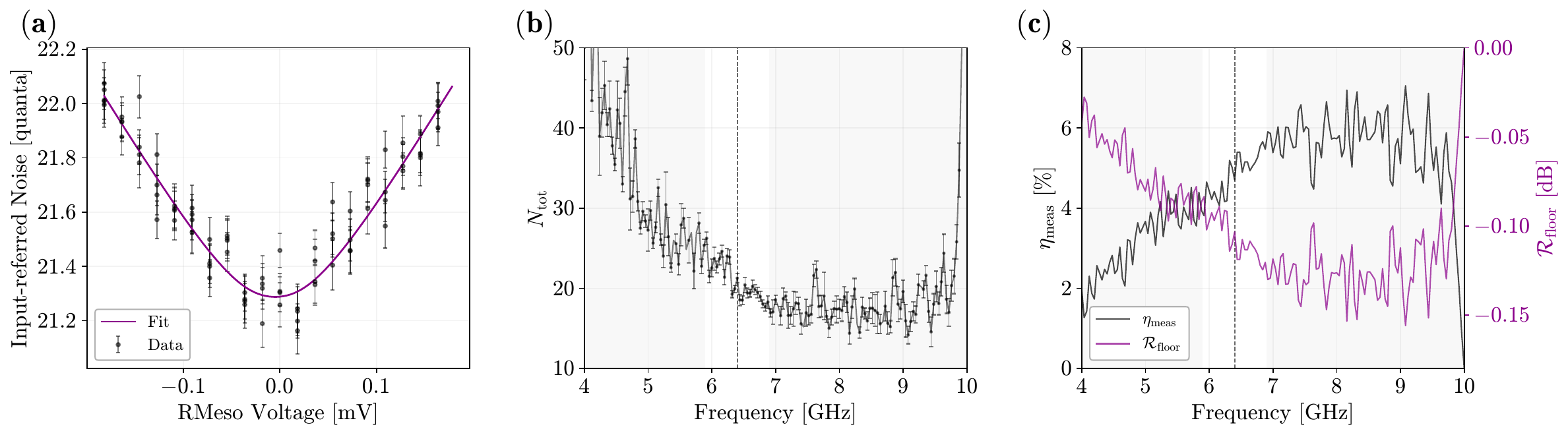}
	\caption{Vacuum squeezing receiver added noise calibration. \textbf{(a)} Data and the resultant fit of four voltage ramp periods showing the calibrated noise generated at 6.4~GHz. Using Eq.~\eqref{eq:rmeso_fit} we extract the system noise at each sampled frequency. \textbf{(b)} Total system noise $N_{\mathrm{tot}}=N_{\mathrm{sys}}+1/2$ versus signal frequency. The error bars show the MCMC uncertainty. \textbf{(c)} Measurement efficiency $\eta_{\mathrm{meas}}$ and perfect-squeezing detection floor. The vertical dashed line in (b) and (c) marks the 6.4~GHz center of the acquisition band (the half-pump frequency). Also, in (b) and (c) regions outside the acquisition band are shaded in light gray.}
	\label{fig:hemt_noise}
\end{figure*}

During measurement we obtain four voltage ramp periods per SA trace and apply a Monte-Carlo-Markov-chain (MCMC) fit to extract the receiver chain-added noise. At 6.4~GHz, the half pump frequency and center of the acquisition band, we obtain $N_\text{sys} = 20.8 \pm 0.6$~quanta and Fig.~\ref{fig:hemt_noise}(a) shows the representative noise ramp divided by the fitted system gain. The periodic repetition of the data results from acquiring multiple bias-ramp periods. Fig.~\ref{fig:hemt_noise}(b) shows the added noise across a wide frequency range with the squeezing acquisition band highlighted. The corresponding measurement efficiency of the detection chain is
\begin{equation}
	\eta_{\mathrm{meas}}
	=\frac{1}{N_{\mathrm{sys}}+1/2}
	=\frac{1}{N_{\mathrm{tot}}}.
	\label{eq:hemt_eta}
\end{equation}
and the detection-ratio floor is
\begin{equation}
	R_{\mathrm{floor}}
	=1-\frac{\eta_{\mathrm{meas}}}{2}
	=\frac{N_{\mathrm{sys}}}{N_{\mathrm{tot}}}
	=\frac{2N_{\mathrm{sys}}}{1+2N_{\mathrm{sys}}}.
	\label{eq:hemt_floor}
\end{equation}
At 6.4~GHz we obtain a measurement efficiency of $4.7\%$ and a detection floor of -0.10~~dB. Fig.~\ref{fig:hemt_noise}(c) shows both $\eta_\text{meas}$ and $\mathcal{R}_\text{floor}$ over the entire characterized band.

\section{Full Experimental Schematics\label{app:full_schematic}}
The complete dilution refrigerator and room temperature detection chain experimental setups for the dual-KTWPA coherent tone and vacuum squeezing measurements, the HEMT noise calibration setup, and the room temperature detection hardware, are shown in Fig.~\ref{fig:full_schematics}.

\section{Statistical precision of squeezing reconstruction}
\label{app:measurement_statistics}

Here we present our formal statistical discussion of the squeezing detection difficulty problem presented in Sec.~\ref{sec:noisy_detection}. Consider a squeezed-quadrature PSD bin for which wes detect squeezing with quantifiable distance from $R_\text{floor})$. We refer to this as a \textit{resolved} bin and write $R=R_-^{\mathrm{det}}=P_{\mathrm{on}}/P_{\mathrm{off}}$ for its underlying pump-on/off power ratio. Assume a stationary receiver and statistically independent noise records, with independent equal-variance Gaussian real and imaginary FFT components. A single periodogram power then has two real degrees of freedom, mean $P$, and variance $P^2$. Averaging $M$ such power bins gives $\operatorname{Var}(\overline P)=P^2/M$, with $\overline P$ the $M$-ensemble average in the bin. The relative standard deviation decreases as $1/\sqrt{M}$. Independent numerator and denominator errors, $\sigma_R$, in $\overline R_0=\overline P_{\mathrm{on}}/\overline P_{\mathrm{off}}$ give, to leading order in the inverse number of averages,
\begin{equation}
 \sigma_R^2
 \simeq R^2\left(\frac{1}{M_{\mathrm{on}}}+\frac{1}{M_{\mathrm{off}}}\right)
 =\frac{4R^2}{N_{\mathrm{eff}}},
 \qquad M_{\mathrm{on}}=M_{\mathrm{off}}=M,\quad N_{\mathrm{eff}}=2M.
 \label{eq:psd_ratio_averaging}
\end{equation}
Here $N_{\mathrm{eff}}$ counts independent power estimates from \emph{both} states together: one pump-on/off pair contributes two. Independent frequency-bin averages can also contribute when the spectrum is sufficiently constant across the averaging band, but windowing, overlapping records, spectral smoothing, and other correlations require an effective-degree-of-freedom calculation. Directly averaging squared real-quadrature samples instead gives relative variance $2/M$, so that sample-count convention cannot be substituted into Eq.~(\ref{eq:psd_ratio_averaging}) unchanged.

The squeezing spectra displayed in the main text use cubic Savitzky--Golay (SG) smoothing with an 800~kHz window width for each averaged PSD. This PSD is formed from the averaged periodogram of 2500 independent timestreams for both the pump-on/off cases and it is these averaged PSDs which form the power ratio. Identical filter weights $w_j$, normalized by $\sum_jw_j=1$, give $\ln\widehat R_{\mathrm{SG}}=\sum_jw_j\ln(\overline P_{{\rm on},j}/\overline P_{{\rm off},j})$. For independent neighboring frequency bins, $M\gg1$ independent power averages per state, and spectra sufficiently smooth across the window, the log-ratio variance and the corresponding variance-equivalent count in Eq.~(\ref{eq:psd_ratio_averaging}) are
\begin{equation}
 \begin{aligned}
 \operatorname{Var}(\ln\widehat R_{\mathrm{SG}})
 &\simeq \frac{2}{M}\sum_jw_j^2,\\
 N_{\mathrm{eff,SG}}&\simeq\frac{2M}{\sum_jw_j^2}.
 \end{aligned}
 \label{eq:savgol_effective_count}
\end{equation}
For the 800~kHz window used in the paper and native PSD bin spacing of 953.674~Hz, we have 839 unequal SG filter coefficients that give an effective averaging level of $1/\sum_jw_j^2\simeq372.9$ at interior bins. For edge-bins we use an edge-reflect boundary condition to minimize distortion over frequency ranges on order of the 800~kHz smoothing window. With $M=2500$ for pump on and pump off cases, this yields $N_{\mathrm{eff,SG}}\simeq1.86\times10^6$, reducing the statistical standard error by a factor of 19.3 relative to an unsmoothed bin. We choose this smoothing level purely to reduce noisy fluctuations in the PSDs and are careful to fully preserve gain ripple features. Equation~(\ref{eq:savgol_effective_count}) is a large-count variance approximation; the smoothed ratio does not inherit the exact finite-count $F$ distribution used below.

\subsection{Resolving the Distance Above the Detection Floor}

Define the positive linear distance $\Delta R=R-R_{\mathrm{floor}}=(\eta_{\mathrm{meas}}/2)R_-^{\mathrm{src}}$. For a known detection floor (resultant from the receiver measurement efficiency calibration), $\Delta R$ is resolved at $z$ standard errors when $z\sigma_R\leq\Delta R$. This is a statistical precision target: the relative standard deviation of the reconstructed  source ratio (squeezer output vacuum squeezing level) is at most $1/z$. In particular, the values shown in the main text, $z=1,3,6$, correspond to relative standard deviations no larger than $100\%,33.3\%,16.7\%$, respectively. These labels do not specify a hypothesis-test power or an exact confidence-interval coverage, and resolving $\Delta R$ is distinct from merely detecting squeezing below vacuum, whose contrast (distance below vacuum) is $1-R_-^\text{det}$. Eq.~(\ref{eq:psd_ratio_averaging}) yields the large-count effective measurement lower bound
\begin{equation}
 N_{\mathrm{eff}}
 \gtrsim 4z^2
 \left(\frac{1-\eta_{\mathrm{meas}}/2+\Delta R}{\Delta R}\right)^2
 =4z^2\left[1+\frac{2-\eta_{\mathrm{meas}}}{\eta_{\mathrm{meas}} R_-^{\mathrm{src}}}\right]^2.
 \label{eq:floor_gap_measurement_budget}
\end{equation}
The first form compares fixed detection-floor separation, for which dependence on measurement efficiency is modest, and the second compares reconstructed source squeezing -- exhibiting a much stronger efficiency dependence. For all measurement efficiencies, $0<\eta_{\mathrm{meas}}\leq1$, the measurement count diverges as $\Delta R^{-2}$ near $R_\text{floor}$. In particular, at $100\%$ measurement efficiency, $N_{\mathrm{eff}}\sim z^2/\Delta R^2$, even this quantum-limited receiver possesses a finite detection floor and measurement of vanishing $\Delta R$ is impossible.

Following the above discussion, Fig.~\ref{fig:reconstruction_measurement_budget}, and the mean $\Delta R$ of 0.010 we obtain the stated characteristic detection significance of 6.9$\sigma$.

\section{Balanced Detection and Collective-Quadrature Derivations}
\label{app:balanced_detection}

This appendix gives the detailed coherent-field, operator, and vacuum-noise derivations summarized in Sec.~\ref{sec:sqz_theory}.

\subsection{Coherent Signal-Idler Response and Mixer Downconversion}
\label{app:coherent_mixer}

Here we explicitly describe how correlations naturally arising in a parametric amplifier permit phase-sensitive detection of a signal-idler pair. We first consider the coherent response of an ideal, lossless, phase-matched TWPA with an undepleted pump. The signal and idler have a fixed phase-sum relation set by the pump and, at high gain, asymptotically equal output amplitudes. Their joint detection reveals amplified and deamplified components. We then treat the quantum fluctuations about the coherent field using the symmetric collective quadratures.

The coherent probe tone we inject provides a \textit{seed} mode only at the signal frequency, which is then amplified in tandem with the creation of the corresponding idler mode \cite{caves1982quantum, malnou2021three}:
\begin{equation}\label{eq:Is_Ii_vs_x}
\begin{split}
    I_S(x) & = \cosh(g_3 x) I_S(0) \\
    I_I(x) & = i \sqrt{\frac{k_I}{k_S}} \sinh(g_3 x)I_S^*(0).
\end{split}
\end{equation}
$I_S(x)$ and $I_I(x)$ are the complex signal and idler currents, respectively, at position $x$ along the TWPA. $g_3$ is the 3WM coupling per unit length \cite{howe2025kinetic} and $k_S$ ($k_I$) is the signal (idler) wavenumber. The pump phase has been fixed in Eq.~(\ref{eq:Is_Ii_vs_x}) and the complex conjugate of the input signal sets the generated idler phase. The idler at $\omega_I=\omega_p-\omega_S$ is generated even when no coherent tone is injected at that frequency. Taking $k_I\simeq k_S$ for nearby, but distinct, modes gives the signal and idler gains
\begin{equation}
\begin{split}
    G_S  & = \left| \frac{I_S(x)}{I_S(0)} \right|^2 = \cosh^2(g_3 x)  \\
    G_I  & = \left| \frac{I_I(x)}{I_S(0)} \right|^2 = \sinh^2(g_3 x) = G_S - 1.
\end{split}
\end{equation}
At the device output we write $r=g_3L$, with $r$ the parametric rate, $L$ the TWPA total length, and $G=G_S=\cosh^2r$. Below we use equally photon-normalized mode amplitudes, for which the ideal idler conversion gain is $G-1$; conversion back to physical currents retains the wavenumber factor in Eq.~(\ref{eq:Is_Ii_vs_x}). Thus the two coherent output powers approach equality at high gain. The process is symmetric under exchange of the signal and idler: an input at either frequency contributes to both output modes. An unseeded idler has zero coherent amplitude but still contains vacuum fluctuations, giving the high-gain added-noise limit of $1/2$ quantum when only the signal is observed \cite{caves1982quantum, malnou2024low}. The correlations between the two outputs allow their collective fluctuations to be squeezed without violating this single-mode amplification limit.

In this normalization, let $A$ denote the complex representation of the coherent mean field, not a quantum state vector or a physical current. For our single seeded signal mode, choose its input phase as zero and its amplitude as unity, giving the laboratory-frame field
\begin{equation}
    A_{in} = e^{i\omega_S t},
\end{equation}
which is amplified, in tandem with the corresponding idler, to yield the coherent output field
\begin{equation}\label{eq:squeezer_coherent_output}
    A_{out} = \sqrt{G}e^{i\omega_S t} + e^{i\varphi}\sqrt{G - 1}e^{i\omega_I t}.
\end{equation}
Here $\varphi$ is the phase of the parametric conversion coefficient: $\varphi=\phi_p+\varphi_0$ for 3WM and $\varphi=2\phi_p+\varphi_0$ for single-pump 4WM, where $\phi_p$ is the pump phase and $\varphi_0$ is the fixed conversion-phase offset in these field references. The choice $\varphi=\pi/2$ reproduces the fixed pump convention of Eq.~(\ref{eq:Is_Ii_vs_x}). Using a mixer to demodulate the squeezer output may also be thought of as experimentally entering the $\omega_{LO}$ rotating frame. In a balanced detection scheme the LO is placed at the signal-idler midpoint, $\omega_{LO}=(\omega_S+\omega_I)/2$: $\omega_p/2$ for 3WM and $\omega_p$ for single-pump 4WM. This does not require $\omega_S=\omega_I$ or $\Delta=0$. An ideal IQ mixer performs the frequency translation and separates the real and imaginary components. Including the LO phase $\phi_{LO}$, omitting the common mixer conversion factor, and filtering away the sum-frequency terms (separation of timescales), the intermediate-frequency (IF) field is
\begin{equation}
    A_{IF} = e^{-i(\omega_{LO}t+\phi_{LO})} \left[ \sqrt{G}e^{i\omega_S t} + e^{i\varphi}\sqrt{G - 1}e^{i\omega_I t} \right].
\end{equation}
For 3WM, write $\omega_S=\omega_p/2+\Delta$ and $\omega_I=\omega_p/2-\Delta$. The rotation from alignment is $\delta\theta=\phi_{LO}-\varphi/2=\theta-\theta_0$. At alignment, $\delta\theta=0$, the remaining IF phases are $\pm(\Delta t-\varphi/2)$. For a fixed nonzero $\Delta$, choose the IF time origin to absorb this offset; this need not coincide with the digitizer's record start and does not affect complete-cycle averaged powers. With $t$ measured from the chosen origin, the field becomes
\begin{equation}
    A_{IF} = \sqrt{G}e^{i \Delta t} + \sqrt{G - 1}e^{-i \Delta t}.
\end{equation}

Thus the signal and idler appear at opposite IF frequencies, $+\Delta$ and $-\Delta$. By \textit{balanced} we mean that both sidebands contribute with equal detection weight to a given real mixer output. These weights refer to the photon-normalized amplitudes used here; unequal physical-current normalization or frequency-dependent receiver response must be included when this idealization does not hold. A \textit{quadrature} mixer separates the real (\textit{in-phase}) and imaginary (\textit{quadrature}) components and delivers them to distinct IF ports. With the pump--LO phase chosen to align the amplified component with the $I$ port,
\begin{equation}
\begin{split}
    A_{IF}^I & = \sqrt{G} \cos(\Delta t) + \sqrt{G - 1} \cos(-\Delta t) \\
             & = (\sqrt{G} + \sqrt{G - 1}) \cos(\Delta t).
\end{split}
\end{equation}
Similarly, with phase alignment the quadrature port output, $Q$, is
\begin{equation} \label{eq:balanced_q_output}
\begin{split}
    A_{IF}^Q & = \sqrt{G} \sin(\Delta t) + \sqrt{G - 1}\sin(-\Delta t) \\
             & = (\sqrt{G} - \sqrt{G - 1})\sin(\Delta t).
\end{split}
\end{equation}
These coherent responses are the expectation values of the symmetric collective-quadrature projections accessed at the mixer ports -- which is discussed further in Appendix~\ref{app:collective_quadratures}.

Finally, in the high-gain limit ($G\gg1$), $\sqrt{G}+\sqrt{G-1}\simeq2\sqrt{G}$ and $\sqrt{G}-\sqrt{G-1}\simeq1/(2\sqrt{G})$, giving the canonical phase-sensitive result \cite{caves1982quantum, malnou2024low}:
\begin{equation}
\begin{split}
    A_{IF}^I & \simeq 2 \sqrt{G} \cos(\Delta t) \\
    A_{IF}^Q & \simeq \frac{\sin(\Delta t)}{2 \sqrt{G}}.
\end{split}
\label{eq:phase_sens_canonical}
\end{equation}

The coherent quadrature power gains are referenced to the pump-off power in the same mixer port:
\begin{equation}
\begin{split}
    \mathbb{G}_+ & = \frac{(A_{IF,\mathrm{on}}^I)^2}{(A_{IF,\mathrm{off}}^I)^2},
    \qquad
    \mathbb{G}_- = \frac{(A_{IF,\mathrm{on}}^Q)^2}{(A_{IF,\mathrm{off}}^Q)^2},\\
    \mathbb{G}_\pm & = \left(\sqrt{G}\pm\sqrt{G-1}\right)^2=e^{\pm2r},\\
    \mathcal G_\pm & = 10\log_{10}\mathbb{G}_\pm.
\end{split}
\label{eq:app_ideal_quadrature_gains}
\end{equation}
 We use $G$ for linear phase-insensitive gain, $\mathbb{G}_\pm$ for linear phase-sensitive gains, and $\mathcal{G}_\pm$ for their decibel values. With the pump off, $G=1$ gives $A_{IF,\mathrm{off}}^I=\cos(\Delta t)$ and $A_{IF,\mathrm{off}}^Q=\sin(\Delta t)$, so both mean squares are $1/2$ in this normalization. These averaging factors and the common mixer conversion factor cancel in the on/off ratios. Consequently $\mathbb{G}_-\mathbb{G}_+=1$, or $\mathcal G_-=-\mathcal G_+$, for the ideal lossless device at any gain.

The mixer provides the coherent joint detection required to observe this response in our measurement scheme. Midpoint downconversion brings the two sidebands to the same absolute IF frequency, where their contributions interfere in each port. The pump--LO phase selects whether that interference accesses the amplified or squeezed collective fluctuations. Displacing the LO from the midpoint without tracking the resulting phase rotation can average away the noise cancellation, as discussed in Appendix~\ref{app:covariance_detection}, even though the source correlations remain. The same collective fluctuations can also be accessed by other suitably phase-referenced detection or coupling schemes \cite{lecocq2015quantum, clark2016observation, clark2017sideband, eddins2018stroboscopic}.

With the pump phase fixed, sweeping the LO changes $\theta$ and $\delta\theta$ by the same amount. The fixed alignment value $\theta_0$ includes the conversion and propagation phases; in the field references above, $\delta\theta=\phi_{LO}-\phi_p/2-\varphi_0/2$ for 3WM, or $\delta\theta=\phi_{LO}-\phi_p-\varphi_0/2$ for single-pump 4WM. When the amplified (deamplified) component is not aligned with the $I$ ($Q$) mixer output, the high-gain expressions become
\begin{equation}
\begin{split}
    A_{IF}^I(\delta\theta) & \simeq 2 \sqrt{G} \cos(\Delta t) \cos(\delta\theta) + \frac{\sin(\Delta t)}{2 \sqrt{G}} \sin(\delta\theta) \\
    A_{IF}^Q(\delta\theta) & \simeq \frac{\sin(\Delta t)}{2 \sqrt{G}} \cos(\delta\theta) - 2 \sqrt{G} \cos(\Delta t) \sin(\delta\theta).
\end{split}
\end{equation}
Thus the amplified and deamplified components may be freely rotated to either mixer port by tuning the pump--LO phase. Phase matching permits coherent buildup along the TWPA; it does not force the signal, idler, and pump to have identical phases. Rather, the parametric interaction fixes the signal-idler phase sum relative to the pump. For a single coherent probe at nonzero $\Delta$, changing the probe phase shifts the time origin of the IF trajectory without changing the ellipse orientation or its period-averaged port powers. The pump--LO phase therefore selects which collective response is measured at each port.

Finally, using this scheme we vary the probe-LO detuning, $\Delta$, to construct the squeezer's wideband phase-sensitive gain $\mathcal{G}(\theta,\Delta)$. At each generator phase and signal-idler mode separation, $2\Delta$, we integrate the measured power spectral density, $P$, in a small bandwidth around the IF probe tone for both pump-off and pump-on acquisitions. The on/off gain is the ratio of these integrated powers,
\begin{equation}
    \mathcal{G}(\theta,\Delta) = 10\log_{10}\left[
    \frac{\displaystyle\int_{\omega_{det}-\delta\omega}^{\omega_{det}+\delta\omega} P^{\mathrm{on}}(\theta,\Omega)\,d\Omega}
    {\displaystyle\int_{\omega_{det}-\delta\omega}^{\omega_{det}+\delta\omega} P^{\mathrm{off}}(\theta,\Omega)\,d\Omega}\right].
    \label{eq:app_psd_tone_integration}
\end{equation}
Here $\Omega$ is the IF integration variable and $\omega_{det}=|\Delta|$. In our measurements we use a bandwidth of $\pm20$~kHz centered on the demodulated probe tone

\subsection{Coherent-State Expansions of States and Operators}
\label{app:coherent_basis}
To connect the coherent probe description to an arbitray quantum input, consider first one mode with coherent states defined by $\hat a\ket{\beta}=\beta\ket{\beta}$. Their Fock expansion and resolution of the identity are
\begin{equation}
    \ket{\beta}=e^{-|\beta|^2/2}\sum_{n=0}^{\infty}\frac{\beta^n}{\sqrt{n!}}\ket n,
    \qquad
    \int\frac{d^2\beta}{\pi}\ket{\beta}\bra{\beta}=\hat{\mathds{1}}.
    \label{eq:coherent_completeness}
\end{equation}
The second relation follows by inserting the first and integrating $\exp(-|\beta|^2)\beta^n(\beta^*)^m$: the angular integral selects $n=m$ and the radial integral supplies $n!$. For the signal-idler pair, the product of the two identities gives Eq.~(\ref{eq:coherent_basis_summary}) for any pure state. This is an expansion over an overcomplete, nonorthogonal set, not an incoherent mixture of classical fields.

For a general mixed input with density matrix is $\rho$ we may project onto the coherent state basis  insert the product-state identity on both sides of its density operator
\begin{equation}
    \hat\rho=\int d\mu(\boldsymbol\beta)\,d\mu(\boldsymbol\gamma)\,
    \ket{\boldsymbol\beta}\bra{\boldsymbol\beta}\hat\rho\ket{\boldsymbol\gamma}\bra{\boldsymbol\gamma}.
    \label{eq:coherent_density_expansion}
\end{equation}
Here  $\boldsymbol\beta=(\beta_S,\beta_I)$ and $\boldsymbol\gamma=(\gamma_S,\gamma_I)$ denote independent pairs of signal and idler coherent amplitudes, with $\ket{\boldsymbol\beta}=\ket{\beta_S}\otimes\ket{\beta_I}$ and $\ket{\boldsymbol\gamma}=\ket{\gamma_S}\otimes\ket{\gamma_I}$. The integration measure is $d\mu(\boldsymbol\beta)=d^2\beta_S\,d^2\beta_I/\pi^2$, and analogously for $\boldsymbol\gamma$.

Next, propagate the coherent basis states themselves through a TWPA. In the phase convention of Eq.~(\ref{eq:ideal_twomode_map}), the ideal squeezing unitary is
\begin{equation}
    \hat U_r=\exp\!\left[r(\hat a_S^\dagger\hat a_I^\dagger-\hat a_S\hat a_I)\right],
\label{eq:two_mode_squeezing_unitary}
\end{equation}
with $\hat a_j^{\mathrm{out}}=\hat U_r^\dagger\hat a_j^{\mathrm{in}}\hat U_r$. Writing a coherent input as displaced vacuum, with the displacement operator $\hat D_j(\gamma)=\exp(\gamma\hat a_j^\dagger-\gamma^*\hat a_j)$, gives \cite{caves1982quantum}
\begin{equation}
\begin{aligned}
    &\hat U_r\ket{\boldsymbol\beta}=\hat D_S(\beta'_S)\hat D_I(\beta'_I)\hat U_r\ket{0,0},\\
    &\beta'_S=\cosh r\,\beta_S+\sinh r\,\beta_I^*,\qquad
    \beta'_I=\cosh r\,\beta_I+\sinh r\,\beta_S^*.
\end{aligned}
\label{eq:coherent_basis_state_map}
\end{equation}
Each coherent product state therefore becomes a displaced two-mode squeezed vacuum, not an eigenstate of a collective quadrature. The expectation value of the output \textit{symmetric collective quadratures} (SCQs) are 
\begin{equation}
\begin{split}
	\langle\hat X_\pm\rangle & = e^{\pm r}\operatorname{Re}(\beta_S\pm\beta_I) \\ 
	\langle\hat P_\pm\rangle & = e^{\mp r}\operatorname{Im}(\beta_S\pm\beta_I).
\end{split}
\end{equation}
These are the SCQ amplitudes appearing in Eq.~(\ref{eq:coherent_collective_output}) and the displacement operation does not remove the fluctuations of $\hat U_r\ket{0,0}$. By linearity, the state expansion of Eq.~(\ref{eq:coherent_basis_summary}) propagates as
\begin{equation}
    \ket{\psi_{\mathrm{out}}}
    =\int d\mu(\boldsymbol\beta)\,
    \braket{\boldsymbol\beta|\psi_{\mathrm{in}}}\,
    \hat U_r\ket{\boldsymbol\beta}.
    \label{eq:coherent_state_propagation}
\end{equation}

Multiplying the identity by $\hat a$ and using its eigenvalue relation gives the operator expansion in Eq.~(\ref{eq:coherent_basis_summary}); taking the adjoint gives the corresponding expansion of $\hat a^\dagger$. For a single mode, the photon-normalized quadratures therefore have the explicit representations
\begin{equation}
\begin{split}
    \hat X & = \int\frac{d^2\beta}{\pi}\,\frac{\beta+\beta^*}{\sqrt2}\ket{\beta}\bra{\beta},\\
    \hat P & = \int\frac{d^2\beta}{\pi}\,\frac{\beta-\beta^*}{i\sqrt2}\ket{\beta}\bra{\beta}.
\end{split}
\label{eq:coherent_quadrature_expansion}
\end{equation}
These identities apply to signal or idler mode, and the action is that of the identity on the other mode. Note that to obtain the noise (variance) of an operator requires retaining the operator commutation relations and cannot simply be obtained by squaring the integrand. In particular,
\begin{equation}
    \int\frac{d^2\beta}{\pi}
    \left(\frac{\beta+\beta^*}{\sqrt2}\right)^2
    \ket{\beta}\bra{\beta}
    =\hat X^2+\frac12\hat{\mathds{1}},
    \label{eq:coherent_second_moment}
\end{equation}
with the analogous result for $\hat P$. Thus the operator algebra itself is responsible for manifesting the quantum limit.

For a multimoded input quantum state, the Hilbert space and coherent-state identity are tensor products, whereas the field operator is a sum over those modes. In the positive-frequency convention used above, the lab-frame signal-idler field is $\hat A_{\mathrm{lab}}=\hat a_S e^{i\omega_S t}+\hat a_I e^{i\omega_I t}$. Its Hermitian real part is
\begin{equation}
    \hat A_{\mathrm{lab}}^I
    =\frac{1}{\sqrt2}\sum_{j=S,I}
    \left[\hat X_j\cos(\omega_jt)-\hat P_j\sin(\omega_jt)\right].
    \label{eq:lab_field_quadratures}
\end{equation}
Thus lab-frame rotation (tuning the relative pump-LO phase) mixes both quadratures of each mode. Applying the input-output map and translating to the midpoint rotating frame ($\omega_{LO} = \omega_p / 2$) yields the mixer relation in the main text and demonstrates it is each SCQ which is produced at the mixer IF ports. For a broadband device this construction is repeated for each distinct signal-idler pair within the phase-matching bandwidth, allowing $r$ to vary between pairs depending on the signal-idler gain asymmetry.

\subsection{Generalization to an Arbitrary Input State}
\label{app:collective_quadratures}
Now we would like to establish that the ideal squeezing transformation reduces fluctuations in a collective quadrature for any input state -- not just a coherent state or the vacuum. To do so we replace the coherent amplitudes by field operators for the signal and idler modes. With the interaction phase absorbed into their phase references, the ideal TWPA input-output relations are \cite{caves1982quantum, houde2019loss}
\begin{equation}
\begin{split}
    \hat a_S^{\mathrm{out}} & = \cosh r\,\hat a_S^{\mathrm{in}}+\sinh r\,\hat a_I^{\mathrm{in}\dagger},\\
    \hat a_I^{\mathrm{out}} & = \cosh r\,\hat a_I^{\mathrm{in}}+\sinh r\,\hat a_S^{\mathrm{in}\dagger}.
\end{split}
\label{eq:app_ideal_twomode_map}
\end{equation}
Taking expectation values with a coherent signal input and zero mean idler input recovers the coherent response above.

The photon-normalized Hermitian quadratures in terms of the creation and annihilation operators are
\begin{equation}
\begin{split}
    \hat X_j & = \frac{\hat a_j+\hat a_j^\dagger}{\sqrt2},\\
    \hat P_j & = \frac{\hat a_j-\hat a_j^\dagger}{i\sqrt2},\qquad j=S,I,
\end{split}
\label{eq:photon_quadratures}
\end{equation}
with $[\hat X_j,\hat P_j]=i$ and such that each vacuum quadrature has variance $1/2$.

The symmetric collective quadratures (SCQs) combine contributions from both signal and idler modes
\begin{equation}
\begin{split}
    \hat X_\pm & = \frac{\hat X_S\pm\hat X_I}{\sqrt2},\\
    \hat P_\pm & = \frac{\hat P_S\pm\hat P_I}{\sqrt2}.
\end{split}
\label{eq:app_symmetric_collective_quadratures}
\end{equation}
Here $\hat X_+$ and $\hat X_-$ commute, as do their conjugates $\hat P_+$ and $\hat P_-$. Substitution into Eq.~(\ref{eq:app_ideal_twomode_map}) gives
\begin{equation}
\begin{split}
    \hat X_\pm^{\mathrm{out}} & = e^{\pm r}\hat X_\pm^{\mathrm{in}},\\
    \hat P_\pm^{\mathrm{out}} & = e^{\mp r}\hat P_\pm^{\mathrm{in}}.
\end{split}
\label{eq:collective_transform}
\end{equation}
Thus $\hat X_+$ and $\hat P_-$ are amplified, while $\hat X_-$ and $\hat P_+$ are deamplified. For any input state with finite quadrature variance,
\begin{equation}
    \operatorname{Var}(\hat X_-^{\mathrm{out}})
    =e^{-2r}\operatorname{Var}(\hat X_-^{\mathrm{in}}),
\label{eq:input_relative_squeezing}
\end{equation}
with the same relation for $\hat P_+$. For $r>0$ the fluctuations in these SCQs are reduced relative to their input values, irrespective of whether the input is coherent, thermal, or another quantum state. Within the ideal model, the transformation applies to each signal-idler pair across the phase-matching bandwidth, with an interaction strength $r$ which may vary between pairs.

We can now identify the collective quantities selected by the mixer. For a given pair, let $\hat A_{IF}=\hat a_S^{\mathrm{out}}e^{i\Delta t}+\hat a_I^{\mathrm{out}}e^{-i\Delta t}$. Its Hermitian real and imaginary components, $\hat A_{IF}^I=(\hat A_{IF}+\hat A_{IF}^\dagger)/2$ and $\hat A_{IF}^Q=(\hat A_{IF}-\hat A_{IF}^\dagger)/(2i)$, are
\begin{equation}
\begin{split}
    \hat A_{IF}^I & = \hat X_+^{\mathrm{out}}\cos(\Delta t)-\hat P_-^{\mathrm{out}}\sin(\Delta t),\\
    \hat A_{IF}^Q & = \hat P_+^{\mathrm{out}}\cos(\Delta t)+\hat X_-^{\mathrm{out}}\sin(\Delta t).
\end{split}
\label{eq:app_collective_mixer_projection}
\end{equation}
Taking expectation values for the singly-seeded coherent input (i.e only one seed tone is injected at the squeezer input) recovers the responses of Appendix~\ref{app:coherent_mixer}. The same operator relations also describe the collective fluctuations accessed by the mixer. The aligned $I$ port selects a time-dependent combination of the amplified pair $(\hat X_+,\hat P_-)$ -- determined by $\Delta$ -- while $Q$ selects the deamplified pair $(\hat P_+,\hat X_-)$. For the vacuum and coherent inputs considered here, the two members of each pair have equal noise spectra in the ideal model. This is the basis for associating the phase-aligned port spectra with the amplified and squeezed SCQs, i.e. the instantaneous port voltages are not simply $\hat X_+$ and $\hat X_-$ alone. Equation~(\ref{eq:app_collective_mixer_projection}) describes the source fields selected by ideal downconversion. The added noise of the actual receiver is treated separately in Sec.~\ref{sec:noisy_detection}.

\subsection{The Fate of the Vacuum: Beyond the Quantum Limit}
\label{app:vacuum_squeezing_theory}
Here we are interested in how broadband squeezing can be used for beyond-quantum-limited detection. For this application the squeezer must reduce the collective vacuum fluctuations incident to a detector or device. Let us consider independent vacuum inputs, $\ket{0}_S\otimes\ket{0}_I$. Their coherent amplitudes vanish, but both input modes have quadrature fluctuations with variance $1/2$. In this vacuum input case, Eq.~(\ref{eq:app_ideal_twomode_map}) generates a two-mode squeezed vacuum such that either output frequency considered alone has amplified noise, while appropriate collective quadratures have noise below vacuum.

We describe fluctuations about the mean, $\delta\hat X_\pm=\hat X_\pm-\langle\hat X_\pm\rangle$, by their symmetrized PSDs. We denote these spectra at the squeezer output by $S_\pm^{\mathrm{src}}$, with the vacuum reference $S_\pm^{\mathrm{vac}}=1/2$. The corresponding vacuum-normalized ratio is
\begin{equation}
\begin{split}
    R_\pm^{\mathrm{src}} & = \frac{S_\pm^{\mathrm{src}}}{1/2}=2S_\pm^{\mathrm{src}},\\
    \mathcal R_\pm^{\mathrm{src}} & = 10\log_{10}R_\pm^{\mathrm{src}}.
\end{split}
\label{eq:app_source_noise_normalization}
\end{equation}
For the ideal lossless transformation, Eq.~(\ref{eq:collective_transform}) gives \cite{houde2019loss}
\begin{equation}
\begin{split}
    S_\pm^{\mathrm{src}} & = \frac12e^{\pm2r},\\
    R_\pm^{\mathrm{src}} & = e^{\pm2r}=\mathbb{G}_\pm.
\end{split}
\label{eq:app_ideal_source_spectra}
\end{equation}
Thus, in an ideal, lossless TWPA, any $r>0$ yields sub-vacuum noise in $\hat X_-$ and $\hat P_+$ at the squeezer output, and $\mathcal R_\pm^{\mathrm{src}}=\mathcal G_\pm$. A coherent displacement changes the mean field but not the fluctuations. The circulating coherent trajectory in Fig.~\ref{fig:ball_and_stick} must therefore be distinguished from the noise ellipse: at a fixed mode pair and pump--LO phase, its squeezed axis does not rotate between the $I$ and $Q$ ports at $\Delta$. However, in the ideal case the principle ellipse axes of the mean field and variance align.

In this way, the TWPA generates the squeezed joint state, and phase-referenced midpoint downconversion gives a detector access to the reduced collective fluctuations. Receiver added noise can obscure this reduction, but does not replace the need for coherent sideband combination. The distinction between mean response and fluctuations is also important when using a coherent probe for tuneup: coherent deamplification measures the response of the mean field, whereas vacuum squeezing is determined by the fluctuation PSD -- as well as the fact that modes with much larger amplitude than the vacuum fluctuations may be deamplified. They coincide after vacuum normalization only in the ideal lossless model. Loss injects additional fluctuations and breaks this simple identification, motivating the distributed-loss treatment in Sec.~\ref{sec:analytic_model}.

\subsection{Covariance and Phase-Referenced Detection}
\label{app:covariance_detection}
The role of coherent sideband combination can be seen directly from the output covariance. For a single mode pair, write $\delta\hat A=\hat A-\langle\hat A\rangle$ and $\operatorname{Cov}(\hat A,\hat B)=\langle\delta\hat A\,\delta\hat B+\delta\hat B\,\delta\hat A\rangle/2$. In this section we omit output superscripts. The difference SCQ has variance
\begin{equation}
    \operatorname{Var}(\hat X_-)=\frac12\left[\operatorname{Var}(\hat X_S)+\operatorname{Var}(\hat X_I)-2\operatorname{Cov}(\hat X_S,\hat X_I)\right].
\label{eq:collective_covariance}
\end{equation}
For independent vacuum inputs, the ideal map in Eq.~(\ref{eq:ideal_twomode_map}) gives \cite{houde2019loss}
\begin{equation}
\begin{split}
    \operatorname{Var}(\hat X_S) & = \operatorname{Var}(\hat X_I)=\frac12\cosh(2r),\\
    \operatorname{Cov}(\hat X_S,\hat X_I) & = \frac12\sinh(2r),\\
    \operatorname{Var}(\hat X_-) & = \frac12\big[\cosh(2r)-\sinh(2r)\big]=\frac12e^{-2r}.
\end{split}
\label{eq:vacuum_covariance_cancellation}
\end{equation}
Each mode separately is noisier than vacuum, but their correlated covariance is responsible for reducing noise below $1/2$. The momentum covariance has the opposite sign, $\operatorname{Cov}(\hat P_S,\hat P_I)=-\sinh(2r)/2$, so the sum $\hat P_+$ is squeezed by the same amount.

The same cancellation appears in the measured spectral quantity. Writing $S_{jk}$ for the symmetrized cross-spectrum of the centered output envelope quadratures $\delta\hat X_j$ and $\delta\hat X_k$, with the photon normalization used throughout this work, gives
\begin{equation}
    S_-^{\mathrm{src}}=\frac12\left[S_{SS}+S_{II}-2\operatorname{Re}S_{SI}\right].
\label{eq:collective_cross_spectrum}
\end{equation}
Adding separately measured sideband powers omits the cross term. Coherent joint detection instead retains it: with $\omega_{LO}=(\omega_S+\omega_I)/2=\omega_p/2$, the paired sidebands occur at $\pm\Delta$ and contribute to the same absolute IF frequency in each real mixer port. Equal sideband weights (i.e. symmetric gain) and the appropriate pump--LO phase implement the symmetric collective projection in Eq.~(\ref{eq:collective_mixer_projection}). Thus the rotating-frame description corresponds to a physical phase-referenced measurement, not merely a relabeling of frequencies \cite{caves1982quantum}.

For the ideal vacuum or coherent input considered above, the symmetrized cross-spectrum between the amplified and squeezed collective responses vanishes. A departure $\delta\theta=\theta-\theta_0$ from the aligned $Q$ port therefore gives the projected source-noise spectrum
\begin{equation}
    S_Q^{\mathrm{proj}}(\delta\theta)=S_-^{\mathrm{src}}\cos^2(\delta\theta)+S_+^{\mathrm{src}}\sin^2(\delta\theta).
\label{eq:phase_reference_noise_mixing}
\end{equation}
Even with the correct midpoint frequency, an unstable pump--LO phase mixes amplified noise into this response. An LO detuning $\epsilon_{LO}=\omega_{LO}-\omega_p/2$ produces $\delta\theta(t)=\delta\theta(0)+\epsilon_{LO}t$. For spectra locally flat over this detuning, an untracked measurement with $|\epsilon_{LO}|T\gg1$ averages over the quadrature angle during integration time $T$. The projected noise then approaches $(S_-^{\mathrm{src}}+S_+^{\mathrm{src}})/2=\cosh(2r)/2$; uniform random phase averaging has the same effect. This rotation is distinct from the $\Delta$ oscillation within each fixed collective pair in Eq.~(\ref{eq:collective_mixer_projection}), which does not mix the amplified and squeezed responses. Phase tracking, coherent digital recombination of the captured complex fields, or an equivalent phase-referenced detector coupling can retain the covariance. Equation~(\ref{eq:phase_reference_noise_mixing}) describes the source contribution only; receiver added noise remains a separate limitation treated in Sec.~\ref{sec:noisy_detection}.

\section{Squeezer Pump Power Sweep Coherent Tone Dynamics} \label{app:coherent_tone_dynamics}
\begin{figure*}[t]
	\centering
	\includegraphics[width=0.98\textwidth]{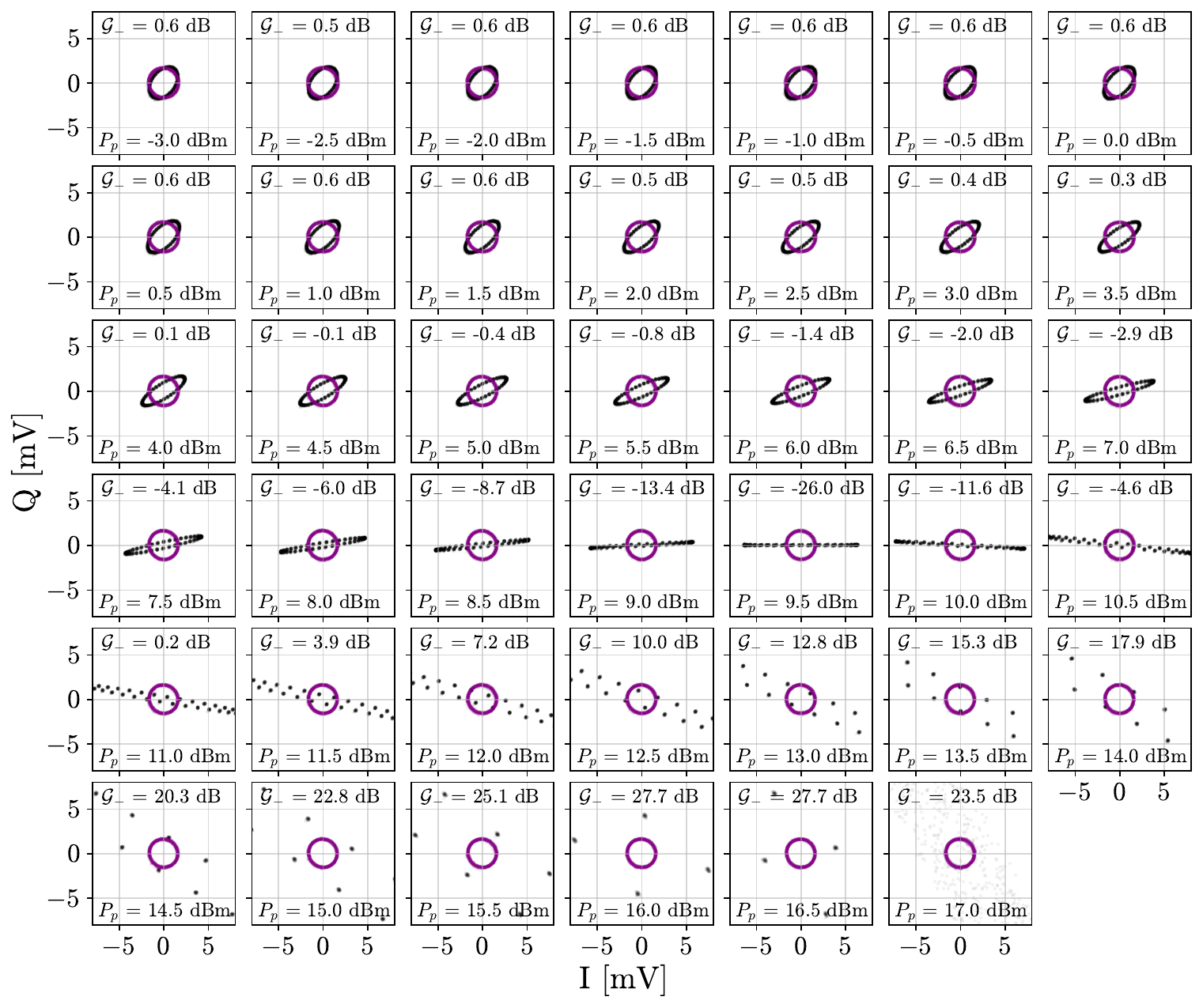}
	\caption{Evolution of squeezed coherent tone, with $\Delta = 25$~MHz, as the squeezer gain is ramped (via increasing the pump power). Magenta points are the detected signal with the squeezer pump off, and black points are with the pump on. Each successive panel represents an increase in pump power by 0.5~dBm with the pump power and resultant squeezed quadrature gain correspondingly annotated. Each measurement contains $2^{13}$ individual data points so the apparent single markers in the plots are actually clusters of 204 points.}
	\label{fig:iq_squeezy}
\end{figure*}

Here we display the evolution of an input coherent tone as the squeezer pump power is ramped -- i.e. as the parametric rate is increased. Fig.~\ref{fig:iq_squeezy} shows the digitizer outputs with the pump off (purple markers) and pump on (black markers). As the pump power is increased so does the squeezer's electrical length, via its kinetic inductance, which cause the amplified and squeezed SCQ axes to rotate as the pump-LO phase is held fixed. For this scan we have chosen the phase such that squeezed axis is aligned -- to within the resolution of the phase tunability of the rf source -- with the mixer $Q$ port simultaneously with when maximal deamplification is achieved. However, due to the 0.5~degree resolution limit, data shown in this figure is post-processed to fully rotate and align the field quadratures with the $I$ and $Q$ axes.

Deamplification breakdown occurs for this configuration when the pump generator power exceeds 9.5~dBm. Evident from Fig.~\ref{fig:iq_squeezy} we see that the effect of deamplification breakdown is not simply a failure to increase the level of deamplification, but is actually the result of additional power entering the squeezed quadrature (widening of the ellipse). While the most likely culprit is the gain-amplified-leak term due to signal-idler asymmetry, higher pump harmonic interactions (partially responsible for KTWPA gain ripple), uncontrollable two-level-system nonlinearities (intermodulation distortion products), or the onset of additional NbTiN loss (i.e. \textit{nonlinear} loss, which enhances the signal-idler gain asymmetry) are also active mechanisms.

\begin{figure*}[t]
	\centering
	\includegraphics[width=0.98\textwidth]{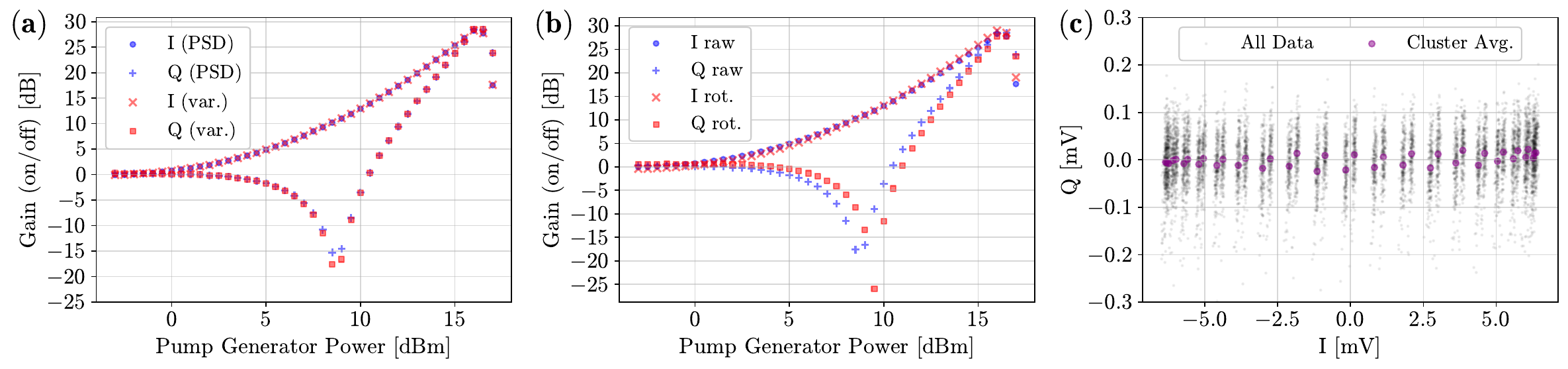}
	\caption{\textbf{(a)} Comparison of the gain as measured by the on/off field variance in each quadrature (which is a more standard squeezing metric) and the integrated probe tone power technique as detailed in the main text. There is only a small discrepancy between the two techniques and only at squeezing levels beyond -15~dB. \textbf{(b)} Comparison of the raw and post-processed (rotated) variance-based phase-sensitive gains. The optimal squeezing of -26~dB is achieved at a pump power of 9.5~dB. \textbf{(c)} Zoom-in on the squeezer-output maximally squeezed coherent tone ($y$-axis extent is less than one tenth of the $x$). With a mode separation of 25~MHz and a digitizer sample frequency of 1~GSa/s there are 40 samples per period and these samples cluster together. The purple points represent the cluster average, which reveals telltale signs of the $s$-shaped distortion expected from a 3WM-mixing-dominant parametric amplifier.}
	\label{fig:iq_squeezy_gain_rot_zoom_comp}
\end{figure*}

\end{document}